%% file: main_readout_problem.tex
\documentclass{article}

\usepackage{anyfontsize}
\usepackage{orcidlink}
\usepackage[a4paper, margin=1in]{geometry}

\usepackage{authblk}

\usepackage{graphicx} 
\usepackage{todonotes}
\usepackage{amssymb}
\usepackage{amsthm}
\usepackage{siunitx}

\usepackage{physics}

\usepackage{algorithm}
\usepackage{algpseudocode}

\usepackage[abbreviations]{glossaries-extra}
\setabbreviationstyle[abbreviations]{long-short-em}
\input{definitions} 

\usepackage{hyperref}
\usepackage{cleveref}
\usepackage[ backend=biber, style=numeric, giveninits=true, maxbibnames=3, minbibnames=1, maxcitenames=3, mincitenames=1,sorting=none ]{biblatex}
\usepackage{tabularx}
\usepackage{booktabs}

\usepackage{subcaption}
\usepackage{float}

\newtheorem{problem}{Problem}
\newtheorem{remark}{Remark}
\newtheorem{theorem}{Theorem}
\newtheorem{notation}{Notation}

\title{The Cost of Local Readout in Amplitude--Encoded Quantum Simulations}
\author[1]{Tom\'a\v{s} Bezd\v{e}k\thanks{tomas.bezdek@tum.de}\,\orcidlink{0009-0006-3021-1855}}
\author[2]{Tobias K\"oppl\,\orcidlink{0000-0003-3548-2807}}
\author[1]{Barbara Wohlmuth\,\orcidlink{0000-0001-6908-6015}}

\affil[1]{\small TU Munich, School of Computation, Information and Technology, Department of Mathematics, Chair for Numerical Mathematics, Boltzmannstr. 3, 85748, Garching, Germany}
\affil[2]{\small Fraunhofer Institute for Open Communication Systems (FOKUS), Kaiserin-Augusta-Allee 31, 10589 Berlin, Germany} 

\date{December 21, 2026}

\begin{document}
\glsresetall 

\maketitle

\begin{abstract}
Amplitude encoding enables compact representations of high-dimensional discrete solutions and is therefore widely used in quantum algorithms for partial differential equations (PDEs). However, extracting quantities of interest without reconstructing the complete solution remains a central challenge, as readout costs may diminish the potential quantum advantage. In this work, we formulate the local readout problem as the estimation of aggregated probability mass over a prescribed region of an amplitude-encoded quantum solution. We provide a theoretical and quantitative cost comparison of classical sampling, oracle-based probability aggregation, quantum amplitude estimation, and iterative quantum amplitude estimation with respect to prescribed accuracy $\varepsilon$ and confidence $1-\delta$. The theoretical analysis establishes an improvement in the accuracy dependence from $\mathcal{O}(\varepsilon^{-2}\ln(2/\delta))$ for sampling-based methods to $\mathcal{O}(\varepsilon^{-1}\ln(2/\delta))$ for amplitude-estimation methods. To further investigate these costs, we implement a quantum transport solver in \texttt{Qrisp} and verify its behavior through state-vector simulations. Numerical experiments confirm the predicted scaling of the readout costs, while circuit-resource estimates account for the complete solver--readout workflow. The resulting execution-time estimates are compared with representative coherence times of superconducting quantum hardware. Our results highlight that improved asymptotic query complexity comes at the cost of increasingly deep coherent circuits and therefore does not necessarily imply a practical execution advantage.

\vspace{0.5em}
\end{abstract}

\input{introduction}
\input{local_readout}

\input{numerical_experiments}

\input{conclusion}

\section*{Acknowledgments}

\paragraph{Funding:}
Tomáš Bezděk and Barbara Wohlmuth gratefully acknowledge the financial
support provided by the German Science Foundation (DFG) under project number 465242983 within the priority programme SPP 2311: Robust coupling of continuum-biomechanical in silico models to establish active biological system models for later use in clinical applications - Co-design of modeling, numerics and usability (WO 671/20-1 and WO 671/20-2). The work of Tobias K\"oppl is supported by the EU Horizon Europe Framework Programs under Grant Agreement no 101225759 and no 101298343 (PQ-NEXT and QuoUSKWe).

\paragraph{AI--Statement:}
During the preparation of this work, the authors used AI-assisted tools, including Microsoft Copilot, Google Gemini, and ChatGPT, to support code development and debugging, improve the readability and language of the manuscript, assist with literature searches and reviews, and provide critical feedback on manuscript drafts. All scientific ideas, methodological decisions, analyses, and conclusions were developed and evaluated by the authors. The authors reviewed and verified the AI-assisted outputs, edited the content as necessary, and take full responsibility for the content of this publication.

\printbibliography

\appendix
\input{appendix_hoeffding_inequality}

\input{appendix_iqae}

\input{appendix_qrisp}
\input{appendix_lbm}

\input{appendix_transport_solver}

\end{document}

%% file: definitions.tex
\newabbreviation{pde}{PDE}{Partial Differential Equation}
\newabbreviation{qgsp}{qGSP}{Quantum Gram--Schmidt Process}
\newabbreviation{quasciml}{QuaSciML}{Quantum Scientific Machine Learning}
\newabbreviation{hhl}{HHL}{Harrow--Hassidim--Lloyd}
\newabbreviation{cks}{CKS}{Childs--Kothari--Somma}
\newabbreviation{fem}{FEM}{Finite Element Method}

\newabbreviation{1d}{1D}{One-Dimensional}
\newabbreviation{2d}{2D}{Two-Dimensional}
\newabbreviation{3d}{3D}{Three-Dimensional}
\newabbreviation{lbm}{LBM}{Lattice Boltzmann Method}

\newabbreviation{qlbm}{QLBM}{Quantum Lattice Boltzmann Method}
\newabbreviation{qfd}{QFD}{Quantum Fluid Dynamics}
\newabbreviation{qae}{QAE}{Quantum Amplitude Estimation}
\newabbreviation{iqae}{IQAE}{Iterative Quantum Amplitude Estimation}
\newabbreviation{qaa}{QAA}{Quantum Amplitude Amplification}
\newabbreviation{obpa}{OBPA}{Oracle-Based Probability Aggregation}
\newabbreviation{cs}{CS}{Classical Sampling}
\newabbreviation{qpe}{QPE}{Quantum Phase Estimation}
\newabbreviation{cfd}{CFD}{Computational Fluid Dynamics}
\newabbreviation{cpu}{CPU}{Central Processing Unit}
\newabbreviation{gpu}{GPU}{Graphics Processing Unit}
\newabbreviation{qc}{QC}{Quantum Computing}
\newabbreviation{nse}{NSE}{Navier--Stokes Equations}
\newabbreviation{bc}{BC}{Boundary Condition}
\newabbreviation{qsvt}{QSVT}{Quantum Singular Value Transformation}

%% file: introduction.tex
\section{Introduction}

Recent advances in quantum hardware and algorithms have stimulated the search for applications in which quantum computers may provide computational advantages~\cite{de2026celebrating,oukaira2025quantum,oyeniran2023advancements,grover1996fast,shor1997polynomial}.
One application receiving increasing attention is the numerical solution of \glspl{pde}.
Efforts include quantum linear-system solvers, such as \gls{hhl}~\cite{harrow2009quantum}, \gls{cks}~\cite{childs2017quantum}, Dalzell's solver~\cite{dalzell2024shortcut}, and \gls{qsvt} approaches~\cite{lapworth2026probability,deiml2026constrained}, together with techniques for efficiently representing the associated matrices through block encoding~\cite{petrivc2026block}.
Quantum discretization methods have also been developed for elliptic~\cite{li2026toward} and parabolic~\cite{linden2022quantum} \glspl{pde}, as well as for the Boltzmann~\cite{Schalkers2024} and Navier--Stokes~\cite{Moller-surrogate,Wang2025,Zeng2026} equations.

The main motivation for quantum \gls{pde} solvers is the compact representation of high-dimensional discrete solutions.
Amplitude encoding allows a discrete solution to be represented using a number of qubits that grows logarithmically with the number of encoded degrees of freedom~\cite{SCHALKERS2024112816}.
A typical quantum \gls{pde} workflow consists of preparing an initial state, applying a quantum solution operator, and obtaining a state whose amplitudes encode the discrete solution~\cite{linden2022quantum}.
However, the usefulness of this representation depends critically on how efficiently physically relevant information can be extracted.

Reconstructing the complete discrete solution generally requires a number of measurements that increases with the problem size, potentially making quantum amplitude encoding less attractive. 
This limitation is commonly referred to as the readout problem~\cite{williams2026quantum}.
Consequently, recent work has focused on extracting selected quantities or features rather than reconstructing the complete solution. 
Approaches include expectation-value measurements and related techniques~\cite{aaronson2018shadow,kohda2022quantum,zhou2024hybrid}, \gls{qgsp}~\cite{zhang2021quantum}, hybrid Fourier-space readout~\cite{huang2025fourier}, and quantum machine learning~\cite{abbas2021power}. 
These methods have been investigated for identifying flow regimes and shocks in solutions of the Burgers equation using \gls{quasciml}~\cite{williams2026quantum,williams2024addressing}.
For the heat equation~\cite{linden2022quantum}, quantum algorithms based on random-walk techniques~\cite{lawler2010random} have demonstrated how local integrals can be accessed using amplitude amplification and estimation~\cite{Brassard_2002,Raisuddin2026}.

Although these approaches enable the extraction of selected information from quantum solutions, their computational cost cannot be characterized by oracle evaluations and measurements alone. 
The circuits required for state preparation, solution evolution, and readout must also be considered. 
In particular, improved asymptotic query complexity may require substantially deeper coherent circuits. 
Assessing the practical implications of local readout therefore requires connecting theoretical complexity estimates with circuit-level resources.

In this work, we formulate the local readout problem as the estimation of aggregated probability mass over a prescribed region of an amplitude-encoded quantum solution, independently of the underlying numerical solver. 
We establish an abstract framework for analyzing established readout methods, including \gls{cs}~\cite{Watrous_2018}, \gls{obpa}, \gls{qae}~\cite{Brassard_2002}, and \gls{iqae}~\cite{roux2024accelerated,Grinko2021}.
Their theoretical costs are compared in terms of oracle applications, measurements, and their combined dependence on accuracy and confidence. 
This analysis distinguishes coherent probability aggregation from amplitude estimation and identifies the different asymptotic accuracy requirements of sampling-based and amplitude-estimation-based methods. 
We additionally provide a corrected proof of the convergence result for \gls{iqae} from~\cite{roux2024accelerated}, addressing finite termination and the confidence analysis involving the random stopping index.

To investigate these costs in a concrete quantum simulation, we implement an advection solver following the \gls{qlbm} formulation of~\cite{SCHALKERS2024112816}.
Unlike predominantly low-level gate-based implementations~\cite{georgescua2025practical,shinde2025utilizing}, our solver uses the high-level quantum programming framework \texttt{Qrisp}~\cite{uncomputation-10.1007/978-3-031-38100-3_11,seidel2024qrispframeworkcompilablehighlevel}.
It supports \gls{1d}, \gls{2d}, and \gls{3d} domains with periodic, bounce-back, and simple-slip \glspl{bc}.
We verify the implemented boundary conditions through classical state-vector simulations and examine the scaling of circuit width and depth with spatial resolution and time steps.
These experiments illustrate the compactness of the quantum encoding and quantify the resource overhead associated with the solver operations.

Using this solver as a benchmark, we quantitatively compare the depth-weighted costs of \gls{cs}, \gls{obpa}, and \gls{iqae} with respect to accuracy and confidence, relating the observed behavior to the theoretical predictions. 
We further evaluate the circuit resources of the complete solver--readout workflow, from initial-state preparation and solution evolution to regional measurement, including coherent region marking and amplitude amplification. 
The resulting execution-time estimates are compared with representative coherence times of superconducting quantum hardware. 
Together, these results highlight the tradeoff between improved asymptotic query complexity and the coherent circuit depth required to realize it.

The remainder of this work is organized as follows.
Section~\ref{sec:problemformulation} introduces the regional readout problem, the considered methods, and their theoretical cost comparison. 
Section~\ref{sec:numericalexperiments} presents the quantum transport benchmark and quantitative cost analysis. 
Finally, we summarize our findings and discuss future directions. 
Additional mathematical and implementation details are provided in the Appendices~\ref{sec:BernoulliHoeffding}--\ref{app:quantum_lbm}.

%% file: local_readout.tex
\section{Local Readout Algorithms and Their Costs}
\label{sec:problemformulation}
This section formulates the local readout problem independently of a specific \gls{pde} solver, introduces the considered sampling- and amplitude-estimation-based methods, and analyzes their complexity with respect to accuracy and confidence.

\subsection{Local Readout Problem and Region Oracle}
\label{sec:local_readout}
Many quantum algorithms for \glspl{pde} encode a discrete solution in the amplitudes of a quantum state,
\begin{equation}
\label{eq:quantumstate}
    |\Psi\rangle
    =
    \sum_{x\in I}\alpha_x |x\rangle,
\end{equation}
where $I$ denotes the set of computational basis states and $|\alpha_x|^2$ defines the corresponding measurement probabilities.
This representation enables a compact encoding of high-dimensional discrete solution spaces.

We consider a generic quantum solution procedure consisting of an initial-state preparation operator $U_{\mathrm{ini}}$ and a unitary solution operator $U_{\mathrm{sol}}$. Starting from the all-zero state, the resulting output state is
\begin{equation}
\label{eq:outputstate}
    |\Psi_o\rangle
    =
    U_{\mathrm{sol}}U_{\mathrm{ini}}|\mathbf{0}\rangle
    =
    \sum_{x\in I}\alpha_x^{(o)}|x\rangle.
\end{equation}
Here, $U_{\mathrm{ini}}$ encodes the problem-dependent initial data, while $U_{\mathrm{sol}}$ represents the numerical solution procedure.
This abstract formulation encompasses, for example, quantum algorithms for elliptic problems~\cite{Li2026AQP}, the heat equation~\cite{linden2022quantum}, and quantum physics-informed neural networks~\cite{berger2025trainable}.

Rather than reconstructing the complete probability distribution, we are interested only in a prescribed region $R\subset I$. 
We define its aggregated probability mass as
\begin{equation}
\label{eq:probmass}
    P(R)
    =
    \sum_{x\in R}P(x),
    \qquad
    P(x)=|\alpha_x^{(o)}|^2.
\end{equation}
Depending on the underlying discretization, $R$ may represent a spatial subdomain or, more generally, a subset of the degrees of freedom encoded in the computational basis. 
The quantity $P(R)$ can then be related to local quantities of interest without reconstructing the complete solution.

For an estimator $\hat P(R)$ obtained from quantum measurements, we consider the following readout problem.
\begin{problem}
\label{problem:regional_readout}
\emph{(Regional readout problem)}
Given an accuracy $\varepsilon\in(0,1)$ and a confidence parameter
$\delta\in(0,1)$, determine an estimator $\hat P(R)$ such that
\begin{equation}
\label{eq:regionalreadoutproblem}
    \Pr\!\left[
        |P(R)-\hat P(R)| \leq \varepsilon
    \right]
    \geq 1-\delta.
\end{equation}
\end{problem}

The oracle-based readout methods require membership in $R$ to be evaluated coherently. 
We therefore introduce two equivalent region-marking operations. 
The first uses an auxiliary flag qubit and is defined by
\begin{equation}
\label{eq:marking_flag}
M_R^{\mathrm{flag}}|x\rangle|0\rangle
=
\begin{cases}
    |x\rangle|1\rangle, & x\in R,\\
    |x\rangle|0\rangle, & x\notin R.
\end{cases}
\end{equation}
Applied to $|\Psi_o\rangle$, this gives
\begin{equation}
|\Phi_R\rangle
=
\sum_{x\in I\setminus R}\alpha_x^{(o)}|x\rangle|0\rangle
+
\sum_{x\in R}\alpha_x^{(o)}|x\rangle|1\rangle,
\end{equation}
so that measuring the flag qubit in the state $|1\rangle$ occurs with the probability exactly $P(R)$.

For amplitude estimation, it is convenient to use the corresponding phase oracle
\begin{equation}
\label{eq:marking_phase}
M_R^{\mathrm{phase}}|x\rangle
=
\begin{cases}
    -|x\rangle, & x\in R,\\
    \phantom{-}|x\rangle, & x\notin R.
\end{cases}
\end{equation}
The phase oracle can be constructed from the same region-membership circuit by phase kickback and uncomputation. 
Hence, both operators represent the same problem-dependent information: whether a basis state belongs to $R$.

For later use, we denote the combined state-preparation and solution operator by
\begin{equation}
\label{eq:A_definition}
    A = U_{\mathrm{sol}}U_{\mathrm{ini}},
    \qquad
    |\Psi_o\rangle=A|\mathbf{0}\rangle.
\end{equation}

\subsection{Sampling-Based Readout}
\label{sec:sampling_readout}

We first consider two sampling-based approaches to the regional readout problem: \gls{cs}~\cite{Watrous_2018} and \gls{obpa}. 
Their comparison isolates the effect of introducing coherent region marking without amplitude estimation and thereby provides a baseline for the amplitude-estimation-based methods considered in Section~\ref{sec:amplitude_readout}.

In \gls{cs}, the output state $|\Psi_o\rangle$ is measured in the computational basis and membership of each outcome $x$ in $R$ is evaluated classically.
For $N$ measurements, let $N_R$ denote the number of outcomes satisfying $x\in R$. 
The estimator is
\begin{equation}
\label{eq:CS_estimator}
    \hat{P}_{\mathrm{CS}}(R)
    =
    \frac{N_R}{N}.
\end{equation}

\gls{obpa} instead evaluates membership in $R$ coherently using the flag operator $M_R^{\mathrm{flag}}$ defined in Section~\ref{sec:local_readout}. 
Since the probability of measuring the flag qubit in $|1\rangle$ is $P(R)$, an estimator is obtained as
\begin{equation}
\label{eq:OBPA_estimator}
    \hat{P}_{\mathrm{OBPA}}(R)
    =
    \frac{N_1}{N},
\end{equation}
where $N_1$ denotes the number of outcomes $|1\rangle$ among $N$ measurements.

Both approaches therefore estimate $P(R)$ from independent Bernoulli samples. 
Using Hoeffding's inequality, as detailed in Appendix~\ref{sec:BernoulliHoeffding}, the number of measurements required to satisfy Problem~\ref{problem:regional_readout} scales as
\begin{equation}
\label{eq:sampling_scaling}
    N
    =
    \mathcal{O}\left(
        \frac{1}{\varepsilon^2}
        \ln\left(\frac{2}{\delta}\right)
    \right).
\end{equation}
Thus, coherent probability aggregation alone does not improve the asymptotic sampling complexity. 
\gls{obpa} nevertheless provides an important oracle-based baseline: it separates the effect of coherent region marking from the amplitude-estimation procedure responsible for the improved accuracy dependence derived below.

\subsection{Amplitude-Estimation-Based Readout}
\label{sec:amplitude_readout}

The $\mathcal{O}(\varepsilon^{-2})$ accuracy dependence of the sampling-based methods can be improved using quantum amplitude estimation. 
We consider standard \gls{qae}~\cite{Brassard_2002} and \gls{iqae}~\cite{roux2024accelerated}, both of which estimate $P(R)$ through amplitude amplification.

To apply amplitude estimation to the regional readout problem, we decompose the output state into normalized components supported on $R$ and its complement $I\setminus R$,
\begin{equation}
\label{eq:GB_QAE}
    |\Psi_o\rangle
    =
    \cos(\theta)|\Psi_{I\setminus R}\rangle
    +
    \sin(\theta)|\Psi_R\rangle,
    \qquad
    P(R)=\sin^2(\theta).
\end{equation}
Here, $|\Psi_R\rangle$ and $|\Psi_{I\setminus R}\rangle$ are the normalized components supported on $R$ and $I \setminus R$, respectively.

Using the phase-marking operator introduced in Section~\ref{sec:local_readout}, the amplitude-amplification operator of~\cite{Brassard_2002} takes the form
\begin{equation}
\label{eq:grover_operator}
    G
    =
    -A S_0 A^\dagger M_R^{\mathrm{phase}},
    \qquad
    S_0=I-2|\mathbf{0}\rangle\langle\mathbf{0}|.
\end{equation}
The operator $S_0$ reverses the phase of the all-zero state, and conjugation by $A$ transforms this operation into a reflection about the prepared output state. 
Indeed,
\begin{equation}
    A S_0 A^\dagger
    =
    I-2|\Psi_o\rangle\langle\Psi_o|,
\end{equation}
such that
\begin{equation}
\label{eq:grover_operator_reflection}
    G
    =
    \left(
        2|\Psi_o\rangle\langle\Psi_o|-I
    \right)
    M_R^{\mathrm{phase}}.
\end{equation}
The combination of this reflection with the phase reversal 
$M_R^{\mathrm{phase}}$
gives a rotation in
$\operatorname{span}
\{|\Psi_{I\setminus R}\rangle,|\Psi_R\rangle\}$.
The rotation angle is $2\theta$, and the corresponding eigenvalues are
$e^{\pm 2i\theta}$~\cite{Brassard_2002}. 
Consequently, $P(R)$ can be estimated by determining $\theta$.

\paragraph{Quantum amplitude estimation.}
Standard \gls{qae}~\cite{Brassard_2002} applies \gls{qpe} to $G$ to estimate $\theta$. 
An auxiliary register of $m$ qubits resolves the eigenphase on a grid of $2^m$ points, yielding an estimate $\hat{\theta}$ and consequently $\hat{P}(R)=\sin^2(\hat{\theta})$.

According to~\cite[Theorem 12]{Brassard_2002}, the resulting estimate satisfies
\begin{equation}
\label{eq:QAE_R_est}
    \left|P(R)-\hat{P}(R)\right|
    \leq
    2\pi k
    \frac{\sqrt{P(R)(1-P(R))}}{M}
    +
    \frac{\pi^2 k^2}{M^2},
\end{equation}
where $M$ denotes the amplitude-estimation resolution parameter, and $k\in\mathbb{N}$ determines the success probability.
Since $P(R)(1-P(R))\leq 1/4$, for fixed $k$ the required resolution scales as
\begin{equation}
\label{eq:QAE_oracle_scaling}
    M
    =
    \mathcal{O}\left(\frac{1}{\varepsilon}\right).
\end{equation}
As the number of oracle evaluations in \gls{qae} is proportional to $M$, the oracle complexity per shot is also $\mathcal{O}(1/\varepsilon)$.

For fixed $k$, Theorem 12 of~\cite{Brassard_2002} guarantees this bound with a constant success probability $p>1/2$. 
To achieve the prescribed confidence $1-\delta$, we execute \gls{qae} independently $N$ times and use the median of the resulting estimates. 
The median estimate fails only if at least half of these executions fail. 
Applying Hoeffding's inequality to this event, as detailed in Appendix~\ref{sec:BernoulliHoeffding}, gives
\begin{equation}
\label{eq:QAE_repetition_scaling}
    N
    =
    \mathcal{O}\left(
        \ln\left(\frac{2}{\delta}\right)
    \right).
\end{equation}
Consequently, combining the $\mathcal{O}(1/\varepsilon)$ oracle complexity per shot with $N=\mathcal{O}(\ln(2/\delta))$ shots gives a total oracle complexity of
\begin{equation}
\label{eq:QAE_total_scaling}
    MN
    =
    \mathcal{O}\left(
        \frac{1}{\varepsilon}
        \ln\left(\frac{2}{\delta}\right)
    \right).
\end{equation}

\paragraph{Iterative quantum amplitude estimation.}
Standard \gls{qae} relies on \gls{qpe}, which requires an
auxiliary register and controlled applications of powers of $G$. 
\Gls{iqae}~\cite{roux2024accelerated} avoids these requirements while retaining the same amplitude-amplification mechanism.
Instead of estimating $\theta$ through \gls{qpe}, \gls{iqae} applies different powers of $G$ and estimates the corresponding probabilities
\begin{equation}
\label{eq:IQAE_probability}
    P_k(R)
    =
    \sin^2\left((2k+1)\theta\right)
\end{equation}
from measurement outcomes. 
Starting from an interval containing $\theta$, the amplification level $k$ is chosen adaptively and the resulting measurement statistics are used to successively refine this interval until the prescribed accuracy is reached. 
The final estimate is again obtained as $\hat{P}(R)=\sin^2(\hat{\theta})$.

By replacing \gls{qpe} with adaptive amplified measurements, \gls{iqae} reduces the required coherent circuit depth while retaining the $\mathcal{O}(\varepsilon^{-1})$ accuracy dependence.
Following~\cite[Theorems 2 and 4]{roux2024accelerated}, the total number of oracle evaluations scales as
\begin{equation}
\label{eq:IQAE_total_scaling}
    \mathcal{O}\left(
        \frac{1}{\varepsilon}
        \ln\left(\frac{2}{\delta}\right)
    \right).
\end{equation}
The proof of~\cite[Theorem 2]{roux2024accelerated}, however, leaves two points that require additional justification: finite termination of the iterative procedure and the confidence bound in the presence of the random stopping index. 
In Appendix~\ref{sec:proof-IQAE}, we provide a revised proof that closes these gaps by establishing finite termination and formulating the concentration argument conditionally on the preceding iterations, thereby accounting for the dependence of the stopping index on previous measurement outcomes. 
These modifications leave the original accuracy guarantee and asymptotic complexity unchanged.

\subsection{Theoretical Cost Comparison}
\label{sec:cost_comparison}

We compare the considered readout methods in terms of the number of oracle applications per shot, the number of shots, and their combined cost.
For
\[
\mathcal{M}\in
\{\mathrm{CS},\mathrm{OBPA},\mathrm{QAE},\mathrm{IQAE}\},
\]
let $\#\mathrm{Or}(\mathcal{M},\delta,\varepsilon)$ denote the number of oracle applications per shot and $\#\mathrm{S}(\mathcal{M},\delta,\varepsilon)$ the number of shots required to achieve accuracy $\varepsilon$ with confidence $1-\delta$.
Here, a shot denotes one execution of the corresponding quantum circuit followed by measurement. 
The oracle count refers to the method-specific query count, whose circuit-level cost depends on the required state-preparation, solution, region-marking, and inverse operations.

We define
\begin{equation}
\label{eq:runtime_measure}
    \#\mathrm{Q}(\mathcal{M},\delta,\varepsilon)
    =
    \#\mathrm{S}(\mathcal{M},\delta,\varepsilon)
    \#\mathrm{Or}(\mathcal{M},\delta,\varepsilon)
\end{equation}
as the total query cost.

The resulting asymptotic costs are summarized in Table~\ref{tab:resource_summary_R}. 
For \gls{iqae}, the number of oracle applications per shot varies across the adaptive amplification levels; hence, only the combined cost is reported.

\begin{table}[h!]
\centering
\small
\caption{Asymptotic scaling of the number of oracle applications per shot $\#\mathrm{Or}$, number of shots $\#\mathrm{S}$, and combined cost $\#\mathrm{Q}$ for estimating the aggregated probability mass $P(R)$ with accuracy $\varepsilon$ and confidence $1-\delta$.}
\label{tab:resource_summary_R}
\setlength{\tabcolsep}{5pt}
\begin{tabular}{l|ccc}
\toprule
\textbf{Method} $\mathcal{M}$ & $\#\mathrm{Or}\left(\mathcal{M},\delta,\varepsilon\right)$ & $\#\mathrm{S}\left(\mathcal{M},\delta,\varepsilon\right)$ & $\#\mathrm{Q}\left(\mathcal{M},\delta,\varepsilon\right)$  \\
\midrule
         &    &   & \\
CS & $\displaystyle{\mathcal{O}\left(1\right)}$ &
$\displaystyle{\mathcal{O}\left(\frac{1}{\varepsilon^2}\ln\left(\frac{2}{\delta}\right)\right)}$  &
$\displaystyle{\mathcal{O}\left(\frac{1}{\varepsilon^2}\ln\left(\frac{2}{\delta}\right)\right)}$ \\
         &    &   & \\
\midrule
         &    &   & \\
OBPA & $\displaystyle{\mathcal{O}\left(1\right)}$ &
$\displaystyle{\mathcal{O}\left(\frac{1}{\varepsilon^2}\ln\left(\frac{2}{\delta}\right)\right)}$  &
$\displaystyle{\mathcal{O}\left(\frac{1}{\varepsilon^2}\ln\left(\frac{2}{\delta}\right)\right)}$ \\
         &    &   & \\
\midrule
         &    &   & \\
\gls{qae}  &
$\displaystyle{\mathcal{O}\left(\frac{1}{\varepsilon}\right)}$  &
$\displaystyle{\mathcal{O}\left(\ln\left(\frac{2}{\delta}\right)\right)}$ &
$\displaystyle{\mathcal{O}\left(\frac{1}{\varepsilon}\ln\left(\frac{2}{\delta}\right)\right)}$  \\
         &    &   & \\
\midrule
         &    &   & \\
\gls{iqae}  &
--- &
--- &
$\displaystyle{\mathcal{O}}\left(\frac{1}{\varepsilon}\ln\left(\frac{2}{\delta}\right)\right)$ \\
         &    &   & \\
\bottomrule
\end{tabular}
\end{table}





Table~\ref{tab:resource_summary_R} shows that coherent region marking alone does not improve the asymptotic cost: \gls{obpa} retains the $\mathcal{O}(\varepsilon^{-2})$ accuracy dependence of \gls{cs}. 
In contrast, \gls{qae} and \gls{iqae} reduce this dependence to $\mathcal{O}(\varepsilon^{-1})$, while retaining logarithmic dependence on the inverse failure probability.

The asymptotic query advantage alone, however, does not determine practical runtime. 
The circuit-level costs of the required state-preparation, solution, region-marking, and inverse operations must therefore be considered when assessing whether the improved asymptotic scaling translates into a practical advantage.

%% file: numerical_experiments.tex
\section{Quantitative Cost Analysis for a Quantum Transport Problem}
\label{sec:numericalexperiments}
The asymptotic query complexity derived in Section~\ref{sec:problemformulation} does not by itself determine the practical cost of local readout. 
We therefore evaluate the considered methods for a concrete quantum transport benchmark, examining both their dependence on accuracy and confidence and the circuit resources required for physical execution.

\subsection{Quantum Transport Benchmark and Evaluation Setup}
\label{sec:quantum_transport-setup}

To evaluate the readout methods introduced in Section~\ref{sec:problemformulation}, we consider concrete realizations
of the state-preparation and solution operators $U_{\mathrm{ini}}$ and $U_{\mathrm{sol}}$. 
The benchmark is based on a quantum lattice Boltzmann solver for the advection problem \eqref{eq:BEQ}, implemented using the high-level quantum programming framework \texttt{Qrisp}\footnote{\url{https://github.com/TomasBezdek-Research/local_qlbm}}. 
The underlying \gls{lbm} formulation is summarized in Appendix~\ref{app:lbm_mathematical_background}, while the detailed quantum implementation is provided in Appendix~\ref{app:quantum_lbm}.

Following the encoding strategy of~\cite{SCHALKERS2024112816}, the particle distribution is represented by a quantum superposition over lattice positions and discrete velocities. 
A position--velocity configuration is encoded as
\begin{equation}
\label{eq:xjstate}
    |\mathbf{x}_j\rangle
    =
    \bigotimes_{i=1}^{d}
    |x_i\rangle
    |s_i(\mathbf{c}_j)\rangle
    |v_i(\mathbf{c}_j)\rangle,
\end{equation}
where $|x_i\rangle$ represents the position in dimension $i$, and $|s_i(\mathbf{c}_j)\rangle$ and $|v_i(\mathbf{c}_j)\rangle$ encode the sign and magnitude of the corresponding discrete velocity component. 
The particle distribution is encoded in the squared amplitudes of these basis states, providing the connection to the probability representation introduced in Section~\ref{sec:local_readout}.

\begin{figure}[h!]
    \centering
    \includegraphics[width=\linewidth]
    {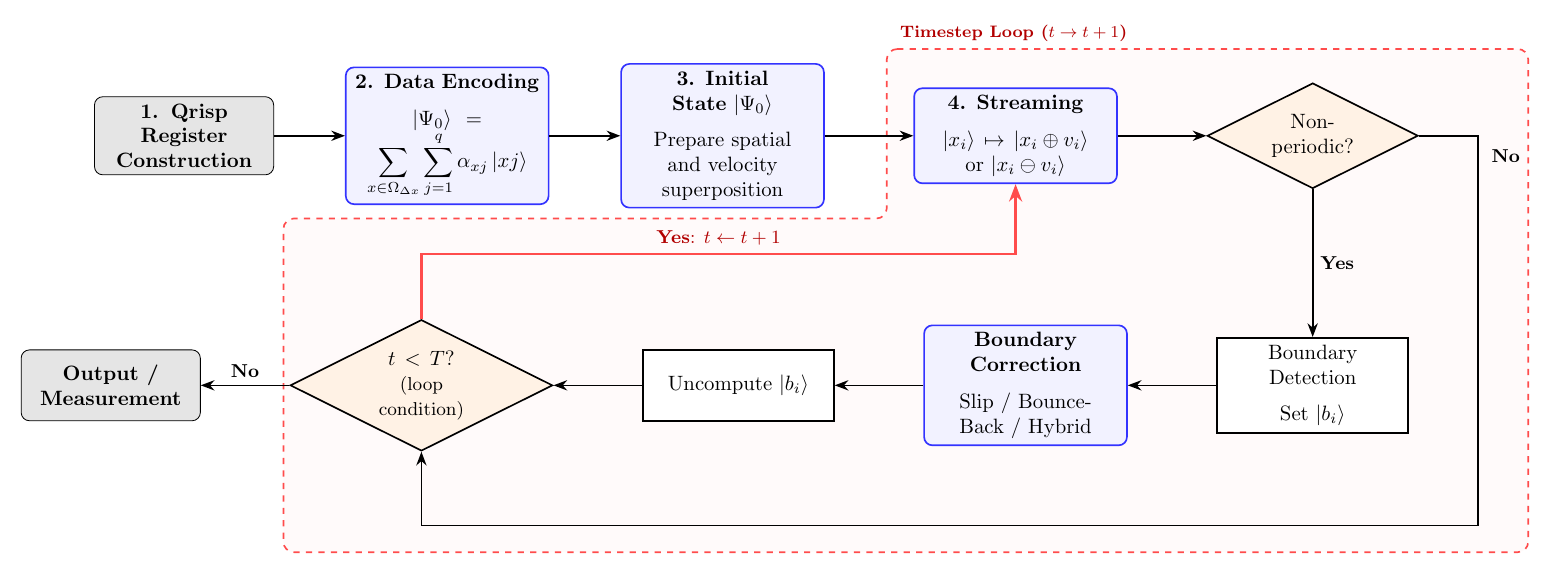}
    \caption{High-level workflow of the quantum transport solver.}
    \label{fig:solver_flowchart}
\end{figure}

The quantum solver evolves this distribution through streaming and boundary-treatment operations, as illustrated in Figure~\ref{fig:solver_flowchart}. 
Streaming updates the position registers conditionally on the encoded discrete velocities using modular arithmetic.
Since these updates permute computational basis states, they can be implemented reversibly and naturally impose periodic boundary conditions.

Non-periodic boundaries require additional operations. 
Padding regions and auxiliary qubits are used to identify states crossing the physical domain boundaries. 
Depending on the prescribed boundary condition, controlled corrections reverse either the normal velocity component (simple-slip) or the complete velocity vector (bounce-back). 
Corrective streaming returns the affected states to the physical domain, after which the auxiliary boundary flags are uncomputed. 
These operations introduce additional circuit depth beyond the streaming step. 
Their detailed implementation is provided in Appendix~\ref{app:quantum_lbm}.

\begin{figure}[h!]
    \centering
    \includegraphics[width=0.9\textwidth]
    {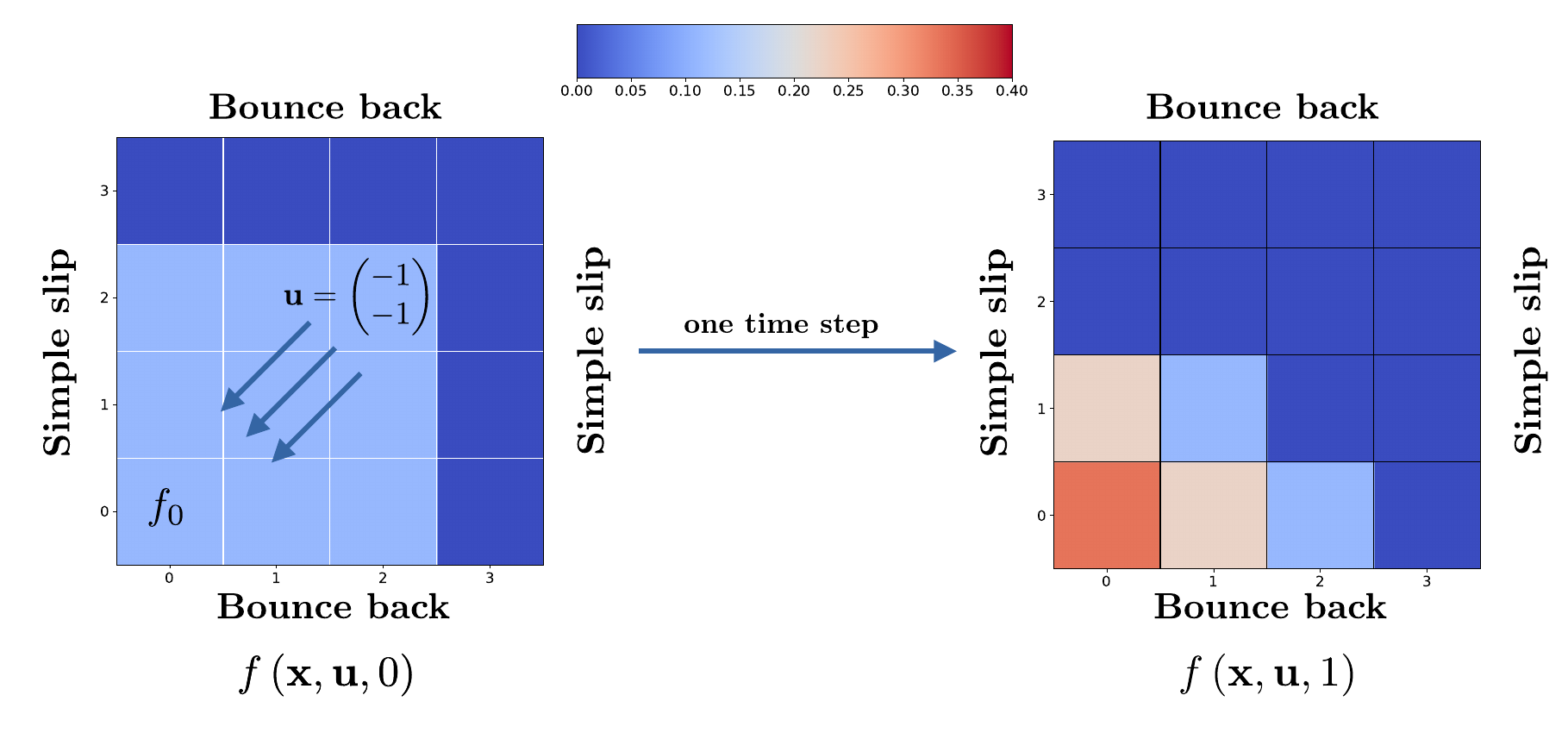}
    \caption{Quantum transport benchmark used for the quantitative
    evaluation.}
    \label{fig:SettingNumericalExperiments}
\end{figure}

For the numerical experiments, we consider a two-dimensional $D2Q9$ lattice on a $4\times4$ grid with the constant velocity field
\begin{equation}
\label{eq:transport_velocity}
    \mathbf{u}
    =
    \begin{pmatrix}
        -1\\
        -1
    \end{pmatrix}.
\end{equation}
Bounce-back boundary conditions are imposed at the top and bottom boundaries, while slip boundary conditions are applied at the left and right boundaries, as illustrated in Figure~\ref{fig:SettingNumericalExperiments}. 
The simulation is restricted to a single time step to keep the resulting quantum circuits amenable to classical simulation and circuit-level resource estimation.

The initial condition is
\begin{equation}
\label{eq:transport_initial_condition}
    f_0(\mathbf{x},\mathbf{u})
    =
    \begin{cases}
        \frac{1}{9}, & \mathbf{x}\in \{0,1,2\}^2,\\
        0, & \mathbf{x}\in\{0,1,2,3\}^2\setminus\{0,1,2\}^2.
    \end{cases}
\end{equation}
Thus, the nine lattice sites in the lower-left part of the domain are assigned equal weight, while the remaining seven sites have zero weight. 
The corresponding initial state is prepared using Dicke-state preparation~\cite{B_rtschi_2019}, providing the concrete realization of $U_{\mathrm{ini}}$ used in the benchmark.

\begin{figure}[h!]
    \newlength{\oraclerowwidth}
    \setlength{\oraclerowwidth}{0.24\textwidth}
    \centering

    \begin{subfigure}[b]{\oraclerowwidth}
        \centering
        \includegraphics[width=\textwidth]
        {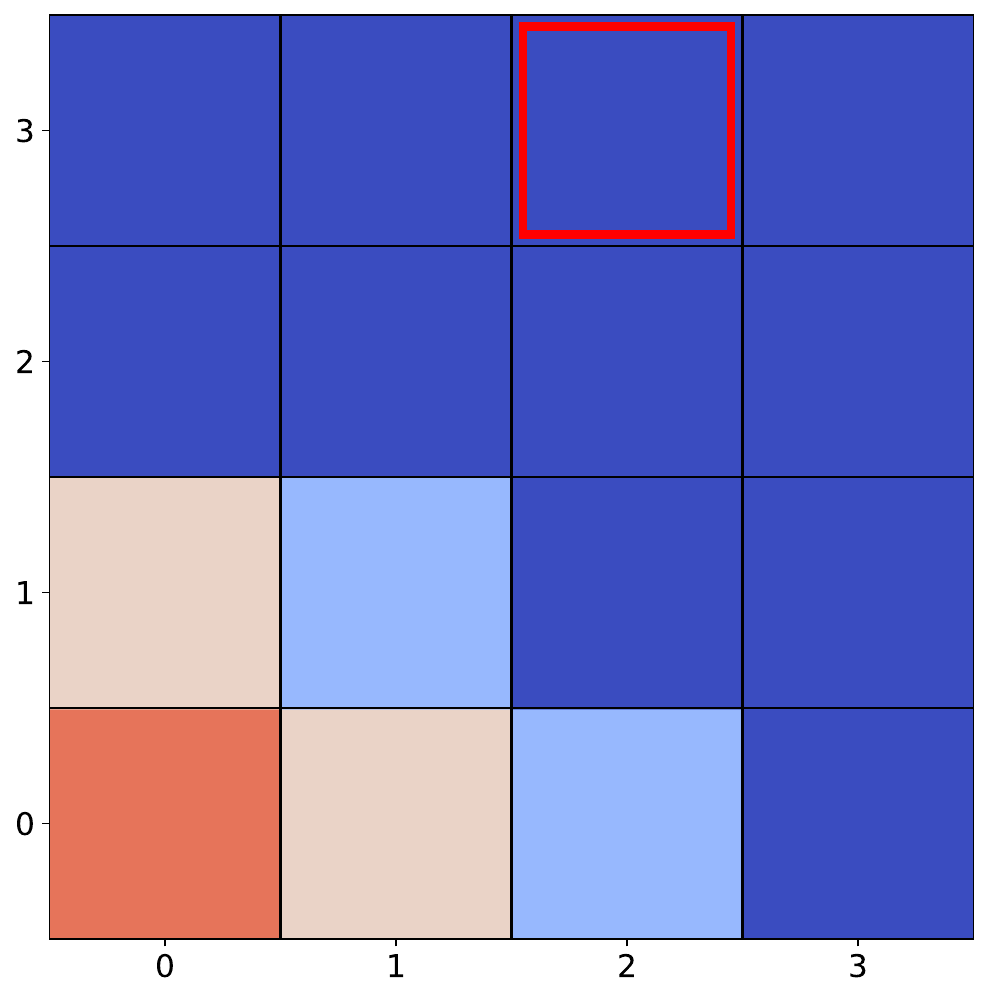}
        \textbf{Zero}
    \end{subfigure}
    \begin{subfigure}[b]{\oraclerowwidth}
        \centering
        \includegraphics[width=\textwidth]
        {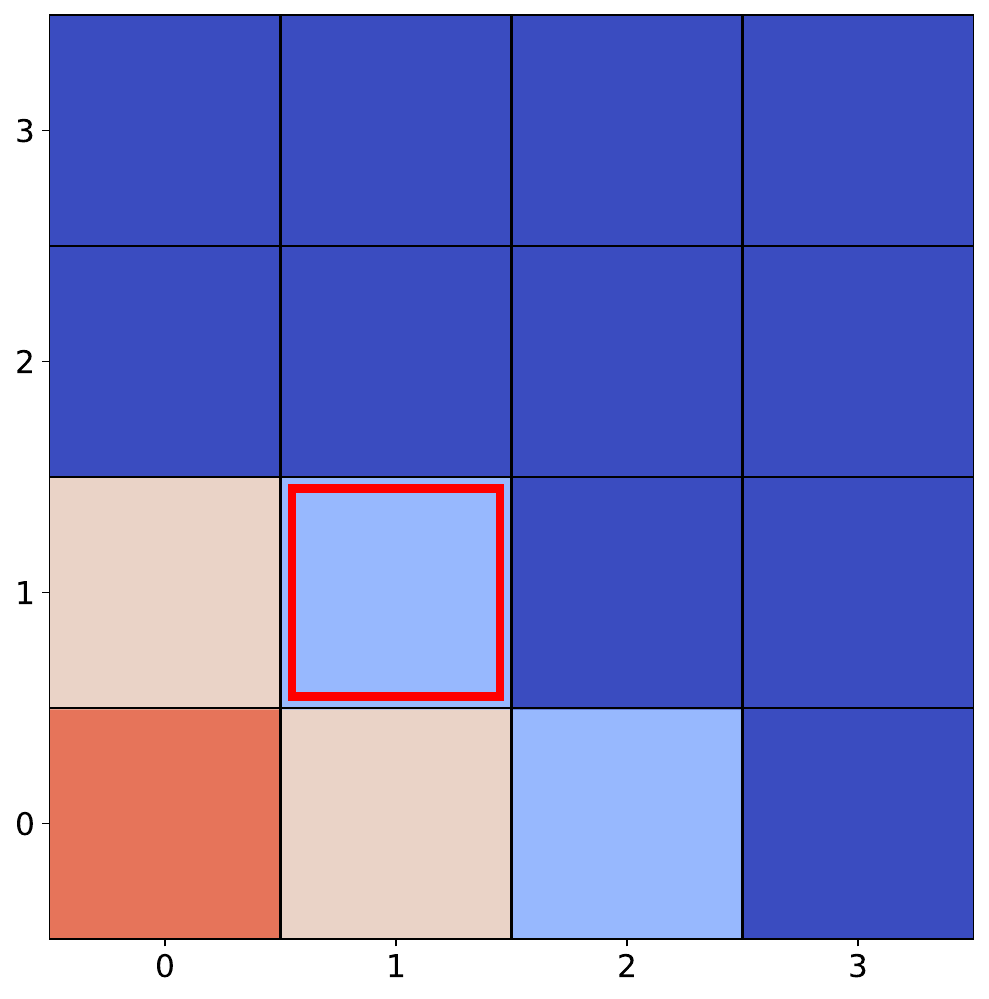}
        \textbf{One Point}
    \end{subfigure}
    \begin{subfigure}[b]{\oraclerowwidth}
        \centering
        \includegraphics[width=\textwidth]
        {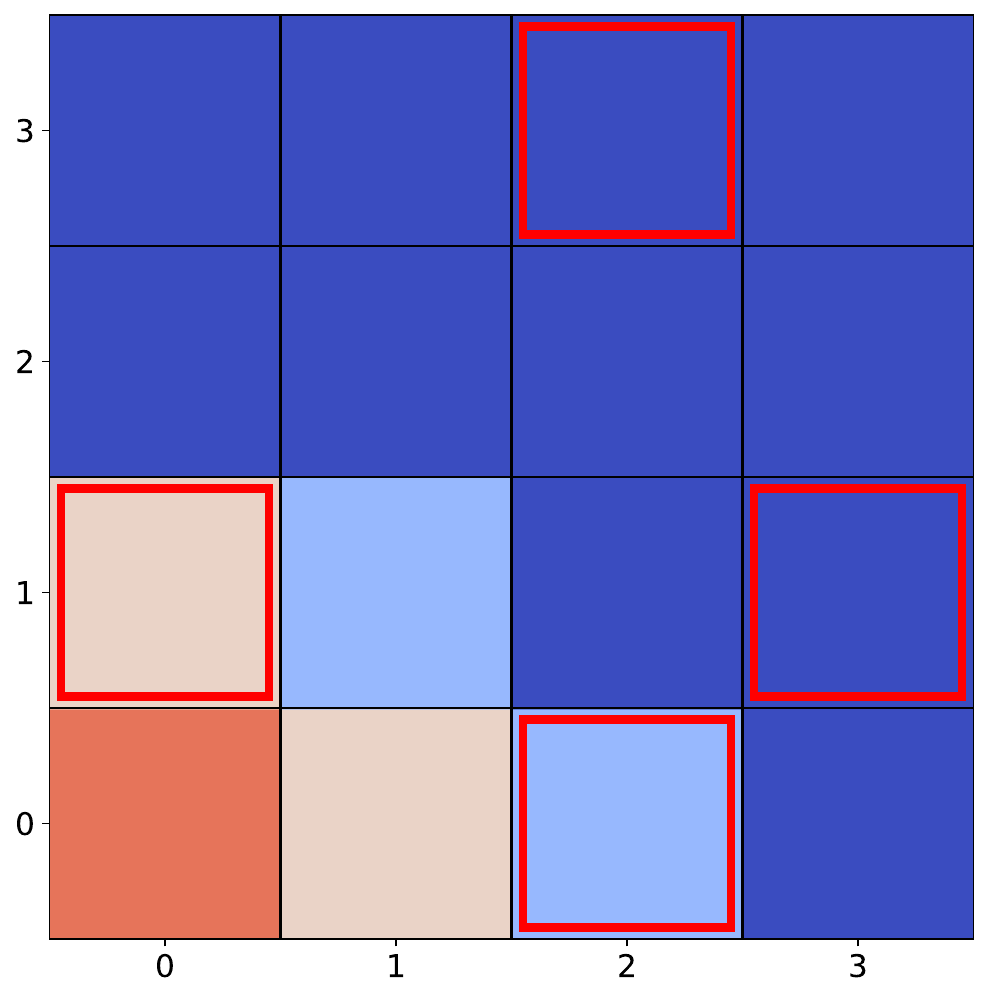}
        \textbf{Cloud}
    \end{subfigure}
    \begin{subfigure}[b]{\oraclerowwidth}
        \centering
        \includegraphics[width=\textwidth]
        {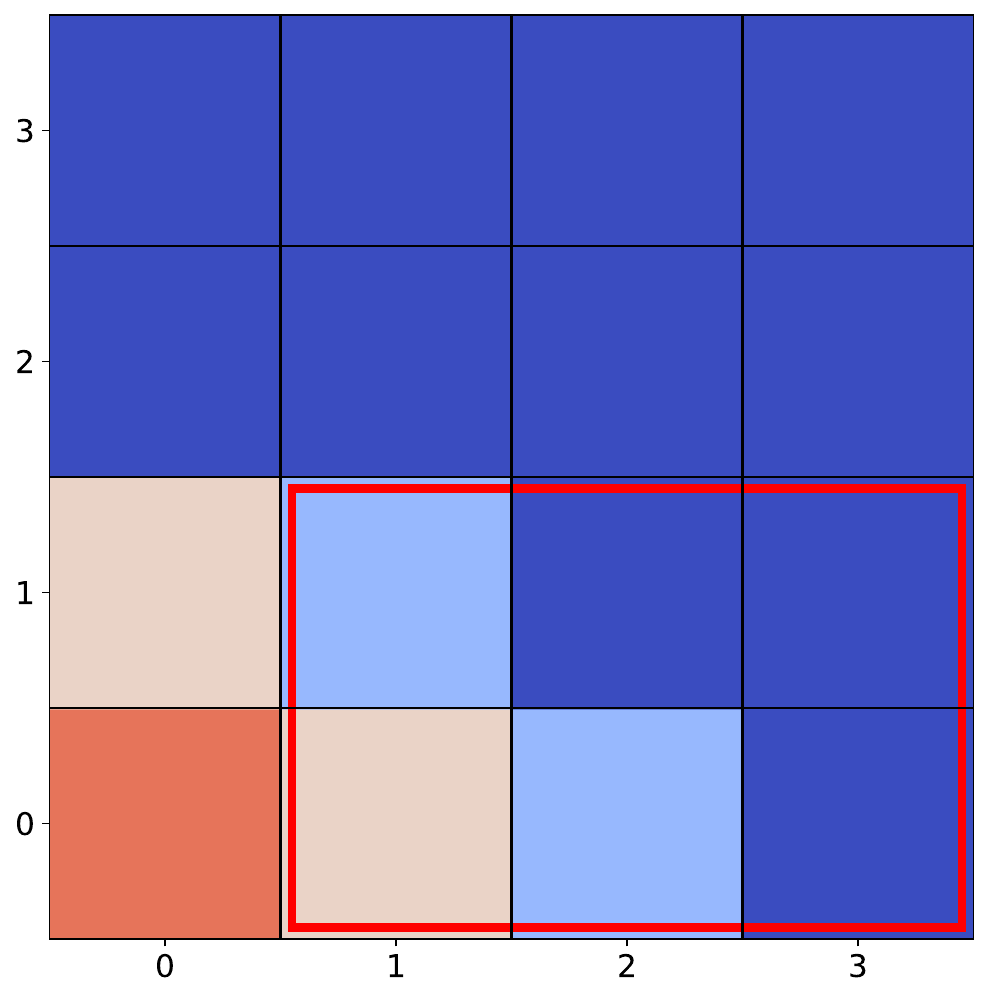}
        \textbf{Interval}
    \end{subfigure}

    \caption{Regions considered for the regional readout problem.}
    \label{fig:RegionsR}
\end{figure}

To evaluate the dependence of the readout cost on the target region, we consider four representative regions $R$, shown in Figure~\ref{fig:RegionsR}: \textit{Zero}, containing no probability mass; \textit{One Point}, consisting of a single lattice site with small probability mass; \textit{Cloud}, covering a localized density cloud; and \textit{Interval}, representing a larger contiguous region. 
For each region, the exact value of $P(R)$ is computed from the simulated output state and used as the reference value for the numerical evaluation.

The numerical study compares \gls{cs}, \gls{obpa}, and \gls{iqae}. 
Standard \gls{qae} is excluded from the numerical experiments because its reliance on \gls{qpe} and controlled powers of the Grover operator results in substantially deeper circuits as the target accuracy increases. 
For the present benchmark, these circuits exceed the practically accessible depth for classical circuit simulation and the coherence-time regime considered in the hardware-level analysis.
A numerical QAE study would therefore be restricted to accuracies that are not representative of the scaling regime of interest.

Since its $\mathcal{O}(\varepsilon^{-1})$ query complexity is established analytically in Section~\ref{sec:amplitude_readout}, standard QAE is retained in the theoretical comparison of Section~\ref{sec:cost_comparison}, while the quantitative circuit-level analysis focuses on \gls{cs}, \gls{obpa}, and \gls{iqae}.

\subsection{Cost Dependence on Accuracy and Confidence}
\label{sec:cost_dependence}

We first investigate whether the quantitative behavior of the readout methods is consistent with the asymptotic dependence on accuracy and confidence derived in Section~\ref{sec:problemformulation}. 
For this purpose, we refine the query-based cost measure by accounting for the depth of the circuits executed during the readout. 
We define the depth-weighted cost as
\begin{equation}
\label{eq:CompRT}
    \#\mathrm{RT}(\mathcal{M},\delta,\varepsilon)
    \approx
    \sum_i N_i(\mathcal{M},\delta,\varepsilon) D_i(\mathcal{M}),
\end{equation}
where $N_i$ denotes the number of shots executed with a circuit of depth $D_i$. 
For \gls{cs} and \gls{obpa}, all shots for a given region are performed with the same circuit, and \eqref{eq:CompRT} therefore reduces to
\begin{equation}
\label{eq:CompRT_sampling}
    \#\mathrm{RT}(\mathcal{M},\delta,\varepsilon)
    \approx
    \#\mathrm{S}(\mathcal{M},\delta,\varepsilon)
    D(\mathcal{M}).
\end{equation}
For IQAE, the circuit depth changes with the adaptively selected amplification level, and the individual contributions in~\eqref{eq:CompRT} are evaluated separately.

We analyze the dependence of this cost on $\varepsilon$ for fixed $\delta$ and on $\delta$ for fixed $\varepsilon$.

\paragraph{Sampling-based readout.}

For \gls{cs} and \gls{obpa}, we consider the shot numbers
\begin{equation}
\label{eq:sampling_shot_set}
    N\in
    \left\{
    10,\;50,\;100,\;500,\;1000,\;5000,\;10000,\;50000,\;100000
    \right\}.
\end{equation}
For each value of $N$, the experiment is repeated $1000$ times. 
The resulting estimates $\hat{P}(R)$ are compared with the reference value $P(R)$ obtained from the simulated output state, and the empirical frequency of the event
\begin{equation}
\label{eq:eventeps}
    \left|P(R)-\hat{P}(R)\right|\leq\varepsilon
\end{equation}
is used to determine the corresponding confidence level $1-\delta$.

In \gls{cs}, $\hat{P}(R)$ is obtained by measuring the complete output state and evaluating membership in $R$ classically. 
\gls{obpa} instead measures the flag qubit of the coherently marked state. 
As established in Section~\ref{sec:sampling_readout}, both methods therefore estimate the same Bernoulli probability and are expected to exhibit the same asymptotic dependence on $\varepsilon$ and $\delta$.

\begin{figure}[h!]
    \newlength{\scalingshotrowwidth}
    \setlength{\scalingshotrowwidth}{0.32\textwidth}
    \centering

    \begin{subfigure}[b]{\scalingshotrowwidth}
        \centering
        \includegraphics[width=\textwidth]
        {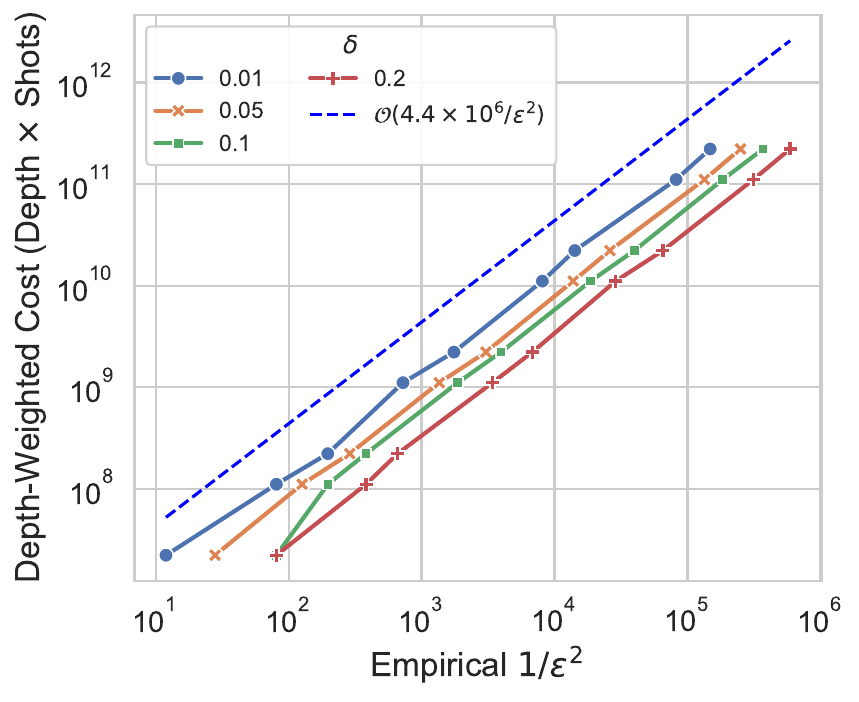}
        \caption{One Point}
        \label{fig:sampling-point-eps}
    \end{subfigure}
    \begin{subfigure}[b]{\scalingshotrowwidth}
        \centering
        \includegraphics[width=\textwidth]
        {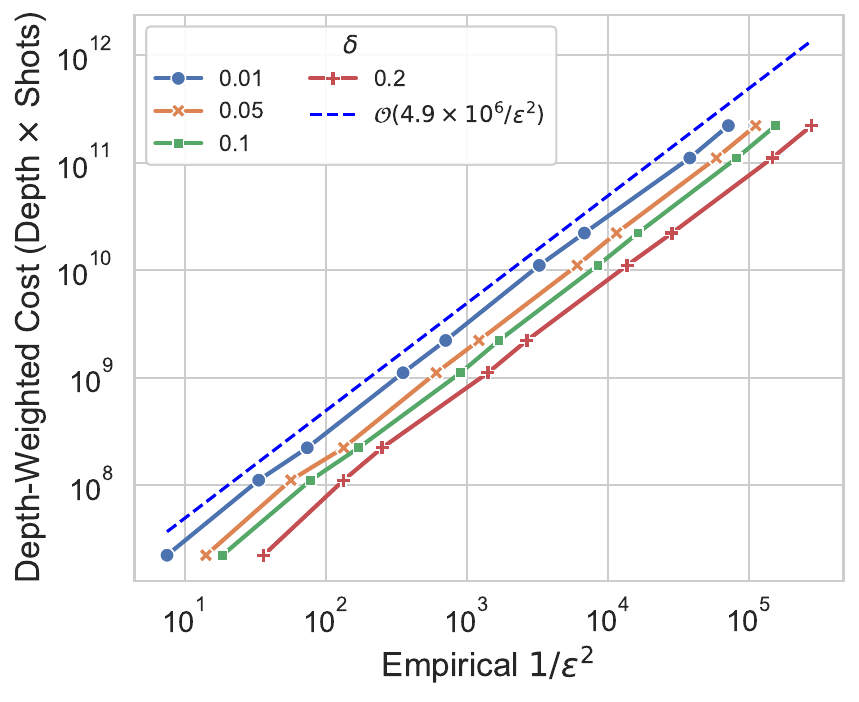}
        \caption{Cloud}
        \label{fig:sampling-cloud-eps}
    \end{subfigure}
    \begin{subfigure}[b]{\scalingshotrowwidth}
        \centering
        \includegraphics[width=\textwidth]
        {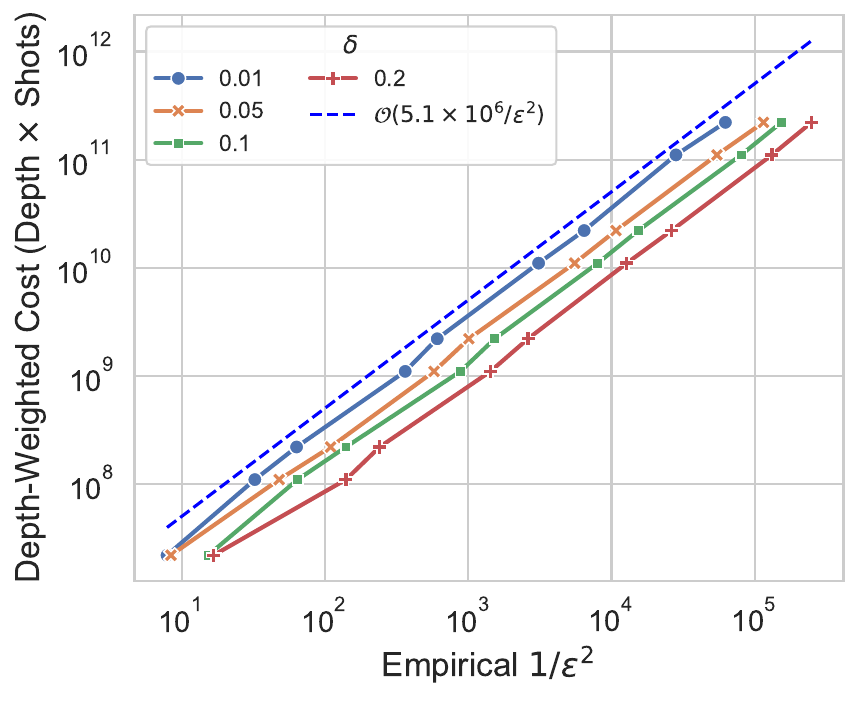}
        \caption{Interval}
        \label{fig:sampling-interval-eps}
    \end{subfigure}

    \caption{Depth-weighted cost of \gls{cs} as a function of
    $1/\varepsilon^2$ for three regions of interest and four values of
    $\delta$.}
    \label{fig:sampling-all-scalings_eps}
\end{figure}

\begin{figure}[h!]
    \setlength{\scalingshotrowwidth}{0.32\textwidth}
    \centering

    \begin{subfigure}[b]{\scalingshotrowwidth}
        \centering
        \includegraphics[width=\textwidth]
        {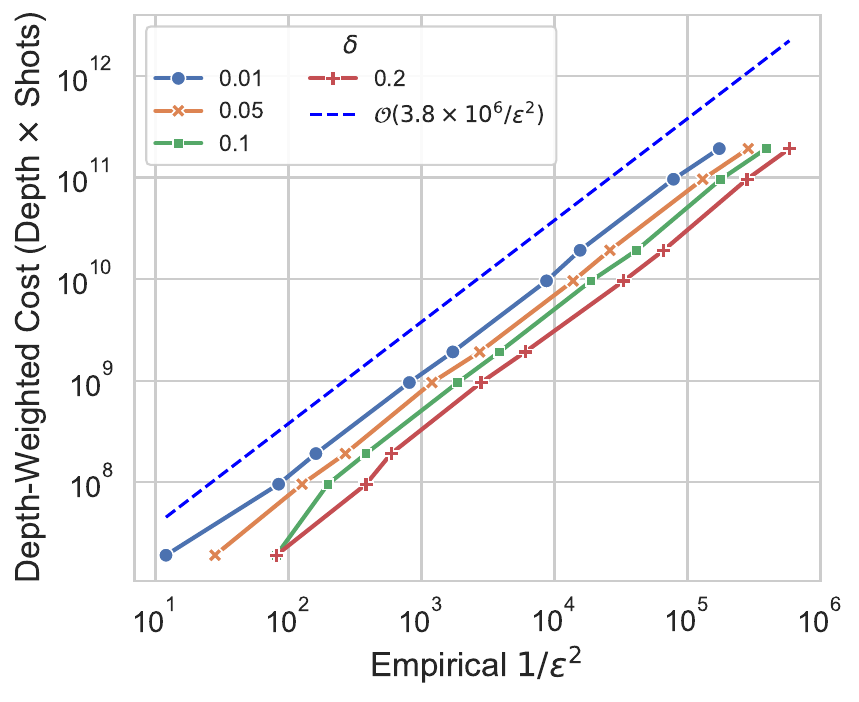}
        \caption{One Point}
        \label{fig:obpa-point-eps}
    \end{subfigure}
    \begin{subfigure}[b]{\scalingshotrowwidth}
        \centering
        \includegraphics[width=\textwidth]
        {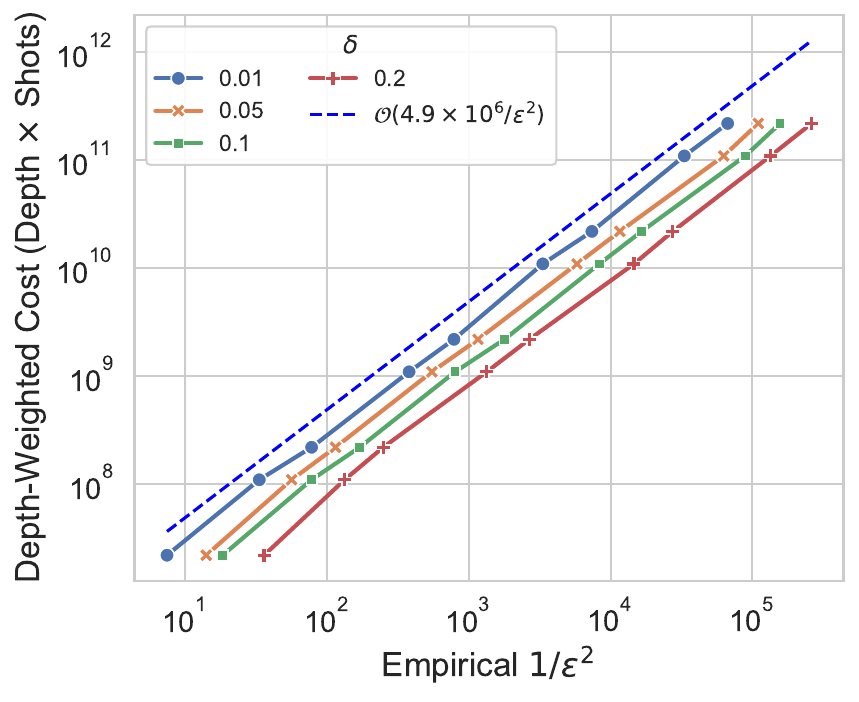}
        \caption{Cloud}
        \label{fig:obpa-cloud-eps}
    \end{subfigure}
    \begin{subfigure}[b]{\scalingshotrowwidth}
        \centering
        \includegraphics[width=\textwidth]
        {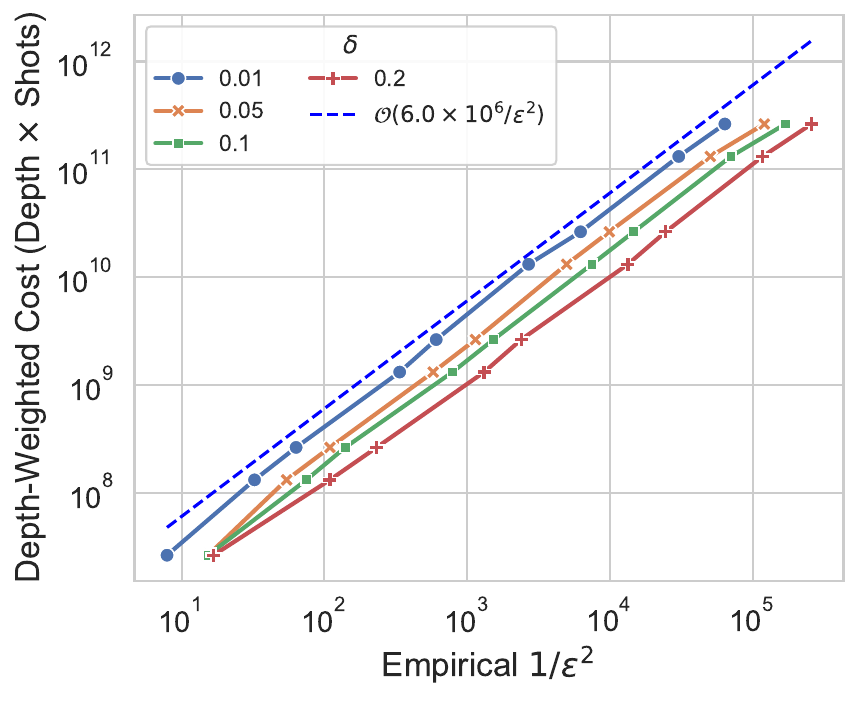}
        \caption{Interval}
        \label{fig:obpa-interval-eps}
    \end{subfigure}

    \caption{Depth-weighted cost of \gls{obpa} as a function of
    $1/\varepsilon^2$ for three regions of interest and four values of
    $\delta$.}
    \label{fig:obpa-all-scalings_epsilon}
\end{figure}

Figures~\ref{fig:sampling-all-scalings_eps} and \ref{fig:obpa-all-scalings_epsilon} show the dependence on accuracy.
For fixed $\delta$, the numerical results for both \gls{cs} and \gls{obpa} are consistent with the predicted $\mathcal{O}(\varepsilon^{-2})$ dependence. The target region affects the absolute cost but does not alter the asymptotic dependence on $\varepsilon$.

\begin{figure}[h!]
    \setlength{\scalingshotrowwidth}{0.32\textwidth}
    \centering

    \begin{subfigure}[b]{\scalingshotrowwidth}
        \centering
        \includegraphics[width=\textwidth]
        {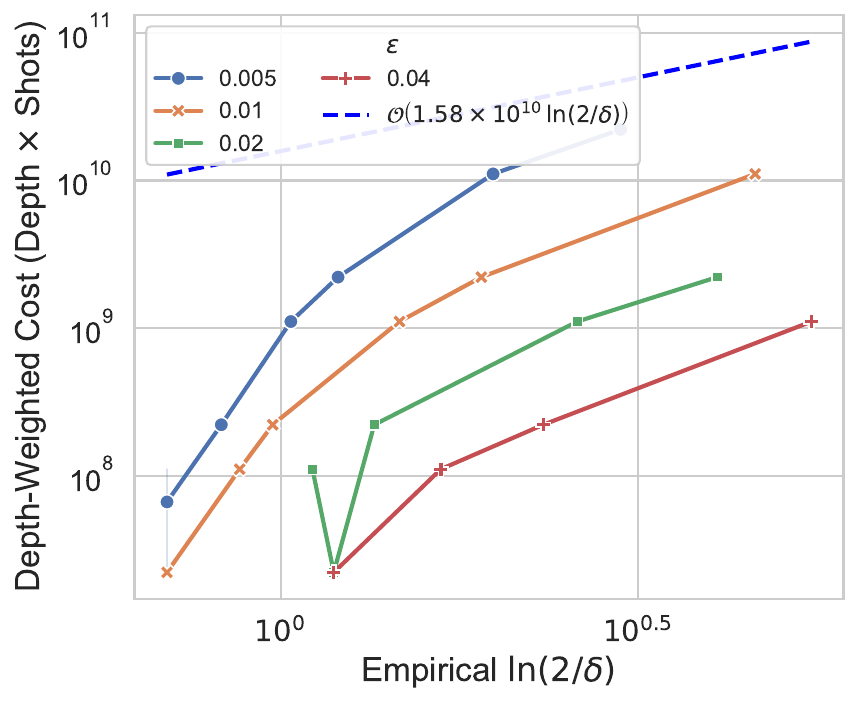}
        \caption{One Point}
        \label{fig:sampling-point-delta}
    \end{subfigure}
    \begin{subfigure}[b]{\scalingshotrowwidth}
        \centering
        \includegraphics[width=\textwidth]
        {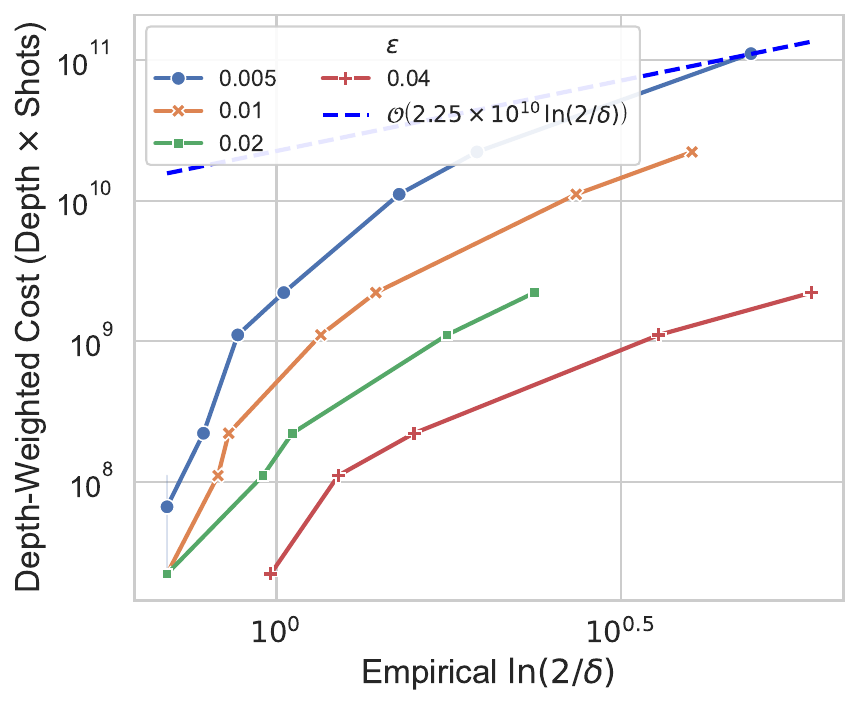}
        \caption{Cloud}
        \label{fig:sampling-cloud-delta}
    \end{subfigure}
    \begin{subfigure}[b]{\scalingshotrowwidth}
        \centering
        \includegraphics[width=\textwidth]
        {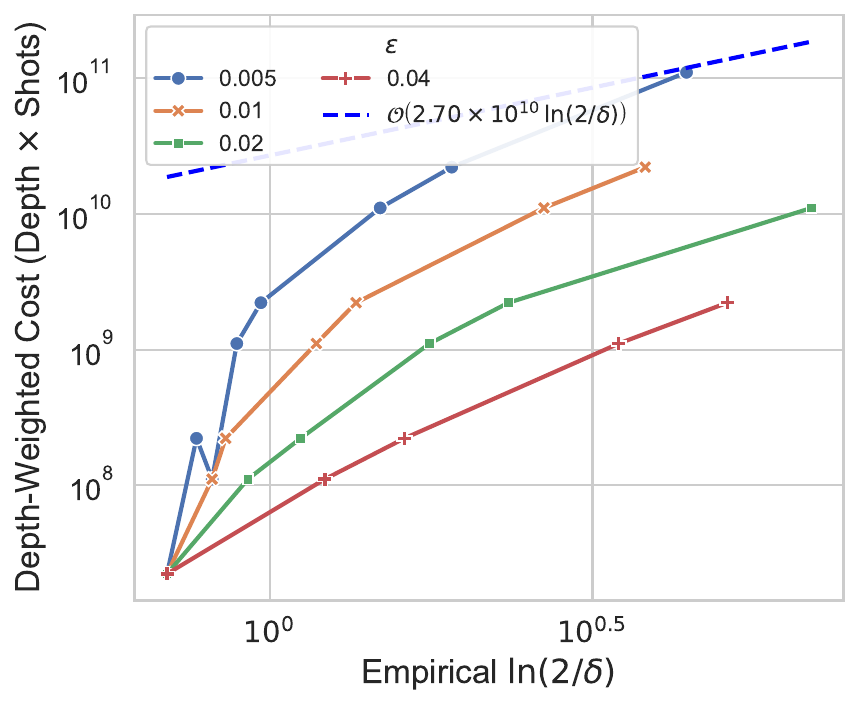}
        \caption{Interval}
        \label{fig:sampling-interval-delta}
    \end{subfigure}

    \caption{Depth-weighted cost of \gls{cs} as a function of
    $\ln(2/\delta)$ for three regions of interest and four values of
    $\varepsilon$.}
    \label{fig:sampling-all-scalings_delta}
\end{figure}

\begin{figure}[h!]
    \setlength{\scalingshotrowwidth}{0.32\textwidth}
    \centering

    \begin{subfigure}[b]{\scalingshotrowwidth}
        \centering
        \includegraphics[width=\textwidth]
        {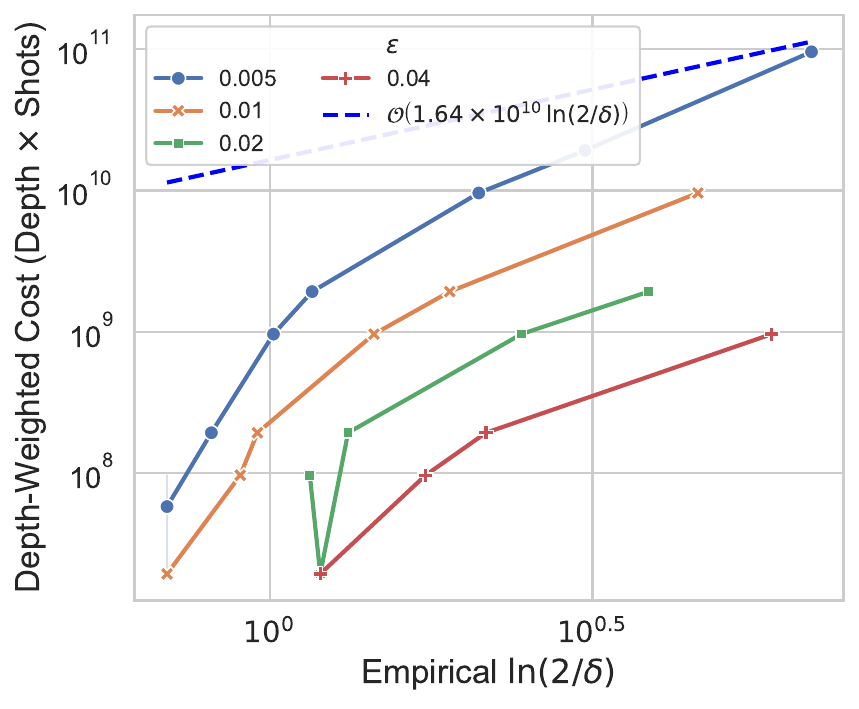}
        \caption{One Point}
        \label{fig:obpa-point-delta}
    \end{subfigure}
    \begin{subfigure}[b]{\scalingshotrowwidth}
        \centering
        \includegraphics[width=\textwidth]
        {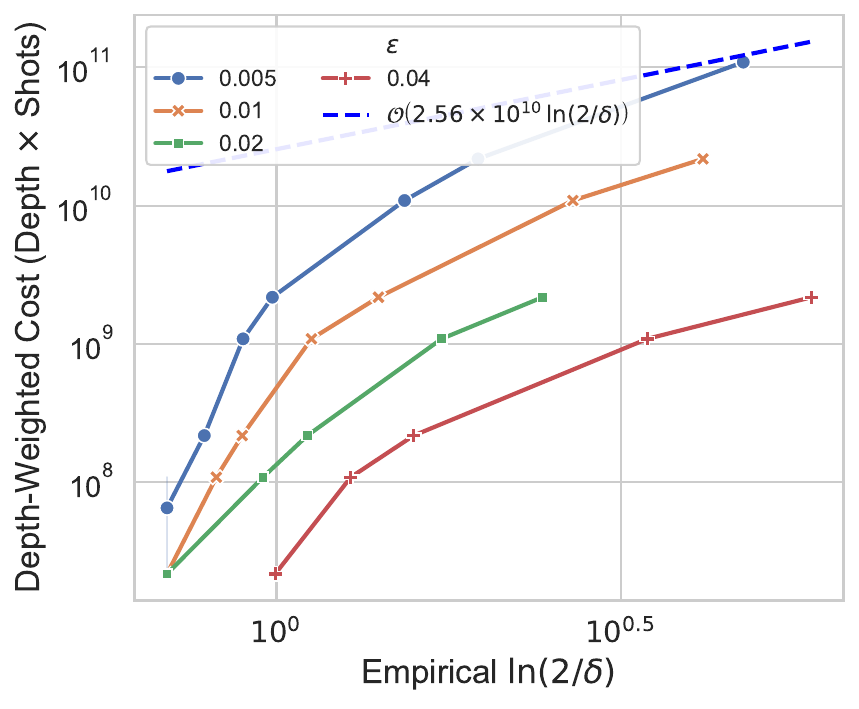}
        \caption{Cloud}
        \label{fig:obpa-cloud-delta}
    \end{subfigure}
    \begin{subfigure}[b]{\scalingshotrowwidth}
        \centering
        \includegraphics[width=\textwidth]
        {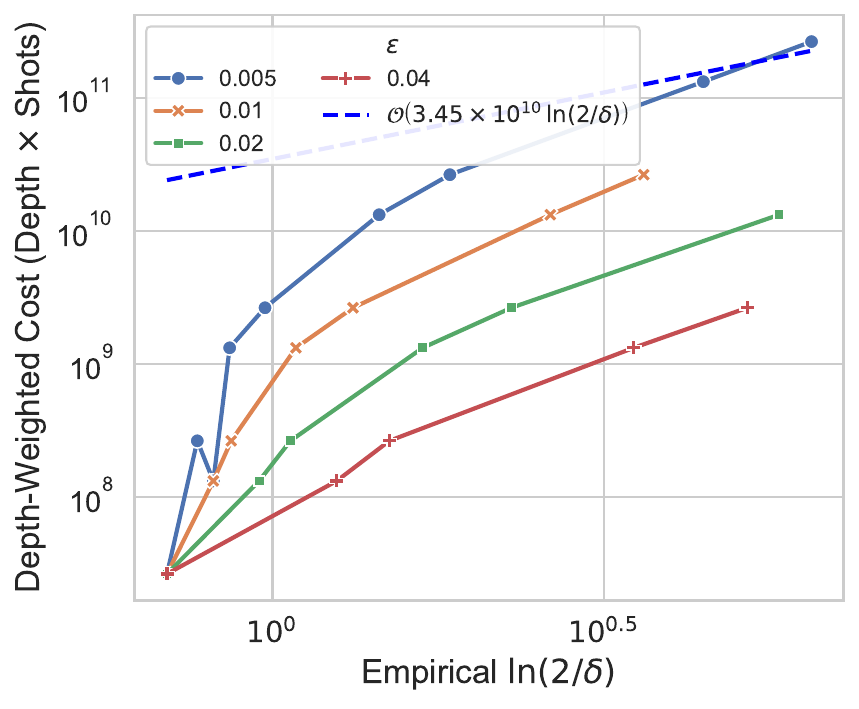}
        \caption{Interval}
        \label{fig:obpa-interval-delta}
    \end{subfigure}

    \caption{Depth-weighted cost of \gls{obpa} as a function of
    $\ln(2/\delta)$ for three regions of interest and four values of
    $\varepsilon$.}
    \label{fig:obpa-all-scalings_delta}
\end{figure}

Figures~\ref{fig:sampling-all-scalings_delta} and \ref{fig:obpa-all-scalings_delta} show the corresponding dependence on confidence. 
For small values of $\ln(2/\delta)$, both methods exhibit a pre-asymptotic regime. 
As the required confidence increases, the curves approach the predicted logarithmic dependence and become approximately linear and parallel as functions of $\ln(2/\delta)$.

For both methods, values with $\ln(2/\delta)>7.6$ are omitted because $1000$ independent repetitions resolve empirical failure probabilities only down to $\delta=10^{-3}$, corresponding to $\ln(2/\delta)\approx7.6$. 
The \textit{Zero} region is excluded from these scaling experiments because $P(R)=0$ is recovered exactly for both \gls{cs} and \gls{obpa}.

\paragraph{Iterative quantum amplitude estimation.}

For \gls{iqae}, the target accuracy $\varepsilon$ and confidence $1-\delta$ are specified directly as algorithmic inputs. 
In iteration $i$, IQAE executes $N_i$ shots of the circuit corresponding to the current amplification level, with circuit depth $D_i$. 
Its depth-weighted cost is therefore evaluated directly using~\eqref{eq:CompRT}.

\begin{figure}[h!]
    \setlength{\scalingshotrowwidth}{0.42\textwidth}
    \centering

    \begin{subfigure}[b]{\scalingshotrowwidth}
        \centering
        \includegraphics[width=\textwidth]
        {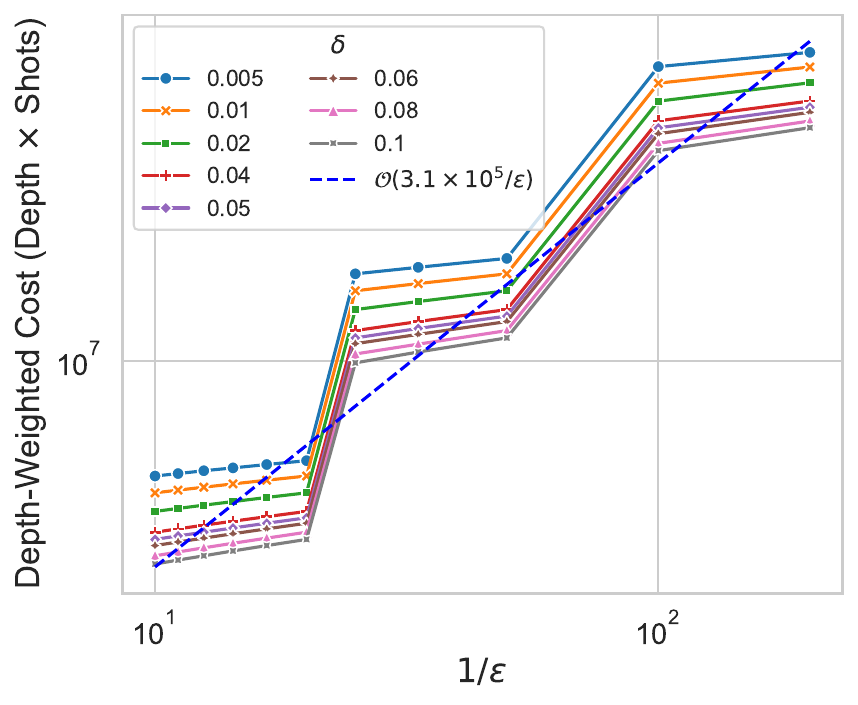}
        \caption{Zero}
        \label{fig:iqae-zero-eps}
    \end{subfigure}
    \begin{subfigure}[b]{\scalingshotrowwidth}
        \centering
        \includegraphics[width=\textwidth]
        {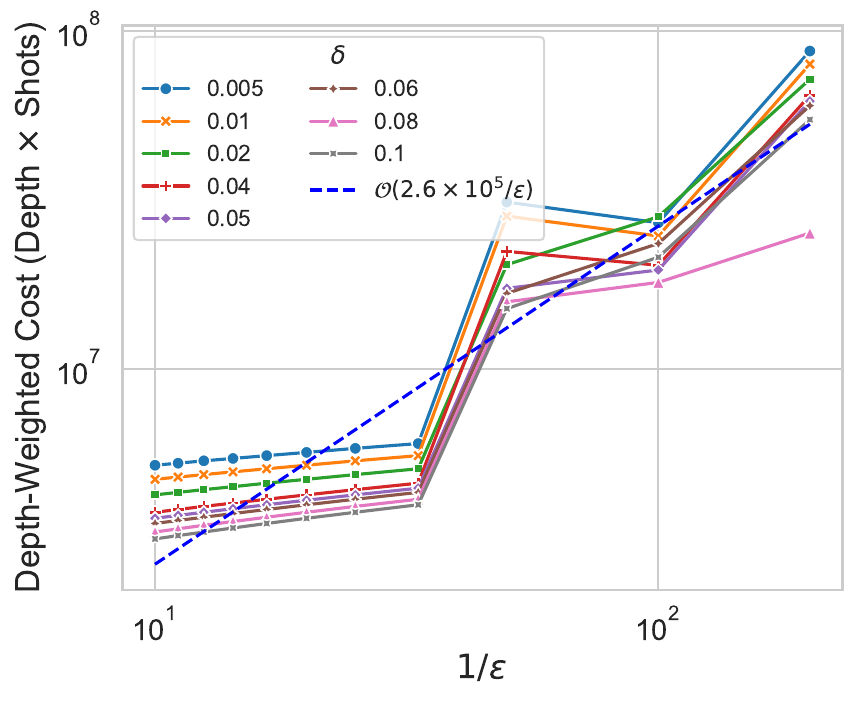}
        \caption{One Point}
        \label{fig:iqae-point-eps}
    \end{subfigure}
    \begin{subfigure}[b]{\scalingshotrowwidth}
        \centering
        \includegraphics[width=\textwidth]
        {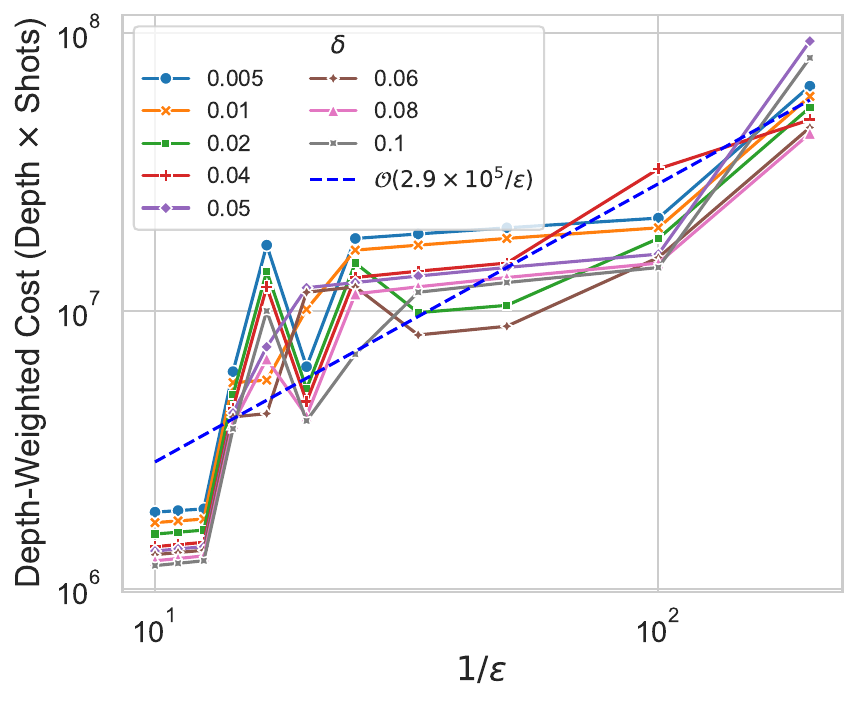}
        \caption{Cloud}
        \label{fig:iqae-cloud-eps}
    \end{subfigure}
    \begin{subfigure}[b]{\scalingshotrowwidth}
        \centering
        \includegraphics[width=\textwidth]
        {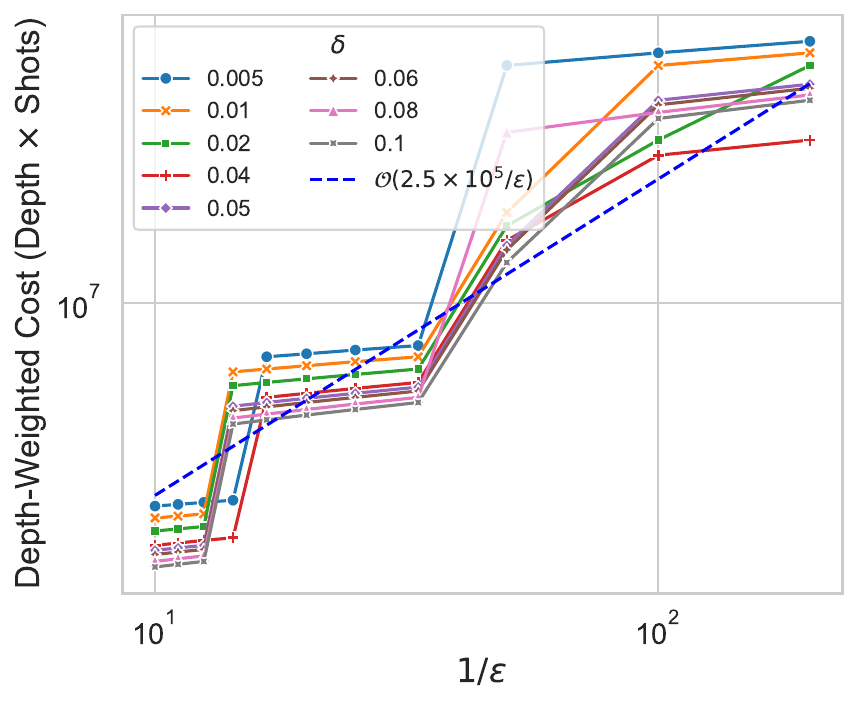}
        \caption{Interval}
        \label{fig:iqae-interval-eps}
    \end{subfigure}

    \caption{Depth-weighted cost of \gls{iqae} as a function of $1/\varepsilon$ for four regions of interest and eight values of $\delta$.}
    \label{fig:iqae-all-scalings_epsilon}
\end{figure}

\begin{figure}[h!]
    \setlength{\scalingshotrowwidth}{0.4\textwidth}
    \centering

    \begin{subfigure}[b]{\scalingshotrowwidth}
        \centering
        \includegraphics[width=\textwidth]
        {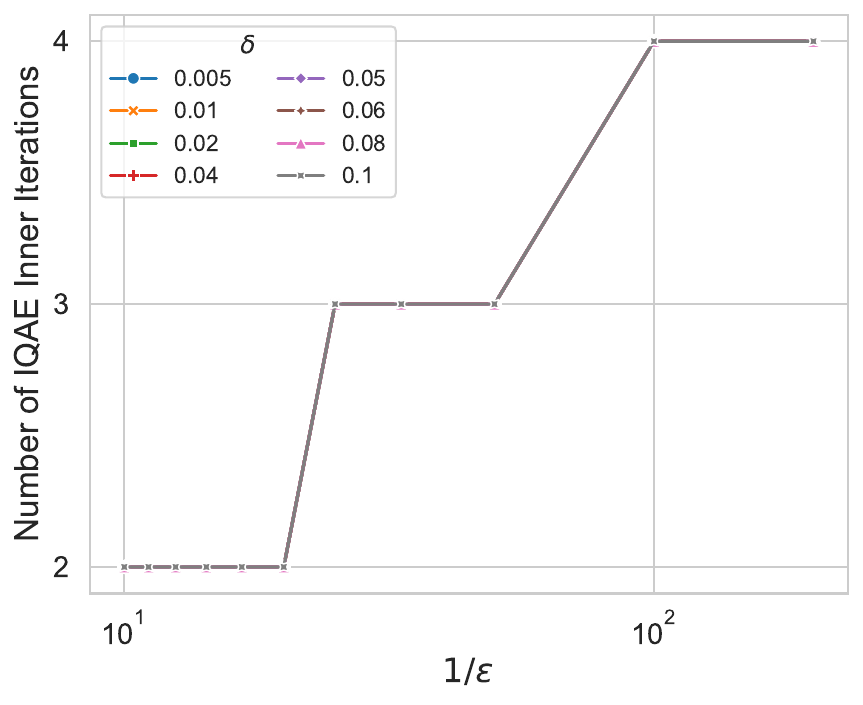}
        \caption{Zero}
        \label{fig:iqae-iterations-zero-eps}
    \end{subfigure}
    \begin{subfigure}[b]{\scalingshotrowwidth}
        \centering
        \includegraphics[width=\textwidth]
        {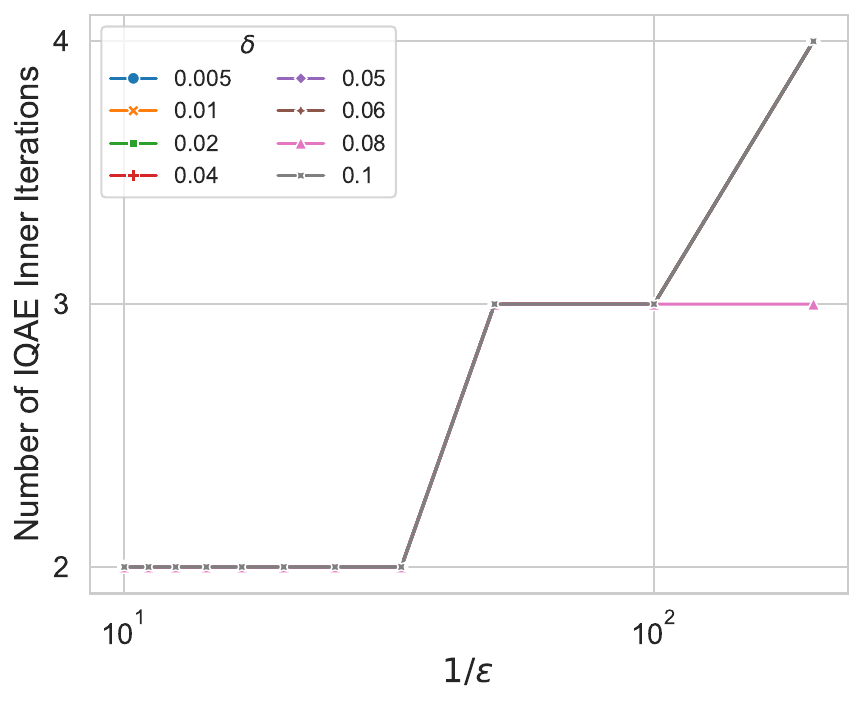}
        \caption{One Point}
        \label{fig:iqae-iterations-point-eps}
    \end{subfigure}
    \begin{subfigure}[b]{\scalingshotrowwidth}
        \centering
        \includegraphics[width=\textwidth]
        {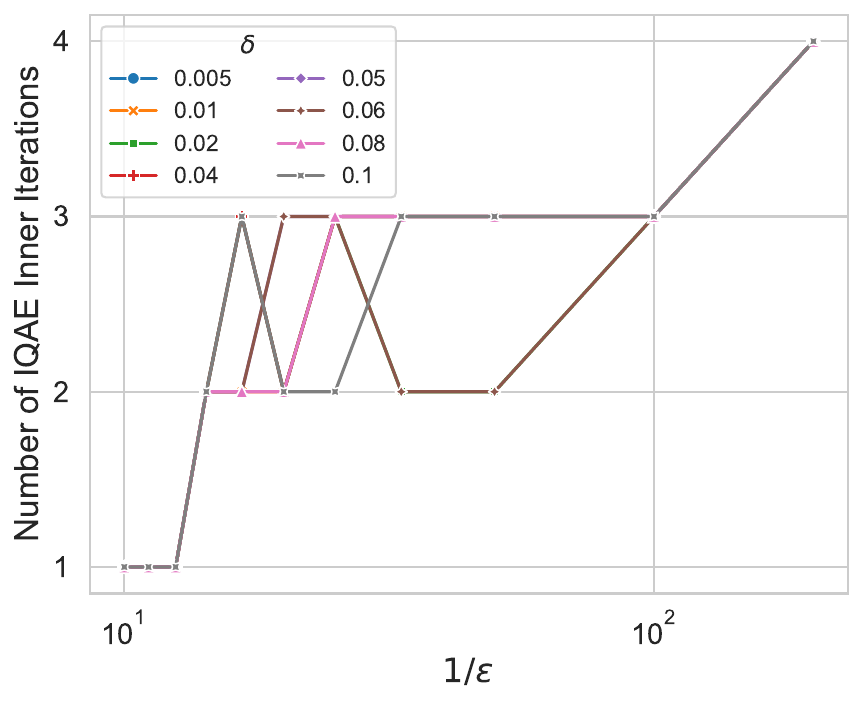}
        \caption{Cloud}
        \label{fig:iqae-iterations-cloud-eps}
    \end{subfigure}
    \begin{subfigure}[b]{\scalingshotrowwidth}
        \centering
        \includegraphics[width=\textwidth]
        {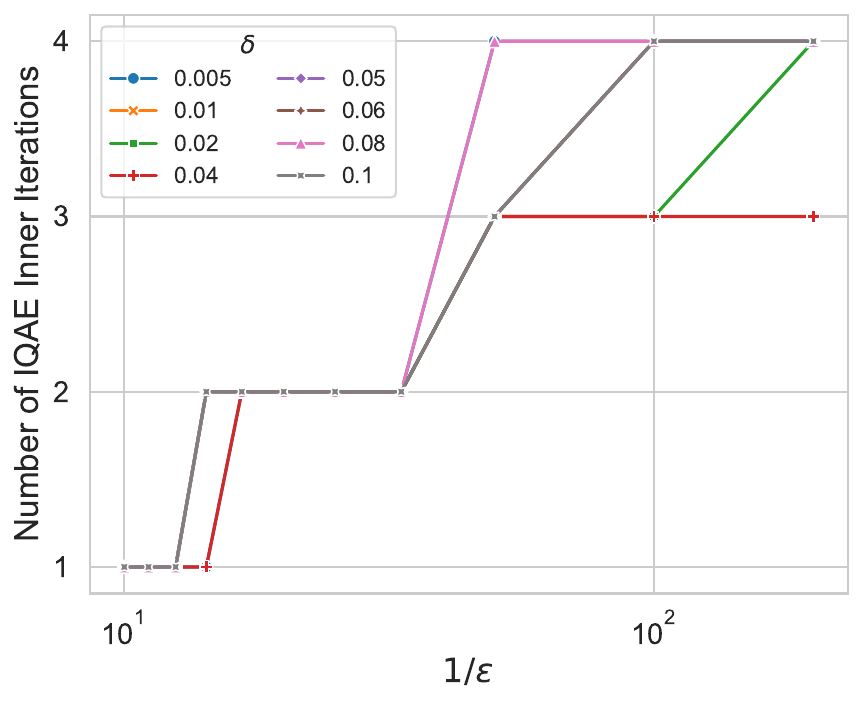}
        \caption{Interval}
        \label{fig:iqae-iterations-interval-eps}
    \end{subfigure}

    \caption{Number of \gls{iqae} iterations as a function of $1/\varepsilon$ for four regions of interest and eight values of $\delta$.}
    \label{fig:iqae-all-scalings_iterations}
\end{figure}

Figure~\ref{fig:iqae-all-scalings_epsilon} shows the dependence on accuracy. 
For fixed $\delta$, the overall growth is consistent with the $\mathcal{O}(\varepsilon^{-1})$ dependence derived in Section~\ref{sec:amplitude_readout}. 
In contrast to the sampling-based methods, however, the \gls{iqae} curves exhibit a piecewise structure and local non-monotonicity. 
These features result from discrete changes in the number of amplification iterations as $\varepsilon$ is varied.
Figure~\ref{fig:iqae-all-scalings_iterations} shows the corresponding stepwise changes in the iteration count, which give rise to the transitions observed in the accuracy-scaling curves.

\begin{figure}[h!]
    \setlength{\scalingshotrowwidth}{0.4\textwidth}
    \centering

    \begin{subfigure}[b]{\scalingshotrowwidth}
        \centering
        \includegraphics[width=\textwidth]
        {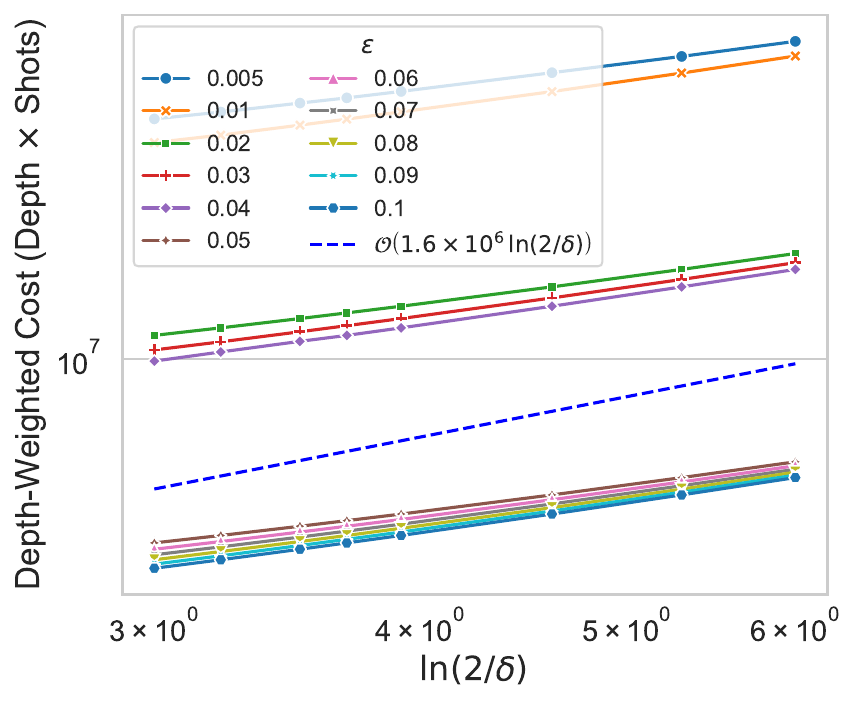}
        \caption{Zero}
        \label{fig:iqae-zero-delta}
    \end{subfigure}
    \begin{subfigure}[b]{\scalingshotrowwidth}
        \centering
        \includegraphics[width=\textwidth]
        {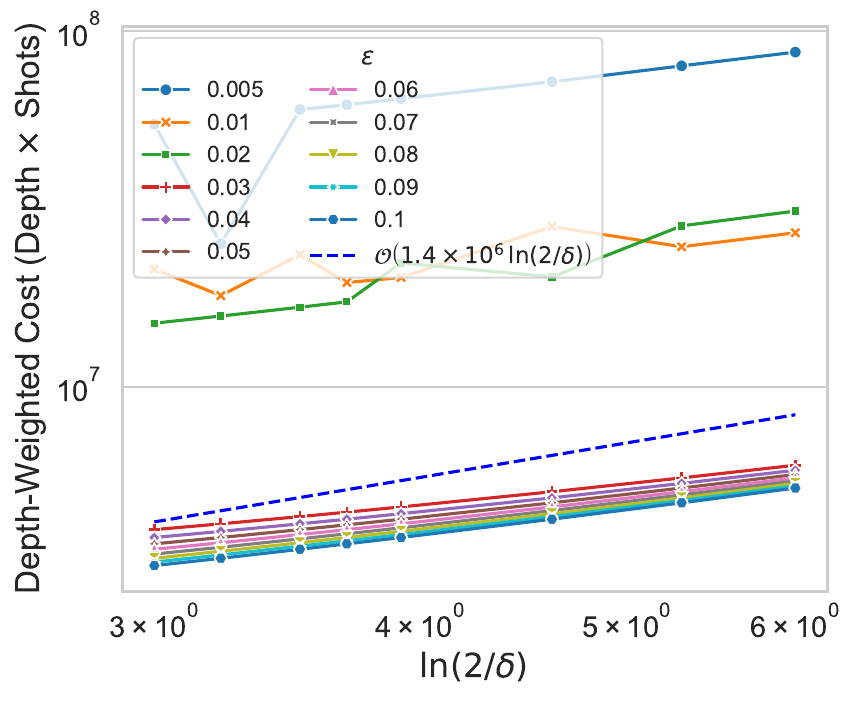}
        \caption{One Point}
        \label{fig:iqae-point-delta}
    \end{subfigure}
    \begin{subfigure}[b]{\scalingshotrowwidth}
        \centering
        \includegraphics[width=\textwidth]
        {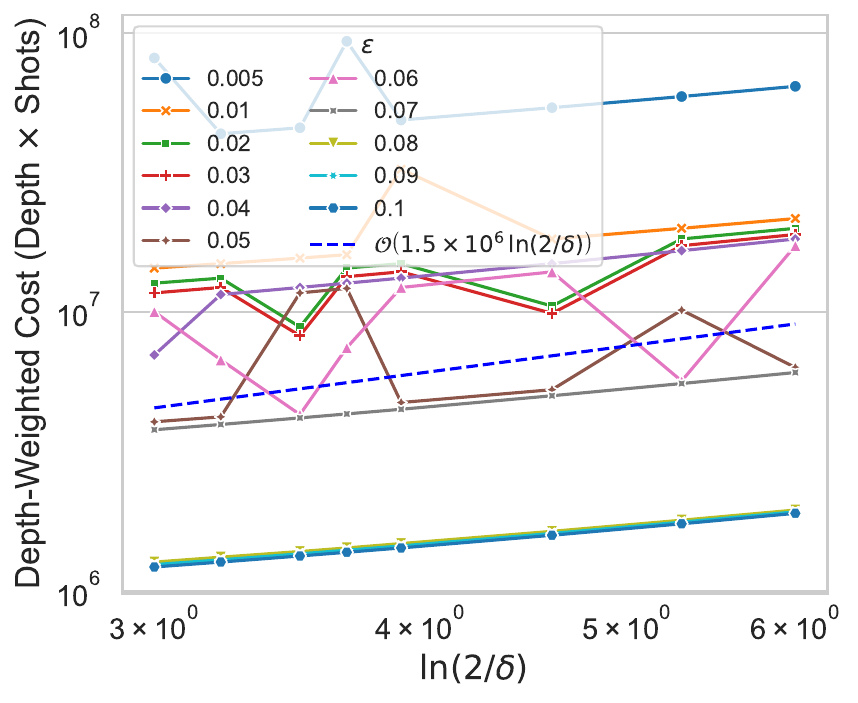}
        \caption{Cloud}
        \label{fig:iqae-cloud-delta}
    \end{subfigure}
    \begin{subfigure}[b]{\scalingshotrowwidth}
        \centering
        \includegraphics[width=\textwidth]
        {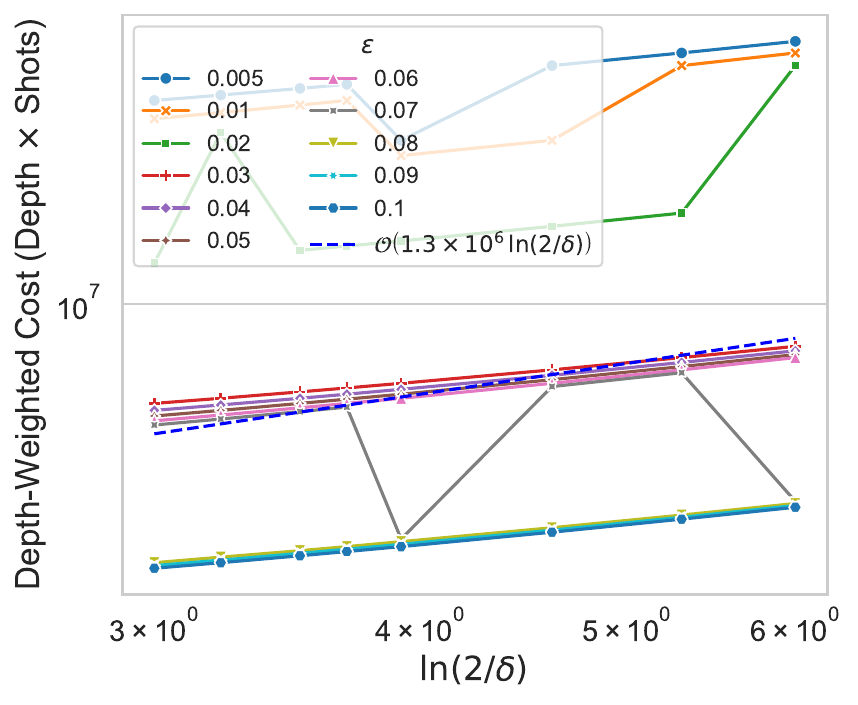}
        \caption{Interval}
        \label{fig:iqae-interval-delta}
    \end{subfigure}

    \caption{Depth-weighted cost of \gls{iqae} as a function of $\ln(2/\delta)$ for four regions of interest and eleven values of $\varepsilon$.}
    \label{fig:iqae-all-scalings_delta}
\end{figure}

For fixed $\varepsilon$, Figure~\ref{fig:iqae-all-scalings_delta} shows that the depth-weighted cost follows the predicted logarithmic dependence on the inverse failure probability.

Overall, the numerical results reproduce the qualitative scaling derived in Section~\ref{sec:problemformulation}. 
\gls{cs} and \gls{obpa} exhibit the $\mathcal{O}(\varepsilon^{-2})$ accuracy dependence characteristic of sampling-based estimation, while IQAE exhibits an approximately $\mathcal{O}(\varepsilon^{-1})$ dependence. 
All three methods show the predicted logarithmic growth with the inverse failure probability. 
The improved accuracy dependence of IQAE, however, is obtained through increasing amplification levels and correspondingly deeper circuits.

\subsection{Circuit Resources and Execution-Time Estimates}
\label{sec:circuit_resources}

The depth-weighted analysis in Section~\ref{sec:cost_dependence} accounts for differences in circuit complexity between the readout methods but does not directly translate these resources into physical execution times. 
We therefore complement the scaling analysis with circuit-level resource estimates and compare the resulting execution times with representative coherence times of superconducting quantum hardware.

For a circuit of depth $D$, we estimate the execution time from the duration of its elementary gate layers. 
This also assumes idealized parallel execution within each circuit layer, neglecting crosstalk, scheduling delays, and other overheads~\cite{yang2026parallelquantumgatesscalable,PRXQuantum.2.040348}.
Let $GT_1$ and $GT_2$ denote single- and two-qubit gates, respectively, with gate durations $ET(GT_1)$ and $ET(GT_2)$.
We define
\begin{equation}
\label{eq:ETGT}
    ET(\mathcal{M},GT,\varepsilon)
    =
    ET(GT)\,D(\mathcal{M},\varepsilon).
\end{equation}
Following~\cite{IQM_gate,gu2021fast}, we use
\[
ET(GT_1)=20.0\,\mathrm{ns},
\qquad
ET(GT_2)=40.0\,\mathrm{ns}.
\]
Assuming that the duration of each circuit layer lies between the two considered gate times, we obtain the following execution-time bounds within this simplified timing model,
\begin{equation}
\label{eq:execution_time_bounds}
    ET(\mathcal{M},GT_1,\varepsilon)
    \leq
    ET(\mathcal{M},\varepsilon)
    \leq
    ET(\mathcal{M},GT_2,\varepsilon).
\end{equation}

We compare these estimates with the superconducting-qubit coherence-time range of $872\,\mu\mathrm{s}$ to $967\,\mu\mathrm{s}$ reported by IQM~\cite{IQM_coherence}. This comparison provides an indication of whether the required coherent circuit depth is compatible with the considered hardware regime. 
It does not constitute a complete hardware runtime or feasibility analysis, since noise, measurement and reset times, control overhead, connectivity constraints, compilation overhead, and the additional resources required for quantum error correction are not included~\cite{campbell2017roads}.

\paragraph{\gls{cs} and \gls{obpa}.}

The circuit resources obtained using the resource-estimation tools of \texttt{Qrisp} are summarized in Table~\ref{tab:method_comparison}. 
The \gls{cs} circuit has a depth of $2216$ and is independent of the region $R$, since region membership is evaluated classically after measurement. 
This gives an estimated single-shot execution time between $44.320\,\mu\mathrm{s}$ and $88.640\,\mu\mathrm{s}$.

For \gls{obpa}, coherent region marking adds a region-dependent contribution to the circuit. 
Consequently, the circuit depth depends on the structure of $R$. 
Across the four regions considered here, the depth ranges from $1920$ for \textit{Zero} to $2632$ for \textit{Interval}, corresponding to execution-time estimates from $38.400\,\mu\mathrm{s}$--$76.800\,\mu\mathrm{s}$ for \textit{Zero} to $52.640\,\mu\mathrm{s}$--$105.280\,\mu\mathrm{s}$ for \textit{Interval}. 
Thus, although \gls{cs} and \gls{obpa} have identical asymptotic sampling complexity, their circuit-level costs need not be identical and depend on the implementation of the region-marking operation.

\begin{table}[h!]
    \centering
    \caption{Circuit resources and estimated single-shot execution
    times for \gls{cs} and \gls{obpa}. Execution-time bounds are obtained using
    gate durations of $20.0\,\mathrm{ns}$ and $40.0\,\mathrm{ns}$.}
    \label{tab:method_comparison}
    \begin{tabular}{lrrrrr}
        \toprule
        \textbf{Method}
        & \textbf{Depth}
        & \textbf{Gates}
        & \textbf{CNOT}
        & \textbf{$ET(GT_1)$ [$\mu$s]}
        & \textbf{$ET(GT_2)$ [$\mu$s]} \\
        \midrule
        CS                         & 2216 & 5425 & 2290 & 44.320 & 88.640 \\
        OBPA$_{\text{Zero}}$       & 1920 & 5716 & 2412 & 38.400 & 76.800 \\
        OBPA$_{\text{One Point}}$  & 1922 & 5724 & 2412 & 38.440 & 76.880 \\
        OBPA$_{\text{Cloud}}$      & 2178 & 6605 & 2778 & 43.560 & 87.120 \\
        OBPA$_{\text{Interval}}$   & 2632 & 6436 & 2704 & 52.640 & 105.280 \\
        \bottomrule
    \end{tabular}
\end{table}

For all considered regions, the estimated single-shot execution times of \gls{cs} and \gls{obpa} remain below the considered coherence-time range.

\paragraph{IQAE.}

The circuit requirements of IQAE differ fundamentally from those of \gls{cs} and \gls{obpa} because the amplification level increases during the iterative procedure. 
Table~\ref{tab:iqae_iteration_performance_metrics} reports the circuit depth, total gate count, and CNOT count for the first four IQAE iterations. 
The increase in amplification depth leads to a rapid growth in all three resource measures.

\begin{table}[h!]
    \centering
    \caption{Circuit depth, total gate count, and CNOT count for the
    first four \gls{iqae} iterations and the four considered regions
    of interest.}
    \label{tab:iqae_iteration_performance_metrics}
    \resizebox{\textwidth}{!}{%
    \begin{tabular}{lrrrrrrrrrrrr}
        \toprule
        & \multicolumn{3}{c}{\textbf{Iteration 1}}
        & \multicolumn{3}{c}{\textbf{Iteration 2}}
        & \multicolumn{3}{c}{\textbf{Iteration 3}}
        & \multicolumn{3}{c}{\textbf{Iteration 4}} \\
        \cmidrule(lr){2-4}
        \cmidrule(lr){5-7}
        \cmidrule(lr){8-10}
        \cmidrule(lr){11-13}
        \textbf{Region}
        & \textbf{Depth} & \textbf{Gates} & \textbf{CNOT}
        & \textbf{Depth} & \textbf{Gates} & \textbf{CNOT}
        & \textbf{Depth} & \textbf{Gates} & \textbf{CNOT}
        & \textbf{Depth} & \textbf{Gates} & \textbf{CNOT} \\
        \midrule
        Cloud
        & 2178 & 6605 & 2778
        & 5152 & 21478 & 8940
        & 15990 & 66097 & 27426
        & 49066 & 199894 & 82858 \\
        Interval
        & 2632 & 6436 & 2704
        & 5383 & 20953 & 8718
        & 16624 & 64496 & 26760
        & 50907 & 195113 & 80886 \\
        One Point
        & 1922 & 5724 & 2412
        & 4668 & 18835 & 7842
        & 24422 & 97501 & 40422
        & 73625 & 294134 & 121872 \\
        Zero
        & 1920 & 5716 & 2412
        & 4659 & 18803 & 7838
        & 14396 & 58080 & 24124
        & 44207 & 175847 & 72950 \\
        \bottomrule
    \end{tabular}%
    }
\end{table}

\begin{figure}[h!]
    \centering
    \includegraphics[width=0.5\textwidth]
    {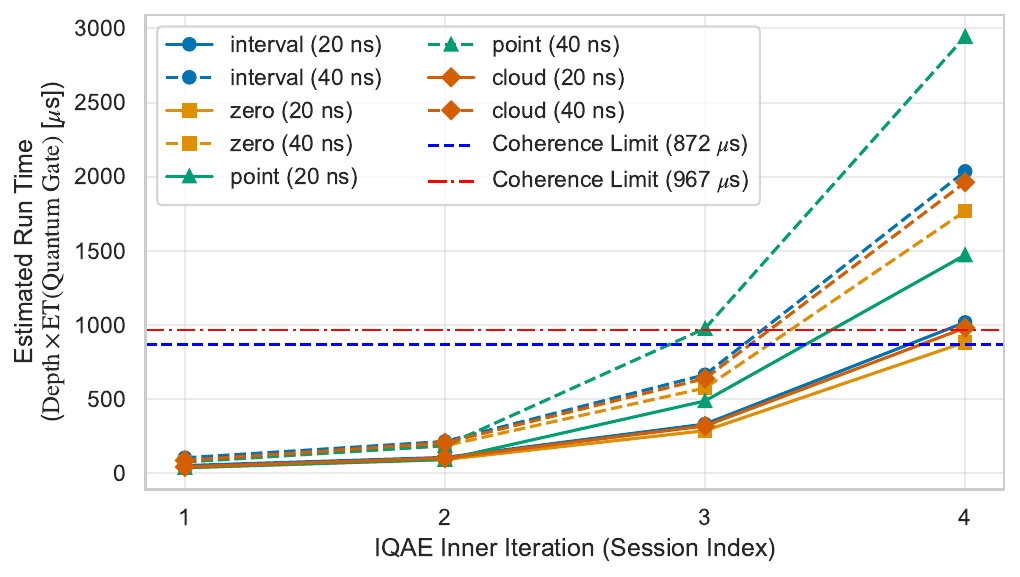}
    \caption{Estimated single-shot execution times of the first four
    \gls{iqae} iterations for the considered regions of interest. The
    bounds correspond to gate durations of $20.0\,\mathrm{ns}$ and
    $40.0\,\mathrm{ns}$; the horizontal lines indicate the considered
    coherence-time range.}
    \label{fig:iqae-execution-time}
\end{figure}

Figure~\ref{fig:iqae-execution-time} translates these depths into the corresponding execution-time estimates. 
The estimated execution times of the first three IQAE iterations remain below the considered coherence-time range, whereas the fourth iteration reaches or exceeds this range for several of the considered regions, depending on the assumed gate duration. 
Hence, the improved $\mathcal{O}(\varepsilon^{-1})$ query scaling of IQAE comes at the cost of increasingly deep coherent circuits as the target accuracy is tightened.

The circuit-level results therefore qualify the asymptotic comparison of Section~\ref{sec:cost_comparison}. 
\gls{cs} and \gls{obpa} require more shots as the target accuracy is increased but retain comparatively shallow, fixed-depth circuits. 
IQAE reduces the asymptotic dependence on the number of required oracle evaluations, but does so through amplification circuits whose depth increases with the requested accuracy. 
Consequently, the asymptotic query advantage of \gls{iqae} does not necessarily translate into an execution-time advantage on near-term quantum hardware; whether such an advantage is realized depends on the relative cost of repeated shallow circuits and fewer, but substantially deeper, amplified circuits.

%% file: conclusion.tex
\section{Conclusion and outlook}
\label{sec:conclusionandoutlook}

In this work, we investigated the regional readout problem for amplitude-encoded quantum solutions of partial differential equations (PDEs). 
We introduced a solver-independent formulation for estimating aggregated probability mass over prescribed regions and compared established readout methods, including CS, \gls{obpa}, \gls{qae}, and \gls{iqae}.
The theoretical analysis showed that CS and \gls{obpa} exhibit the same $\mathcal{O}(\varepsilon^{-2})$ accuracy dependence, whereas \gls{qae} and \gls{iqae} improve this dependence to $\mathcal{O}(\varepsilon^{-1})$, with logarithmic dependence on the inverse failure probability.
This comparison demonstrates that coherent region marking alone does not improve the asymptotic sampling complexity, while amplitude estimation provides an improved accuracy dependence.

To complement the theoretical analysis, we implemented a quantum transport solver for an advection problem using the high-level quantum programming framework \texttt{Qrisp}. 
The implementation supports one-, two-, and three-dimensional domains with periodic, simple-slip, and bounce-back boundary conditions. 
Its behavior was verified through classical state-vector simulations, while additional experiments investigated the scaling of circuit width and depth with spatial resolution and the number of time steps.
Using this solver as a benchmark, we quantitatively evaluated the dependence of the depth-weighted readout costs on accuracy and confidence. 
The numerical results were consistent with the predicted asymptotic behavior, with \gls{iqae} exhibiting additional piecewise and locally non-monotonic behavior arising from changes in the amplification levels.

The circuit-resource analysis further demonstrated that the improved query complexity of amplitude-estimation-based readout comes at the cost of increasingly deep coherent circuits.
While CS and \gls{obpa} require more measurements as the target accuracy increases, their circuit depths remain fixed for a given region. 
In contrast, \gls{iqae} requires deeper amplification circuits, which can substantially increase the coherent execution time. 
Comparing the estimated circuit durations with representative coherence times of superconducting quantum hardware showed that higher \gls{iqae} amplification levels approach or exceed the considered coherence-time range. 
These results indicate that improved asymptotic query complexity does not necessarily translate into a practical execution advantage. 
The comparison remains limited to idealized circuit-resource and execution-time estimates and does not account for noise, hardware connectivity, measurement overhead, or quantum error correction.

Several directions remain for future research. 
The present quantum transport implementation considers linear advection without nonlinear collision terms.
Extending the solver with linearized or block-encoded collision operators would enable the investigation of more general Boltzmann models. 
Further work could also examine alternative readout strategies, including quantum machine learning approaches, and assess their potential to extract local or global solution features with reduced circuit complexity. 
Finally, extending the quantitative analysis to noise-aware hardware models would provide a more comprehensive understanding of the practical cost of local readout in quantum PDE solvers.


%% file: appendix_hoeffding_inequality.tex
\section{Bernoulli experiments and Hoeffding inequality}
\label{sec:BernoulliHoeffding}

In this section, we derive a generic measurement complexity bound for estimating probabilities by repeated Bernoulli experiments. The result is used throughout the paper for both classical sampling and oracle-based probability aggregation. Let $p\in[0,1]$ denote a probability of interest and let
\[
\hat{p}
=
\frac{1}{N}
\sum_{i=1}^{N} X_i
\]
be its estimator obtained from $N$ independent Bernoulli experiments with
\[
X_i\in\{0,1\},
\qquad
\mathbb{E}[X_i]=p.
\]
Obviously, it holds that
\[
\mathbb{E}[\hat{p}]=p .
\]
To bound the probability
\[
\Pr\!\left[
\left|\hat{p}-p \right|
\ge
\varepsilon
\right]
=
\Pr\!\left[
\left|\hat{p}-\mathbb{E}[\hat{p}] \right|
\ge
\varepsilon
\right],
\]
one can use the Hoeffding inequality~\cite{hoeffding1963probability}. This inequality reads as follows: For a given $t>0$ and the sum $S_N$ of independent random variables $a_i \leq X_i \leq b_i$ it holds that:
\begin{equation}
    \label{eq:Hoeffding}
    \Pr\!\left[ \left| S_N - \mathbb{E}\left[S_N\right] \right| \geq t \right] \leq 2 \cdot \exp\left( -\frac{2t^2}{\sum_{i=1}^N \left(b_i-a_i \right)^2} \right).
\end{equation}
In case of a Bernoulli experiment with a probability $p>0$, we can set $a_i=0$ and $b_i=1$. Moreover, we have that 
$\mathbb{E}\left[S_N\right] = N \cdot p$. Setting $p=P\left(R\right)$ and $t = N \cdot \varepsilon$, it follows from \eqref{eq:Hoeffding}:
$$
\Pr\!\left[ \left| \hat{P}\left(R\right)-P\left(R\right)  \right| \geq \varepsilon \right]
\leq 2 \cdot \exp\left( -\frac{2N^2 \varepsilon^2}{N} \right).
$$
If $N$ solves the following equation
$$
\delta = 2 \cdot \exp\left( -\frac{2N^2 \varepsilon^2}{N} \right)
$$
the requirements listed in Problem \ref{problem:regional_readout} are fulfilled. 
Some simple computations yield:
\[
N
=
\left\lceil \frac{1}{2\varepsilon^2}
\ln\!\left(\frac{2}{\delta}\right) \right\rceil
=
\mathcal O\!\left(
\frac{1}{\varepsilon^2}
\ln\!\left(\frac{2}{\delta}\right)
\right).
\]
Consequently, any estimator based on repeated Bernoulli experiments satisfies the above measurement complexity.

%% file: appendix_iqae.tex
\section{Convergence analysis of IQAE}
\label{sec:proof-IQAE}
\begin{remark}
Compared with the proof of~\cite[Theorem 2]{roux2024accelerated}, we make two modifications:
\begin{itemize}
    \item[1.] We explicitly prove that the stopping index $I$ is finite, and hence that the while loop in Algorithm \ref{alg:algorithmIQAE} terminates after finitely many iterations.
    
    \item[2.] We reformulate the confidence analysis without assuming independence between the events $B_i$ and the random stopping index $I$. Instead, we use a conditional concentration argument with respect to the preceding iterations.
\end{itemize}
In addition, we resolve several minor notational and typographical inconsistencies. For convenience of the reader, we reproduce the parts of the argument from~\cite{roux2024accelerated} that are required for the subsequent analysis.
\end{remark}
\ \\
Algorithm \ref{alg:algorithmIQAE}, adapted from~\cite[Algorithm 1]{roux2024accelerated}, estimates an amplitude
$a\in[0,1]$ with prescribed accuracy $\varepsilon\in(0,1)$ and confidence
$1-\delta$. In the regional readout problem considered in this work,
$a=P(R)$. Writing
\[
a=\sin^2(\theta),
\qquad
\theta\in\left[0,\frac{\pi}{2}\right],
\]
the algorithm maintains an interval
$[\theta_{\ell,i},\theta_{u,i}]$ containing $\theta$. In iteration $i$, the amplification factor $K_i$ and the number of measurements $N_i$ are determined. The circuit
\[
QC\left(\frac{K_i-1}{2},N_i\right)
\]
performs $N_i$ measurements after $(K_i-1)/2$ amplification steps and returns the number $n_i$ of successful outcomes. The corresponding empirical probability is
\[
\hat{A}_i=\frac{n_i}{N_i}.
\]
Based on $\hat{A}_i$, the interval
$[\theta_{\ell,i},\theta_{u,i}]$ and the amplification factor $K_i$ are updated iteratively. The procedure terminates once
\[
\left|\theta_{u,i}-\theta_{\ell,i}\right|
\leq
2\varepsilon,
\]
and returns
\[
\hat{a}
=
\sin^2\left(
\frac{\theta_{\ell,i}+\theta_{u,i}}{2}
\right).
\]
The resulting accuracy, confidence, and complexity are established in Theorem \ref{thm:convIQAE} (see~\cite[Theorem 2]{roux2024accelerated}).

\begin{algorithm}
\caption{Basic algorithm of the IQAE.}
\label{alg:algorithmIQAE}
\begin{algorithmic}
    \Require Accuracy $\varepsilon \in (0,1)$, confidence $1 - \delta \in (0,1)$, Quantum circuit $QC$
    \ \\
    \Ensure Approximation $\hat{a} \in [0,1]$ of the amplitude $a \in [0,1]$
    \ \\
    \State $E = \frac{1}{2} \left(\sin^2\left(\frac{3}{7}\frac{\pi}{2}\right) - \sin^2\left(\frac{1}{3}\frac{\pi}{2}\right)\right)$, $F = \frac{1}{2}\arcsin{\sqrt{2E}}$, $C = \frac{4}{6F+\pi}$
    \State $i = 0$, $K_1 = 1$, $m_1 = 0$, $\theta_{\ell,0} = 0$, $\theta_{u,0} = \frac{\pi}{2}$
    \ \\
    \While{$\left|\theta_{u,i} - \theta_{\ell,i}\right| > 2\varepsilon$}
        \State $i = i + 1$
        \State $\delta_i = C \delta \varepsilon K_i$, \quad $N_i = \left\lceil \frac{1}{2E^2} \ln \frac{2}{\delta_i} \right\rceil$
        \State $n_i = QC\left(\frac{K_i-1}{2}, N_i\right)$, \quad $\hat{A}_i = \frac{n_i}{N_i}$
        \State Compute $\theta_{u,i}$ and $\theta_{\ell,i}$ such that:
        \State \quad $K_i \theta_{\ell,i}, \, K_i \theta_{u,i} \in \left[m_i \frac{\pi}{2}, (m_i+1)\frac{\pi}{2}\right]$ and 
        \State \quad $\sin^2(K_i \theta_{\ell,i}) = \max(\hat{A}_i-E, 0)$, $\sin^2(K_i \theta_{u,i}) = \min(\hat{A}_i+E, 1)$
        \State Find $L_i \in \{3, 5, 7\}$ and $m_{i+1} \in L_i m_i + \{0, \ldots, L_i-1\}$ such that:
        \State \quad $\left[L_i K_i \theta_{\ell,i}, \, L_i K_i \theta_{u,i}\right] \subset \left[m_{i+1}\frac{\pi}{2}, (m_{i+1}+1)\frac{\pi}{2}\right]$
        \State $K_{i+1} = L_i K_i$
    \EndWhile
    \ \\
    \State Final index of the while loop: $I=i$
    \State $\hat{a} = \sin^2\left(\frac{\theta_{\ell,i} + \theta_{u,i}}{2}\right)$
\end{algorithmic}
\end{algorithm}

\begin{theorem}
\label{thm:convIQAE}
Let $\varepsilon,\delta\in(0,1)$. Algorithm \ref{alg:algorithmIQAE} returns an estimate $\hat{a}$ of $a$ satisfying
\[
\Pr\!\left[
\left|\hat{a}-a\right|\leq\varepsilon
\right]
\geq
1-\delta.
\]
Moreover, its combined query cost satisfies
\[
\#\mathrm{Q}\left(\mathrm{IQAE},\delta,\varepsilon\right)
=
\mathcal{O}\left(
\frac{1}{\varepsilon}
\ln\left(\frac{2}{\delta}\right)
\right).
\]
\end{theorem}
\begin{notation}
Throughout this proof we denote by $[x, y]$ the closed interval with
end-points $x, y \in \mathbb{R}$, irrespective of whether $x \leq y$ or $y \leq x$.
\end{notation}
\begin{proof}
If $\varepsilon\geq\pi/4$, the stopping condition is
satisfied by the initial interval $[0,\pi/2]$.
The algorithm therefore terminates without performing
any measurements and returns $\hat{a}=1/2$.
Since
\[
|\hat{a}-a|\leq\frac12<\varepsilon
\]
for $\varepsilon\geq\pi/4$, the theorem holds
in this case with zero query cost.
In the following, we assume $\varepsilon<\pi/4$,
so that at least one iteration is executed.

In iteration $i$, the circuit
\[
n_i
=
QC\left(
\frac{K_i-1}{2},
N_i
\right)
\]
performs $N_i$ independent Bernoulli trials with success probability
\[
A_i
=
\sin^2(K_i\theta),
\]
and returns the number $n_i$ of successful outcomes. Hence,
\[
\hat{A}_i
=
\frac{n_i}{N_i}
\]
is an estimator of $A_i$. We define the event
\[
B_i
=
\left\{
\left|\hat{A}_i-A_i\right|
\leq E
\right\}.
\]
Let $I$ denote the random stopping index of Algorithm
\ref{alg:algorithmIQAE}, whose finiteness is established below.
For each $i\geq1$, let $S_i=\{I\geq i\}$ denote the event
that iteration $i$ is executed. We define
\begin{equation}
\label{eq:successful_iterations}
B=\bigcap_{i\geq1}(S_i^c\cup B_i).
\end{equation}

  \paragraph{The while loop terminates after a finite number of iterations}
  \ \\ \\
  As long as the stopping condition is not satisfied, Algorithm~\ref{alg:algorithmIQAE} increases
the amplification factor according to
\[
K_{i+1} = L_i K_i,
\qquad L_i \in \{3,5,7\}.
\]
Hence, after \(i\) nonterminating iterations,
\[
K_i \geq 3^{i-1}.
\]
Since
\[
\lvert \theta_{u,i} - \theta_{\ell,i} \rvert
\leq \frac{\pi}{2K_i},
\]
it follows that
\[
\lvert \theta_{u,i} - \theta_{\ell,i} \rvert
\leq \frac{\pi}{2 \cdot 3^{i-1}}.
\]
Therefore, there exists a finite \(I\) for which this quantity is at most
\(2\varepsilon\), and the while loop terminates after finitely many
iterations.
    
\paragraph{Lower and upper bounds for $\theta$}
\ \\ \\
The reason, why we are interested in events $B_i$ and in particular $B$, is due to the fact that if $B$ is observed, it holds that:
$$
\arcsin{ \sqrt{a} } = \theta \in \left[ \theta_{\ell,i}, \theta_{u,i} \right] \text{ for all } i \in \left\{1,\ldots,I\right\}.
$$
This statement can be shown in an inductive way with respect to $i$.
\begin{itemize}
    \item Induction base: $i=1$:
    Initially, the algorithm considers the interval
    $[0,\pi/2]$, with $K_1=1$ and $m_1=0$.
    After the first measurement, the interval
    $[\theta_{\ell,1},\theta_{u,1}]$ is updated.
    
    On the event $B_1$, we have
    $|\hat{A}_1-A_1|\leq E$, and therefore
    \begin{align*}
    \sin^2(\theta)
    &= A_1
    \in [\hat{A}_1-E,\hat{A}_1+E]\cap[0,1]
    =
    [\max(\hat{A}_1-E,0),
     \min(\hat{A}_1+E,1)]\\
    &=
    [\sin^2(\theta_{\ell,1}),
     \sin^2(\theta_{u,1})].
    \end{align*}
    
    Since $\sin^2$ is strictly increasing on $[0,\pi/2]$,
    it follows that
    $\theta\in[\theta_{\ell,1},\theta_{u,1}]$.
      \ \\
      \item Induction step: $i\rightarrow i+1$: Let us assume that 
      $\theta \in \left[ \theta_{\ell,i}, \theta_{u,i} \right]$ is true. In Algorithm \ref{alg:algorithmIQAE}, 
      $\theta_{\ell,i}$ and $\theta_{u,i}$ have the following properties:
      \begin{align*}
           K_i\theta_{\ell,i},\;K_i\theta_{u,i} &\in \left[ m_i \frac{\pi}{2}, \left(m_i+1\right) \frac{\pi}{2} \right] 
           \\
           \sin^2\left(K_i \theta_{\ell,i} \right) &= \max\left( \hat{A}_i-E,0\right),\; \sin^2\left(K_i \theta_{u,i} \right) = \min \left( \hat{A}_i+E,1\right)
      \end{align*}
      According to~\cite[Lemma 6]{roux2024accelerated}, one can find an $L_i \in \left\{3,5,7\right\}$ and \\$m_{i+1} \in L_im_i+\left\{0,\ldots,L_i-1\right\}$ such that
      $$
      \left[L_iK_i\theta_{\ell,i},L_iK_i\theta_{u,i}\right] \subset \left[m_{i+1} \frac{\pi}{2},\left(m_{i+1}+1\right) \frac{\pi}{2} \right]
      $$
      Using the induction hypothesis and $K_{i+1}=L_iK_i$, it follows:
      $$
      K_{i+1} \theta \in \left[ K_{i+1} \theta_{\ell,i},K_{i+1} \theta_{u,i} \right] \subset \left[m_{i+1} \frac{\pi}{2},\left(m_{i+1}+1\right) \frac{\pi}{2} \right].
      $$   
      The next iteration implies:
      $$
      K_{i+1} \theta_{\ell,i+1},K_{i+1} \theta_{u,i+1} \in \left[m_{i+1} \frac{\pi}{2},\left(m_{i+1}+1\right) \frac{\pi}{2} \right].
      $$
      If event $B$ is observed, it holds that $\left| \hat{A}_{i+1} - A_{i+1} \right| \leq E$ and one can show:
      \begin{align*}
      \sin^2\left( K_{i+1}\theta \right) &= A_{i+1} \in \left[ \hat{A}_{i+1}-E,\hat{A}_{i+1}+E\right] \cap \left[0,1\right] 
      = \left[ \max\left\{ \hat{A}_{i+1}-E,0\right\}, \min\left\{ \hat{A}_{i+1}+E,1\right\}\right] \\
      &= \left[ \sin^2\left( K_{i+1}\theta_{\ell,i+1} \right),\sin^2\left( K_{i+1}\theta_{u,i+1} \right)\right].
      \end{align*}
      Since $\sin^2$ is strictly monotone on $\left[m_{i+1}\frac{\pi}{2}, (m_{i+1}+1)\frac{\pi}{2}\right]$, and all three angles lie in this interval, it follows that $\theta\in[\theta_{\ell,i+1},\theta_{u,i+1}]$.
  \end{itemize}
  \paragraph{Proof of the approximation property}
  \ \\ \\
  Next, we show that $\left| \theta_{u,i}-\theta_{\ell,i}\right|\leq 2\varepsilon$ implies that $\left| \hat{a}-a \right|\leq\varepsilon$:
  $$
  \left| \hat{a}-a \right| = \left| \sin^2\left( \frac{\theta_{\ell,i}+\theta_{u,i}}{2} \right) - \sin^2 \left( \theta \right) \right| \leq \left| \frac{\theta_{\ell,i}+\theta_{u,i}}{2}-\theta \right| \leq \frac 12 \left| \theta_{\ell,i}-\theta_{u,i} \right|\leq \varepsilon. 
  $$
  Thereby, the first two inequalities can be justified because of 
  $$
  \left| \sin^2\left(x\right)-\sin^2\left(y\right) \right| \leq \left|x-y\right|, \;x,y \in \left[ 0,\frac{\pi}{2} \right],
  $$  
  which is a direct consequence of the mean value theorem and 
  $\theta \in \left[\theta_{\ell,i},\theta_{u,i}\right]$. After proving the approximation property of Algorithm \ref{alg:algorithmIQAE}, we next establish that the event $B$, which guarantees the accuracy of the final estimate, occurs with probability at least $1-\delta$.
  
  \paragraph{Estimation of the confidence level}
  \ \\ \\
  Let $\mathcal{F}_{i-1}$ denote the information generated during the first $i-1$ iterations of Algorithm \ref{alg:algorithmIQAE}. Conditional on $\mathcal{F}_{i-1}$ the values $K_i,\;N_i,$ $A_i = \sin^2\left(K_i\theta\right)$ and $\delta_i$ are determined and the quantum circuit $QC$ exerts $N_i$ i.i.d. Bernoulli experiments. Using the conditional Hoeffding inequality, we obtain: 
  \begin{align}
  \label{eq:PrBc}
  \Pr\!\left( \left. B_i^c \right| \mathcal{F}_{i-1} \right) &= \Pr\!\left( \left. \left| \hat{A}_i-A_i \right|>E  \right| \mathcal{F}_{i-1} \right)  \leq 
  2\exp\left(-2N_iE^2\right)
  \leq 2 \exp\left(-\ln \left(\frac{2}{\delta_i} \right)\right) = \delta_i.
  \end{align}
By the definition of $B$ in
\eqref{eq:successful_iterations}, we have
\[
B^c
=
\bigcup_{i\geq1}(S_i\cap B_i^c).
\]
Applying the union bound gives
\[
\Pr(B^c)
\leq
\sum_{i\geq1}\Pr(S_i\cap B_i^c).
\]
Since $S_i\in\mathcal{F}_{i-1}$, the conditional
probability bound \eqref{eq:PrBc} implies
\begin{align*}
\Pr(S_i\cap B_i^c)
&=
\mathbb{E}\left[
\mathbf{1}_{S_i}
\Pr(B_i^c\mid\mathcal{F}_{i-1})
\right]
\leq
\mathbb{E}\left[\mathbf{1}_{S_i}\delta_i\right].
\end{align*}
and thus, we get
\[
\Pr(B^c)
\leq
\mathbb{E}\left[
\sum_{i=1}^{I}\delta_i
\right].
\]
Using $\delta_i=C\delta\varepsilon K_i$ and the
amplification-factor bounds established in~\cite{roux2024accelerated}, we obtain
\begin{align*}
\sum_{i=1}^{I}\delta_i
&=
C\delta\varepsilon\sum_{i=1}^{I}K_i \leq
C\delta\left(
\frac{3F}{2}+\frac{\pi}{4}
\right) =\delta,
\end{align*}
where the last equality follows from
$C=4/(6F+\pi)$.
Therefore,
\[
\Pr(B^c)\leq\delta.
\]
Since the event $B$ implies
$|\hat{a}-a|\leq\varepsilon$, we conclude that
\[
\Pr\!\left(
|\hat{a}-a|\leq\varepsilon
\right)
\geq
\Pr(B)
\geq 1-\delta.
\]
  \paragraph{Estimation of the performance measure}
  \ \\ \\
  In a last step of the proof, we estimate the performance measure $\#\text{Q}\left(IQAE\right)$. For this purpose, we count the number of oracle applications and shots in each iteration. Considering Algorithm \ref{alg:algorithmIQAE}, in each iteration the oracle in $QC$ is applied $\left(K_i-1\right)/2$ with $N_i$ measurements or shots. This means that
  \begin{align*}
      \#\text{Q}\left(IQAE\right) &= \sum_{i=1}^I \frac{K_i-1}{2}N_i <  \frac 12 \sum_{i=1}^I K_i N_i \leq \frac{1}{4E^2} \sum_{i=1}^I K_i \ln \left( \frac{2}{\delta_i} \right) + \frac 12 \sum_{i=1}^I K_i \\
      &= \frac{1}{4E^2} \sum_{i=1}^I K_i \ln \left( \frac{2}{C \delta \varepsilon K_i} \right) + \frac 12 \sum_{i=1}^I K_i,
  \end{align*}
  due to the estimate:
  $$
  N_i = \left\lceil  \frac{1}{2E^2} \ln \left( \frac{2}{\delta_i} \right)\right\rceil \leq \frac{1}{2E^2} \ln \left( \frac{2}{\delta_i} \right) + 1.
  $$
  From Equation (11), (13) and (45) in~\cite{roux2024accelerated}, the following inequalities can be derived:
  $$
  K_i \leq \frac{1}{3^{I-1-i}} \frac{F}{\varepsilon} \leq \frac{F}{\varepsilon}< \frac{2}{C\varepsilon e} < \frac{2}{C \delta \varepsilon e},\;1\leq i <I \text{ and } K_I < \frac{\pi}{4\varepsilon} < \frac{2}{C\varepsilon e}< \frac{2}{C\delta\varepsilon e}.
  $$
  Exploiting the fact that the function
  $$
  g: \mathbb{R}_{>0} \rightarrow \mathbb{R},\;x \mapsto x \ln\left( c \cdot \frac{1}{x} \right),\;c \in \mathbb{R}_{>0},
  $$
  is monotonously increasing in $\left(0,c/e\right)$, we obtain for $x=K_i$ and $c= 2/(C\delta\varepsilon)$:
  \begin{align*}
       \#\text{Q}&\left(IQAE\right) < \\
       &\frac{1}{4E^2} \left(\sum_{i=1}^{I-1} K_i \ln \left( \frac{2}{C \delta \varepsilon} \cdot \frac{1}{K_i} \right) + K_I \ln \left( \frac{2}{C \delta \varepsilon} \cdot \frac{1}{K_I} \right) \right) + \frac 12 \sum_{i=1}^{I-1} K_i +\frac 12 K_{I} \\
       &\leq \frac{1}{4E^2 \varepsilon} \left( F \sum_{i=1}^{I-1}  \frac{1}{3^{I-1-i}} \ln \left( \frac{2}{C \delta \varepsilon} \frac{3^{I-1-i} \varepsilon}{F}\right) + \frac{\pi}{4} \ln\left( \frac{8}{C\delta \pi} \right) \right) \\
       &+\frac{1}{\varepsilon}\left( \frac F2 \sum_{i=1}^{I-1}  \frac{1}{3^{I-1-i}} + \frac{\pi}{8} \right).
   \end{align*}
   Reindexing the sums with $k=I-1-i$, extending the summation range by one nonnegative term, and applying the geometric series bounds, we obtain:
   \begin{align*}
      \#\text{Q}&\left(IQAE\right)  \leq \\
      &\frac{1}{4E^2 \varepsilon} \left( F \sum_{k=0}^{I-1}  \frac{1}{3^{k}} \ln \left( \frac{2}{C \delta \varepsilon}\frac{3^{k} \varepsilon}{F}\right) + \frac{\pi}{4} \ln\left( \frac{8}{C\delta \pi} \right) \right) +\frac{1}{\varepsilon}\left( \frac 12 F \sum_{k=0}^{I-1}   \frac{1}{3^{k}} + \frac{\pi}{8} \right) \\
       &\leq \frac{1}{4E^2 \varepsilon} \left( F \sum_{k=0}^{I-1}  \frac{1}{3^{k}} \ln \left( \frac{2}{C \delta F}\right) + F\sum_{k=0}^{I-1}  \frac{k}{3^{k}}  \ln \left( 3 \right) + \frac{\pi}{4} \ln\left( \frac{8}{C\delta \pi} \right) \right) \\
       &+\frac{1}{\varepsilon}\left( \frac 12 F \sum_{k=0}^{I-1}   \frac{1}{3^{k}} + \frac{\pi}{8} \right) \\
       &<\frac{1}{\varepsilon}\left( \frac{1}{4E^2}\left( \frac 32 F \ln \left( \frac{2}{C \delta F}\right) +  \frac 34 F \ln\left(3\right) + \frac{\pi}{4} \ln\left( \frac{8}{C\delta \pi} \right) \right) + \frac 34 F + \frac{\pi}{8} \right).
   \end{align*}
   All in all, it follows:
   $$
   \#\text{Q}\left(IQAE\right) = \mathcal{O} \left(\frac{1}{\varepsilon} \ln\left( \frac{2}{\delta} \right) \right).
   $$
\end{proof}

%% file: appendix_qrisp.tex
\section{Qrisp Overview}
\label{app:qrisp_overview}
In contrast to much of the current literature, which focuses on low-level qubit and gate-wise operations, this work utilizes the high-level quantum programming framework \texttt{Qrisp}~\cite{seidel2024qrispframeworkcompilablehighlevel}. 
The High-level quantum data types and the automatic uncomputation of ancillary registers are two especially important features of the framework for our implementation.

\subsection{High-Level Quantum Data Types}
\label{app:qrisp_data_type}
Because these high-level abstractions are central to our implementation, we first provide a formal definition of the \textit{quantum modulus}. A single qubit $\ket{\psi}$ is typically defined as
\begin{equation}
    \ket{\psi} = \alpha_0 \ket{0} + \alpha_1 \ket{1},
\end{equation}
where $\alpha_0, \alpha_1 \in \mathbb{C}$ and $|\alpha_0|^2 + |\alpha_1|^2 = 1$. 
Just as classical bits are aggregated to implement integers, qubits can be used to implement quantum integers and, more naturally, quantum moduli. 
This is because the unitary operations of quantum gates inherently map to periodic rotations, making modular arithmetic a native feature of the underlying Hilbert space~\cite{Palanisamy2025}.
We define a quantum modulus $\ket{\phi}$ with \textit{modulus} $N$ as the superposition
\begin{equation}
    \ket{\phi} = \sum_{j = 0}^{N - 1} \alpha_j \ket{j},
\end{equation}
where each $\alpha_i \in \mathbb{C}$ is a complex amplitude such that $\sum_{j=0}^{N-1} |\alpha_j|^2 = 1$. 
In this representation, the basis states of the register form a representation of the cyclic group $\mathbb{Z}_N$, where the dimension of the Hilbert space provides a natural boundary for arithmetic operations.

The addition of two such quantum moduli~\cite{draper2000additionquantumcomputer}, $\ket{x}$, and $\ket{y}$ involves a unitary transformation $U_{\text{add}}$ that maps the basis states according to the group operation of $\mathbb{Z}_N$
\begin{equation}
    U_{\text{add}} \ket{x}\ket{y} = \ket{x}\ket{x \oplus_N y},
\end{equation}
where $\oplus_N$ denotes addition modulo $N$. 
Because of the linearity of quantum mechanics, applying this operator to a superposition of states performs a parallel summation across all basis components simultaneously. 
Furthermore, the modular nature of the register ensures that any sum exceeding $N-1$ naturally wraps around to the beginning of the group. 
This allows the operation to remain reversible and unitary, avoiding the information loss typically associated with classical integer overflow.
Consequently, the subtraction operation $U_{\text{sub}}$ is implemented simply as the inverse of $U_{\text{add}}$, following the same cyclic logic in the reverse direction.

Consider an example using two quantum moduli with $N=4$. 
We want to add a register in state $\ket{3}$ to a register in state $\ket{2}$. 
The modular addition operation $\oplus_4$ performs the following steps
\begin{align*}
    \text{Initial State}: & \ket{3} \ket{2}, \\
    \text{Apply } U_{\text{add}}: & \ket{3} \ket{2 \oplus_4 3}, \\
    \text{Calculation}: & \text{ } 2 + 3 = 5 \equiv 1 \pmod 4 ,\\
    \text{Final State}: & \ket{3} \ket{1} .
\end{align*}
If the registers are in a superposition, the linearity of the quantum modulus allows for parallel addition
\begin{equation*}
    U_{\text{add}} \left( \frac{\ket{0} + \ket{1}}{\sqrt{2}} \right) \ket{2} = \frac{1}{\sqrt{2}} \left( \ket{0}\ket{2} + \ket{1}\ket{3} \right).
\end{equation*}

\subsection{Automatic Uncomputation and Resource Management}
\label{app:qrisp_uncomputation}
In addition to high-level quantum data types, \texttt{Qrisp} provides automatic
uncomputation and ancilla management. Intermediate registers are frequently
introduced in quantum algorithms to evaluate conditional logic or store
temporary results. Since quantum information cannot be discarded arbitrarily,
these ancillary qubits must be returned to their initial state before the
computation terminates.

The removal of intermediate computations through inverse circuit execution is
commonly referred to as \emph{uncomputation}~\cite{uncomputation-10.1007/978-3-031-38100-3_11}. 
Given an ancilla register
generated by a reversible computation, the adjoint operation can be applied to
restore the ancilla to the $\ket{0}$ state, removing residual entanglement and
allowing the qubits to be reused.

\texttt{Qrisp} automates this process at the level of the high-level program
representation. Consequently, temporary registers can often be allocated and
released transparently, reducing manual circuit management and limiting qubit
overhead. This functionality is particularly important for large quantum
algorithms, where uncontrolled accumulation of ancilla qubits would otherwise
significantly increase resource requirements.

While many intermediate computations can be uncomputed automatically, certain
algorithms require specialized uncomputation strategies when the underlying
state has been modified after the ancilla was created, see also Appendix~\ref{app:quantum_lbm}                                                  

%% file: appendix_lbm.tex
\section{Transport problem and lattice Boltzmann discretization}
\label{app:lbm_mathematical_background}

\begin{figure}[h]
    \centering
    \begin{minipage}[c]{0.35\textwidth}
        \centering
        \begin{subfigure}[h]{\textwidth}
            \centering
            \includegraphics[width=0.9\textwidth]{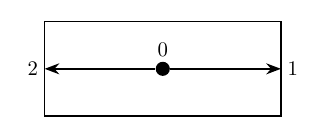}
            \caption{D1Q3}
            \label{fig:d1q3}
        \end{subfigure}
        
        \vspace{1.5em} 
        
        \begin{subfigure}[h]{\textwidth}
            \centering
            \includegraphics[width=0.9\textwidth]{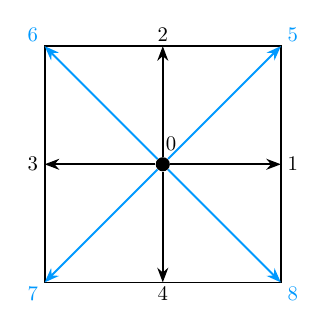}
            \caption{D2Q9}
            \label{fig:d2q9}
        \end{subfigure}
    \end{minipage}%
    \hfill
    \begin{minipage}[c]{0.6\textwidth}
        \centering
        \begin{subfigure}[h]{\textwidth}
            \centering
            \includegraphics[width=0.8\textwidth]{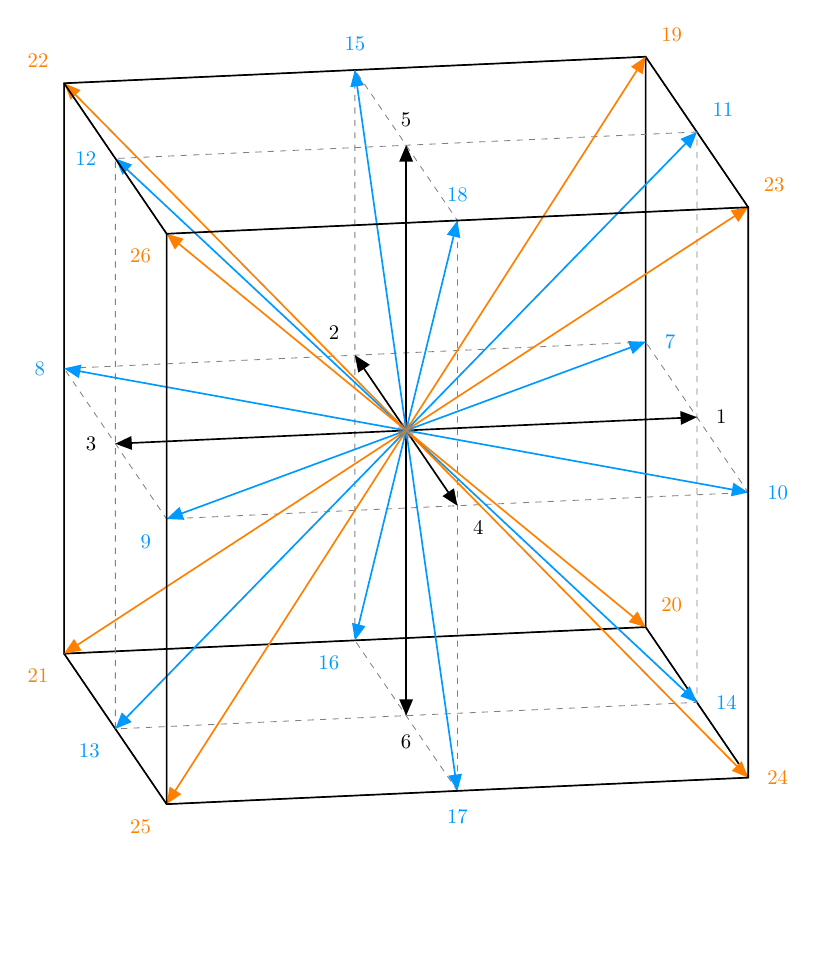}
            \caption{D3Q27}
            \label{fig:d3q27}
        \end{subfigure}
    \end{minipage}
    \caption{Examples of discrete velocity sets: D1Q3, D2Q9, and D3Q27.}
\label{fig:velocity_sets}
\end{figure}

For the numerical experiments, we consider the rectangular domain
\[
\Omega
=
(a_1,b_1)\times\cdots\times(a_d,b_d)
\subset\mathbb{R}^d,
\qquad
d\in\{1,2,3\},
\]
and the time interval $I_T=(0,T)$. We study the linear transport equation
\begin{equation}
    \label{eq:BEQ}
    \frac{\partial f}{\partial t}
    +
    \mathbf{u}\cdot\nabla f
    =
    0,
\end{equation}
where $f(\mathbf{x},\mathbf{u},t)$ denotes the particle distribution function and $\mathbf{u}$ the transport velocity. The initial condition is prescribed by
\[
f(\mathbf{x},\mathbf{u},0)
=
f_0(\mathbf{x},\mathbf{u}),
\qquad
\mathbf{x}\in\Omega.
\]
Equation \eqref{eq:BEQ} corresponds to the collision-free transport part of the Boltzmann equation. Collision and external-force terms are omitted in this work to obtain a reversible transport model suitable for the gate-based quantum implementation considered here. Incorporating collision operators generally requires additional techniques because physically relevant collision models can be nonlinear and irreversible, whereas quantum circuits implement linear unitary transformations~\cite{Wang2025,kumar2025quantum}. Possible approaches include linearization, linear combinations of unitaries, and block encoding~\cite{sanavio2025carleman,zamora2026quantum}, as well as hybrid variational formulations~\cite{Moller-surrogate}. The \gls{lbm} discretizes the velocity space using a finite set
\[
\mathbf{c}_i
=
\left(c_{i1},\ldots,c_{id}\right)^T
\in\mathbb{R}^d,
\qquad
i\in\{1,\ldots,q\}.
\]
The corresponding velocity sets are conventionally denoted by $DdQq$, where $d$ denotes the spatial dimension and $q$ the number of discrete velocities. Common examples are D1Q3, D2Q9, and D3Q27, illustrated in Figure \ref{fig:velocity_sets}; see also~\cite[Section 3.4.7]{kruger2016lattice}.
For each discrete velocity $\mathbf{c}_i$, we define the discrete-velocity distribution function
\[
f_i(\mathbf{x},t)
=
f(\mathbf{x},\mathbf{c}_i,t).
\]
Each $f_i$ satisfies the transport equation
\begin{equation}
    \label{eq:BEQ_1}
    \frac{\partial f_i}{\partial t}
    +
    \mathbf{c}_i\cdot\nabla f_i
    =
    0.
\end{equation}
Thus, the continuous velocity dependence in \eqref{eq:BEQ} is replaced by $q$ distribution functions, one for each discrete velocity.
Macroscopic quantities are recovered from moments of these distributions. In particular, the density and momentum are approximated by
\[
\rho(\mathbf{x},t)
\approx
\sum_{i=1}^{q} f_i(\mathbf{x},t),
\qquad
\rho(\mathbf{x},t)\mathbf{u}(\mathbf{x},t)
\approx
\sum_{i=1}^{q}\mathbf{c}_i f_i(\mathbf{x},t).
\]
To solve \eqref{eq:BEQ_1} numerically, we discretize $\Omega$ by a regular lattice
$\Omega_{\Delta x}\subset\overline{\Omega}$ with spacing $\Delta x$ and use a time step $\Delta t$. Applying the method of characteristics yields the streaming relation
\[
f_i\left(
\mathbf{x}+\mathbf{c}_i\Delta t,
t+\Delta t
\right)
=
f_i(\mathbf{x},t),
\qquad
\mathbf{x}\in\Omega_{\Delta x}.
\]
Thus, during one time step, the distribution associated with velocity $\mathbf{c}_i$ is transported from one lattice node to another. The discrete velocities are chosen such that
\[
x_j+c_{ij}\Delta t
=
x_j\pm\Delta x,
\qquad
j\in\{1,\ldots,d\},
\]
for nonzero velocity components. Throughout this work, we use lattice units
\[
\Delta x=\Delta t=1,
\]
which is a standard choice in \gls{lbm} formulations~\cite[Section 3.2.1]{kruger2016lattice}. 
In addition to the initial condition, boundary conditions are imposed on
$\partial\Omega$. We consider periodic, simple-slip, and bounce-back boundary conditions. For a boundary node
$\mathbf{x}\in\partial\Omega\cap\Omega_{\Delta x}$, these conditions are defined as follows:

\begin{itemize}

    \item \textbf{Periodic boundary conditions:}
    Opposite boundaries are identified such that a population leaving the domain through one boundary re-enters through the opposite boundary. For the $j$-th spatial direction,
    \[
    f_i\left(
    x_1,\ldots,a_j,\ldots,x_d,t
    \right)
    =
    f_i\left(
    x_1,\ldots,b_j,\ldots,x_d,t
    \right),
    \qquad
    t\in(0,T].
    \]

    \item \textbf{Simple-slip boundary conditions:}
    The velocity component normal to the boundary is reversed, while the tangential components are preserved. Let
    $\mathbf{n}(\mathbf{x})$ denote the outward unit normal and
    $\{\mathbf{t}_j(\mathbf{x})\}_{j=1}^{d-1}$ a basis of the tangential space. The reflected velocity is
    \[
    \mathbf{c}_{i,\mathrm{mod}}(\mathbf{x})
    =
    -\left\langle
    \mathbf{c}_i,\mathbf{n}(\mathbf{x})
    \right\rangle
    \mathbf{n}(\mathbf{x})
    +
    \sum_{j=1}^{d-1}
    \left\langle
    \mathbf{c}_i,\mathbf{t}_j(\mathbf{x})
    \right\rangle
    \mathbf{t}_j(\mathbf{x}).
    \]

    \item \textbf{Bounce-back boundary conditions:}
    The complete velocity vector is reversed,
    \[
    \mathbf{c}_{i,\mathrm{mod}}(\mathbf{x})
    =
    -\mathbf{c}_i.
    \]

\end{itemize}

%% file: appendix_transport_solver.tex
\section{Quantum Transport Equation Solver} 
\label{app:quantum_lbm} 
This appendix provides the implementation details of the quantum transport solver introduced in Section~\ref{sec:quantum_transport-setup}. 
We describe the register encoding, streaming operation, boundary-condition circuits, and initial-state preparation, followed by numerical verification and resource-scaling results.

\subsection{Data Encoding}
\label{subsec:data_encoding}

We use the position--velocity encoding introduced in \eqref{eq:xjstate}, following the approach of~\cite{SCHALKERS2024112816}. 
For each spatial dimension $i$, the position $x_i$ is stored in a \texttt{QuantumModulus} register, while the sign $s_i(\mathbf{c}_j)$ and magnitude $v_i(\mathbf{c}_j)$ of the discrete velocity component are stored in separate quantum registers.

The distribution at time $t$ is encoded as
\begin{equation}
\label{eq:qlbm_state}
    |\Psi(t)\rangle
    =
    \sum_{\mathbf{x}\in\Omega_{\Delta x}}
    \sum_{j=1}^{q}
    \alpha_{\mathbf{x}j}(t)
    |\mathbf{x}j\rangle,
\end{equation}
where the squared amplitudes represent the corresponding measurement probabilities. For a normalized, nonnegative distribution, these probabilities coincide with the discrete distribution values $f_{\mathbf{x}j}(t)$.

Let $N_x$ denote the number of physical lattice nodes per spatial direction. 
For periodic boundaries, the position register represents $N_x$ physical lattice nodes, whereas non-periodic boundaries require an extended domain of size
\begin{equation}
\label{eq:padded_domain_size}
    N_{\mathrm{pad}}=N_x+2N_v,
\end{equation}
where $N_v$ denotes the padding width on each side of the physical domain.
Consequently, the spatial coordinates in $d$ dimensions require $d\lceil\log_2 N_{\mathrm{reg}}\rceil$ qubits, where $N_{\mathrm{reg}}=N_x$ for periodic boundaries and $N_{\mathrm{reg}}=N_{\mathrm{pad}}$ for non-periodic boundaries. 
The velocity magnitude registers can accommodate larger discrete velocity sets by increasing their size. This allows the encoding to represent velocity components beyond the nearest-neighbor set $\{0,\pm1\}$ used in standard models such as $D2Q9$ and $D3Q27$, including extended velocity sets relevant to higher-order and multi-range \gls{lbm} formulations~\cite{PhysRevE.79.046701}.

The correspondence with the abstract formulation of Section~\ref{sec:local_readout} is obtained by identifying the physical position--velocity configurations with the basis-state indices,
\begin{equation}
\label{eq:qlbm_index_set}
    I
    =
    \Omega_{\Delta x}\times\{1,\ldots,q\},
    \qquad
    |x\rangle\equiv|\mathbf{x}j\rangle.
\end{equation}
At $t=0$, the encoded distribution defines the initial state $|\Psi_i\rangle$, whose preparation is described in Section~\ref{subsec:initial_cond}. 
Its subsequent evolution is determined by the streaming and boundary-condition operators introduced below.

\subsection{Streaming Step}
\label{subsec:streaming_step}

The streaming step implements the transport relation introduced in Appendix~\ref{app:lbm_mathematical_background} as a unitary permutation of the position--velocity basis states. 
For each spatial dimension $i\in\{1,\ldots,d\}$, the position register is updated conditionally on the encoded discrete velocity, while the velocity registers remain unchanged. 
The corresponding operation is defined by
\begin{equation}
\label{eq:quantum_streaming}
    U_i:
    |x_i\rangle
    |s_i(\mathbf{c}_j)\rangle
    |v_i(\mathbf{c}_j)\rangle
    \mapsto
    |x_i'\rangle
    |s_i(\mathbf{c}_j)\rangle
    |v_i(\mathbf{c}_j)\rangle,
\end{equation}
where
\begin{equation}
\label{eq:streaming_position}
    |x_i'\rangle
    =
    \begin{cases}
        |x_i\oplus_{N_{\mathrm{reg}}}
        v_i(\mathbf{c}_j)\rangle,
        & s_i(\mathbf{c}_j)=1,\\
        |x_i\ominus_{N_{\mathrm{reg}}}
        v_i(\mathbf{c}_j)\rangle,
        & s_i(\mathbf{c}_j)=0.
    \end{cases}
\end{equation}
Here, $\oplus_{N_{\mathrm{reg}}}$ and $\ominus_{N_{\mathrm{reg}}}$ denote modular addition and subtraction with the modulus defined in Section~\ref{subsec:data_encoding}.
Applying these operations to all spatial dimensions yields the complete streaming operator. 
Since modular arithmetic permutes computational basis states, the transformation is reversible. 
The corresponding procedure is summarized in Algorithm~\ref{alg:streaming}.

\begin{algorithm}
\caption{Quantum LBM Streaming Step}
\label{alg:streaming}
\begin{algorithmic}
\Procedure{Streaming}{$t \in \left[0,T-1\right],\;\mathbf{x}=\left(x_1,\ldots,x_d\right)^T \in \Omega_{\Delta x},\;\mathbf{c}_j \in DdQq$}
\Comment{Acts on the full state $\ket{\Psi}$}
    \State Initialize the destination node $\ket{\mathbf{x}^\prime} = \ket{\mathbf{x}}$
    \For{each dimension $i \in \{1, \dots, d\}$}
        \State Determine $v_i\left(\mathbf{c}_j\right)$ and $s_i\left(\mathbf{c}_j\right)$ in \eqref{eq:xjstate}
        \If{$\left| s_i\left(\mathbf{c}_j\right) \right\rangle == True $}
           \State $\ket{x^\prime_i} = \ket{x_i \oplus_{N_{\mathrm{reg}}} v_i\left( \mathbf{c}_j \right)}$
        \Else
           \State $\ket{x^\prime_i} = \ket{x_i \ominus_{N_{\mathrm{reg}}} v_i\left( \mathbf{c}_j \right)}$
        \EndIf
    \EndFor
\EndProcedure
\end{algorithmic}
\end{algorithm}

\subsection{Boundary Conditions}
\label{subsec:boundary_cond}

We implement periodic, simple-slip, and bounce-back boundary conditions (\glspl{bc})~\cite{kruger2016lattice}. 
Periodic boundaries are handled by modular streaming, whereas non-periodic boundaries require additional detection, correction, and uncomputation operations.

\paragraph{Periodic boundary conditions.}

The modular arithmetic introduced in Section~\ref{subsec:streaming_step} naturally implements periodic boundaries, since the position registers represent elements of $\mathbb{Z}_{N_x}$. 
Consequently, no additional boundary-treatment circuit is required.

\paragraph{Non-periodic boundary conditions.}

For non-periodic boundaries, the physical lattice is embedded in a padded computational domain of size $N_{\mathrm{pad}}=N_x+2N_v$, where $N_v$ denotes the padding width on each side. 
Using zero-based indexing, the physical lattice occupies $N_v\leq x_i<N_x+N_v$. 
Auxiliary boundary flags $|b_i\rangle$ identify states entering the padding regions after streaming. 
The corresponding detection procedure is summarized in Algorithm~\ref{alg:out_of_bound}.
All conditional operations in the following algorithms are implemented coherently using controlled quantum operations, without intermediate measurements.

\begin{algorithm}
\caption{Out-of-boundary detection}
\label{alg:out_of_bound}
\begin{algorithmic}
\Procedure{Check-Boundary}{$\ket{\vb{x}},\ket{\vb{b}}$}
    \For{each non-periodic dimension $i\in\{1,\ldots,d\}$}
        \If{$\ket{x_i} < N_v$}
            \State $X\ket{b_i}$
        \ElsIf{$\ket{x_i} \geq N_x+N_v$}
            \State $X\ket{b_i}$
        \EndIf
    \EndFor
\EndProcedure
\end{algorithmic}
\end{algorithm}

The boundary flags control the subsequent corrections. Since these operations modify the position and velocity registers, the original detection circuit cannot generally be inverted directly to reset the flags. 
Instead, a dedicated uncomputation procedure determines whether the corrected configuration originated in the padding region, restoring the auxiliary registers to $|0\rangle$ for subsequent time steps~\cite{uncomputation-10.1007/978-3-031-38100-3_11}.

\begin{algorithm}
\caption{Boundary-flag uncomputation}
\label{alg:came_from_bound}
\begin{algorithmic}
\Procedure{Check-After-Boundary}{$\ket{\vb{x}},\ket{\vb{s}},\ket{\vb{v}},\ket{\vb{b}}$}
    \For{each non-periodic dimension $i\in\{1,\ldots,d\}$}
        \If{$\ket{s_i} == True$}
            \If{$\ket{x_i}-\ket{v_i} < N_v$}
                \State $X\ket{b_i}$
            \EndIf
        \Else
            \If{$\ket{x_i}+\ket{v_i} \geq N_x+N_v$}
                \State $X\ket{b_i}$
            \EndIf
        \EndIf
    \EndFor
\EndProcedure
\end{algorithmic}
\end{algorithm}

For simple-slip boundaries, only the velocity component normal to the boundary is reversed. 
When $b_i=1$, the corresponding velocity-sign register is flipped and corrective streaming returns the state to the physical domain. 
Algorithm~\ref{alg:slip} summarizes this operation.

\begin{algorithm}
\caption{Simple-slip boundary condition}
\label{alg:slip}
\begin{algorithmic}
\Procedure{Simple-Slip}{$\ket{\vb{x}},\ket{\vb{s}},\ket{\vb{v}},\ket{\vb{b}}$}
    \State Initialize the destination node $\ket{\mathbf{x}^\prime} = \ket{\mathbf{x}}$
    \For{each non-periodic dimension $i\in\{1,\ldots,d\}$}
        \If{$\ket{b_i} == True$}
            \State $X\ket{s_i}$
            \If{$\ket{s_i} == True$}
                \State $\ket{x^\prime_i} = \ket{x_i \oplus_{N_{\mathrm{reg}}} v_i\left( \mathbf{c}_j \right)}$
            \Else
                \State $\ket{x^\prime_i} = \ket{x_i \ominus_{N_{\mathrm{reg}}} v_i\left( \mathbf{c}_j \right)}$
            \EndIf
        \EndIf
    \EndFor
\EndProcedure
\end{algorithmic}
\end{algorithm}

For bounce-back boundaries, the complete velocity vector is reversed.
We introduce a global boundary flag $|B\rangle$, computed as the logical OR of the individual boundary flags,
\begin{equation}
\label{eq:global_boundary_flag}
    B=\bigvee_{i=1}^{d}b_i.
\end{equation}
When $B=1$, all velocity-sign registers are flipped and corrective streaming returns the state to the physical domain. 
The global flag is subsequently uncomputed.

\begin{algorithm}
\caption{Bounce-back boundary condition}
\label{alg:bb}
\begin{algorithmic}
\Procedure{Bounce-Back}{$\ket{\vb{x}},\ket{\vb{s}},\ket{\vb{v}},\ket{\vb{b}}$}
    \State $\ket{B}\gets\bigvee_{j=1}^{d}\ket{b_j}$
    \State Initialize the destination node $\ket{\mathbf{x}^\prime} = \ket{\mathbf{x}}$
    \For{each dimension $i\in\{1,\ldots,d\}$}
        \If{$\ket{B} == True$}
            \State $X\ket{s_i}$
            \If{$\ket{s_i} == True$}
                \State $\ket{x^\prime_i} = \ket{x_i \oplus_{N_{\mathrm{reg}}} v_i\left( \mathbf{c}_j \right)}$
            \Else
                \State $\ket{x^\prime_i} = \ket{x_i \ominus_{N_{\mathrm{reg}}} v_i\left( \mathbf{c}_j \right)}$
            \EndIf
        \EndIf
    \EndFor
    \State Uncompute $\ket{B}$
\EndProcedure
\end{algorithmic}
\end{algorithm}

The same framework supports hybrid boundary conditions combining simple-slip and bounce-back corrections through Boolean combinations of the boundary flags.

\subsection{Initial Condition}
\label{subsec:initial_cond}

The initial state is prepared by initializing the position and velocity registers according to the prescribed distribution. 
We consider a \textit{density bubble} as the initial condition, corresponding to a contiguous region of lattice nodes. 
Uniform superpositions over the region are prepared using the \texttt{Qrisp} state-preparation routine based on~\cite{B_rtschi_2019}.

The discrete velocities are encoded in the sign and magnitude registers described in Section~\ref{subsec:data_encoding}.
Together, these operations realize the initialization operator $U_{\mathrm{ini}}$ introduced in Section~\ref{sec:local_readout}.

\subsection{Experimental Verification}
\label{subsec:solver_verification}

We verify the quantum transport solver by examining the behavior of the implemented boundary conditions and the scaling of circuit resources with spatial resolution and the number of time steps.

\paragraph{Boundary-condition verification.}

\begin{figure}[h!]
\newlength{\myrowwidth}

\setlength{\myrowwidth}{0.24\textwidth} 
    \centering
    
    \textbf{Bounce-back:}\\[0.2em]
    \begin{subfigure}[b]{\myrowwidth}
        \centering
        \includegraphics[width=\textwidth]{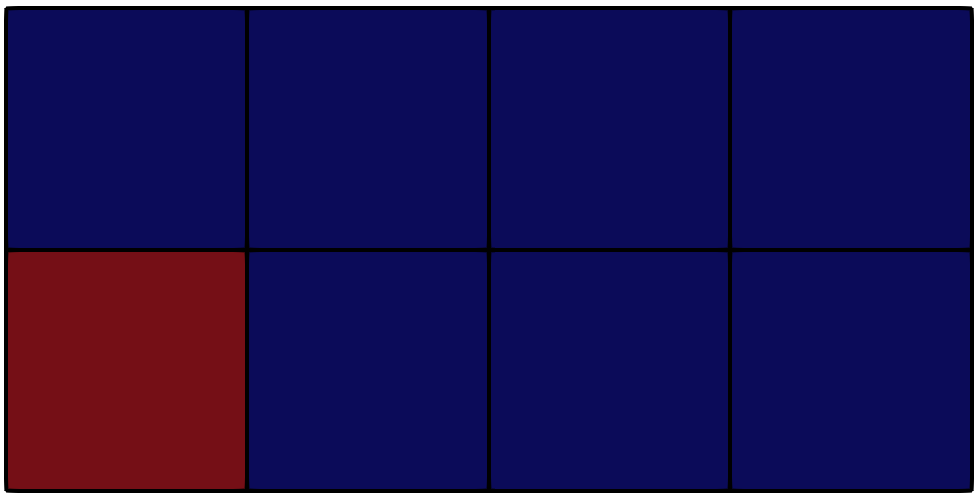}
        \caption{$t_0$}
        \label{fig:bc-bb-0}
    \end{subfigure}
    \hfill
    \begin{subfigure}[b]{\myrowwidth}
        \centering
        \includegraphics[width=\textwidth]{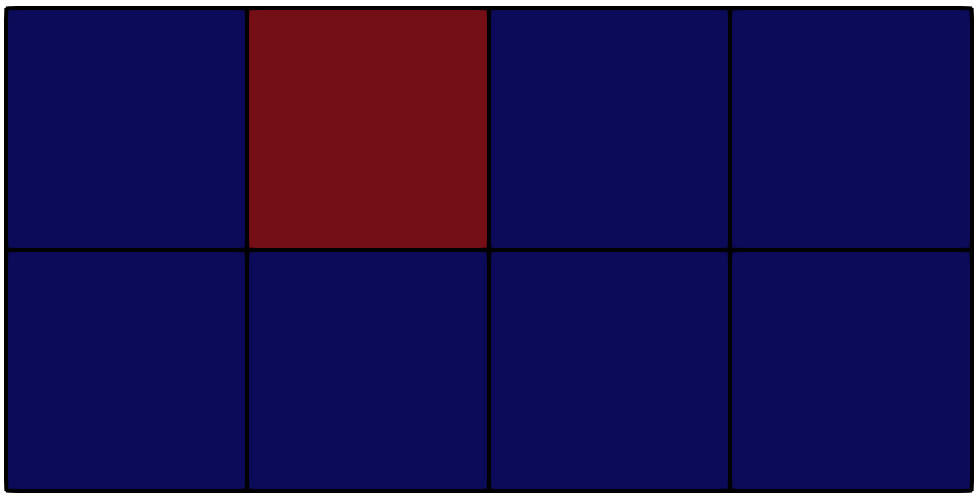}
        \caption{$t_1$}
        \label{fig:bc-bb-1}
    \end{subfigure}
    \hfill
    \begin{subfigure}[b]{\myrowwidth}
        \centering
        \includegraphics[width=\textwidth]{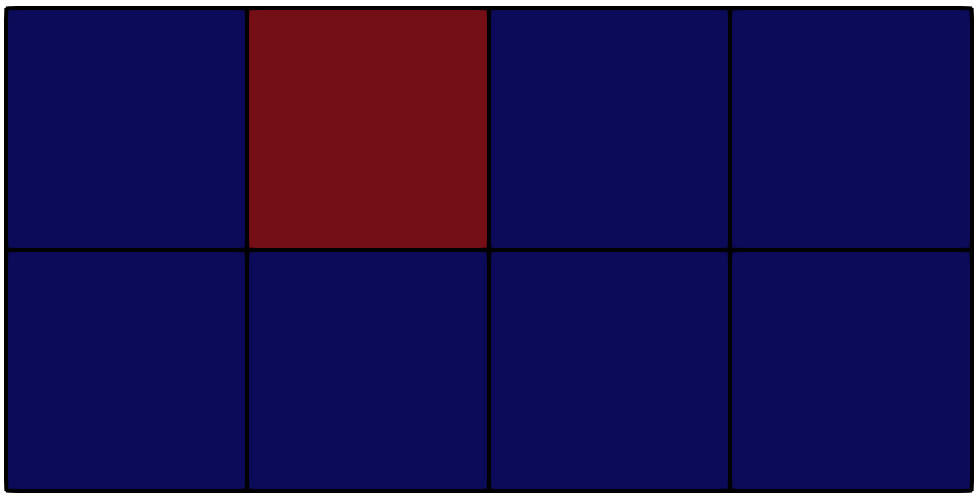}
        \caption{$t_2$}
        \label{fig:bc-bb-2}
    \end{subfigure}
    \hfill
    \begin{subfigure}[b]{\myrowwidth}
        \centering
        \includegraphics[width=\textwidth]{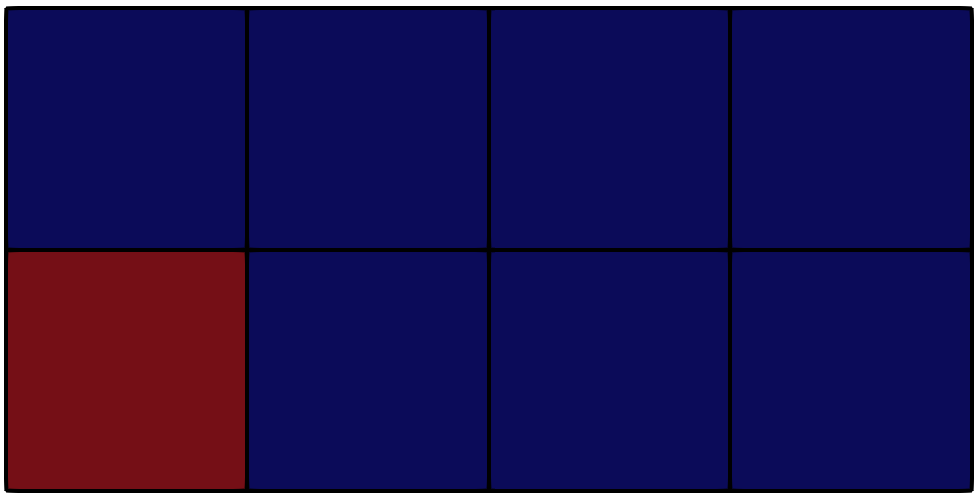}
        \caption{$t_3$}
        \label{fig:bc-bb-3}
    \end{subfigure}
    \vspace{0.2cm} 

    \textbf{Simple slip:}\\[0.2em]
    \begin{subfigure}[b]{\myrowwidth}
        \centering
        \includegraphics[width=\textwidth]{t_0.png}
        \caption{$t_0$}
        \label{fig:bc-slip-0}
    \end{subfigure}
    \hfill
    \begin{subfigure}[b]{\myrowwidth}
        \centering
        \includegraphics[width=\textwidth]{t_1.png}
        \caption{$t_1$}
        \label{fig:bc-slip-1}
    \end{subfigure}
    \hfill
    \begin{subfigure}[b]{\myrowwidth}
        \centering
        \includegraphics[width=\textwidth]{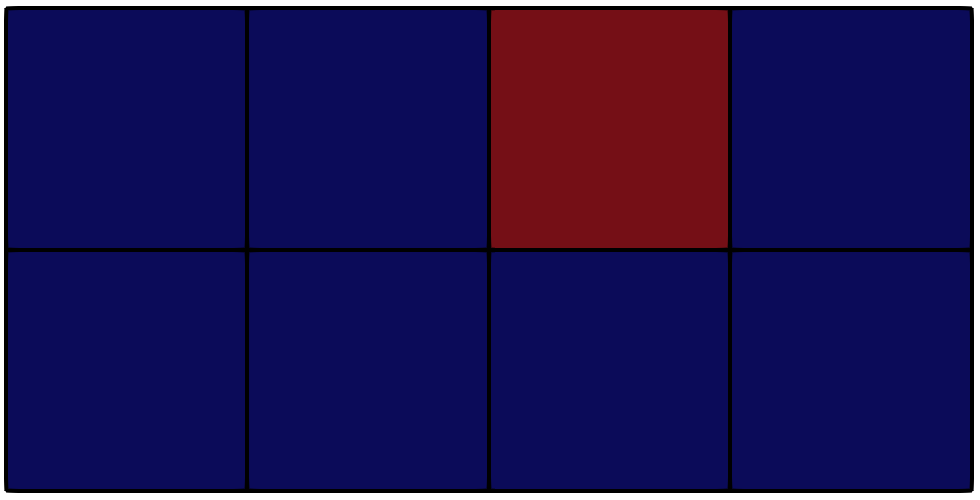}
        \caption{$t_2$}
        \label{fig:bc-slip-2}
    \end{subfigure}
    \hfill
    \begin{subfigure}[b]{\myrowwidth}
        \centering
        \includegraphics[width=\textwidth]{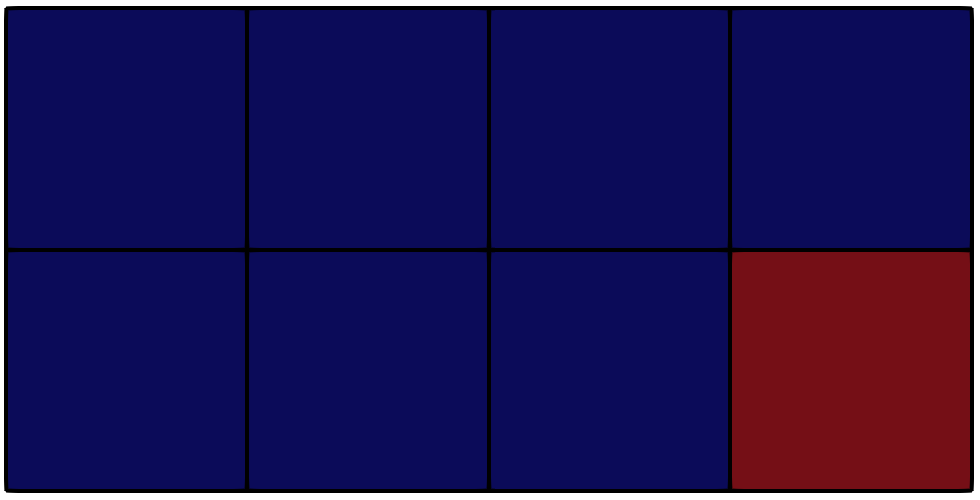}
        \caption{$t_3$}
        \label{fig:bc-slip-3}
    \end{subfigure}

    \vspace{0.2cm} 

    \textbf{Periodic:}\\[0.2em]
    \begin{subfigure}[b]{\myrowwidth}
        \centering
        \includegraphics[width=\textwidth]{t_0.png}
        \caption{$t_0$}
        \label{fig:bc-periodic-0}
    \end{subfigure}
    \hfill
    \begin{subfigure}[b]{\myrowwidth}
        \centering
        \includegraphics[width=\textwidth]{t_1.png}
        \caption{$t_1$}
        \label{fig:bc-periodic-1}
    \end{subfigure}
    \hfill
    \begin{subfigure}[b]{\myrowwidth}
        \centering
        \includegraphics[width=\textwidth]{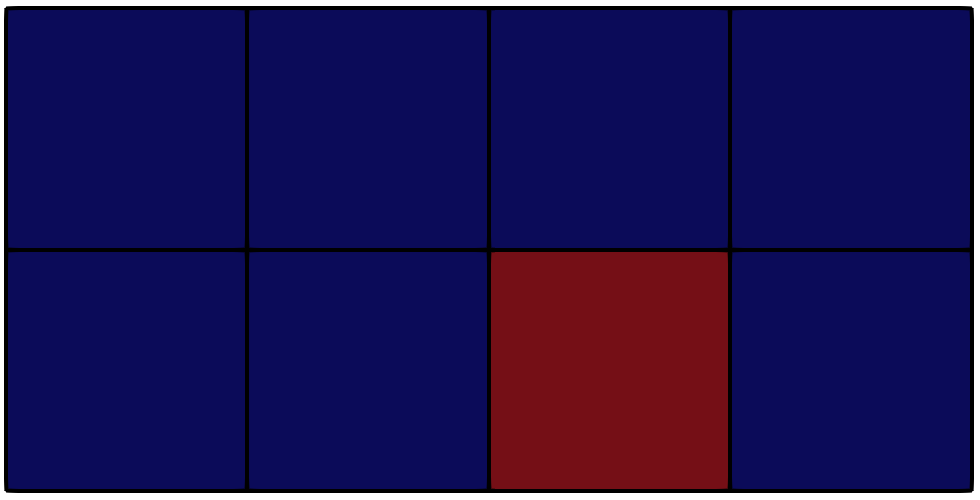}
        \caption{$t_2$}
        \label{fig:bc-periodic-2}
    \end{subfigure}
    \hfill
    \begin{subfigure}[b]{\myrowwidth}
        \centering
        \includegraphics[width=\textwidth]{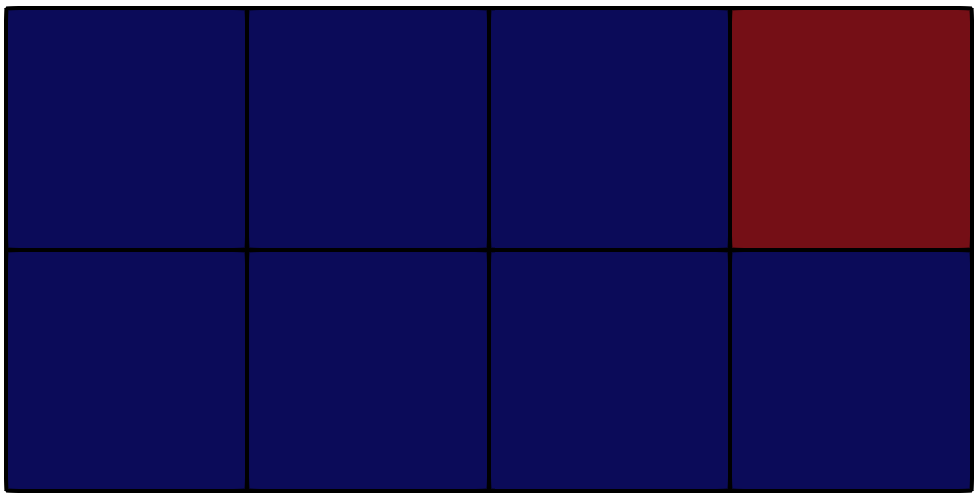}
        \caption{$t_3$}
        \label{fig:bc-periodic-3}
    \end{subfigure}

    \vspace{0.2cm} 

    \begin{subfigure}[b]{0.5\textwidth} 
        \centering
        \includegraphics[width=\textwidth]{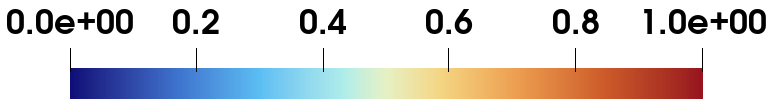}
        \caption{Particle Distribution Scale.}
        \label{fig:bc-legend}
    \end{subfigure}
   \caption{
Time evolution of a localized population on a $4\times2$ lattice for bounce-back, simple-slip, and periodic boundary conditions. The initial population is located at $(1,1)$ with discrete velocity $\mathbf{c}=(1,1)$. Columns correspond to successive time steps $t_0$--$t_3$. The same color scale is used for all panels.
}
    \label{fig:bc}
\end{figure}

We consider a $4\times2$ lattice with an initial population localized at $(1,1)$ and discrete velocity $\mathbf{c}=(1,1)$.
Figure~\ref{fig:bc} shows the evolution over three time steps.
For bounce-back boundaries, the velocity is reversed upon reaching the boundary, returning the population to its initial position at $t_3$. 
Simple-slip boundaries reverse only the normal velocity component, while periodic boundaries allow the population to re-enter through the opposite side of the domain. 
The resulting evolution agrees with the expected behavior of all three boundary conditions.

\begin{figure}[h!]
\setlength{\myrowwidth}{0.49\textwidth}
    \centering
    
    \begin{subfigure}[t]{\myrowwidth}
        \centering
        \includegraphics[width=\textwidth]{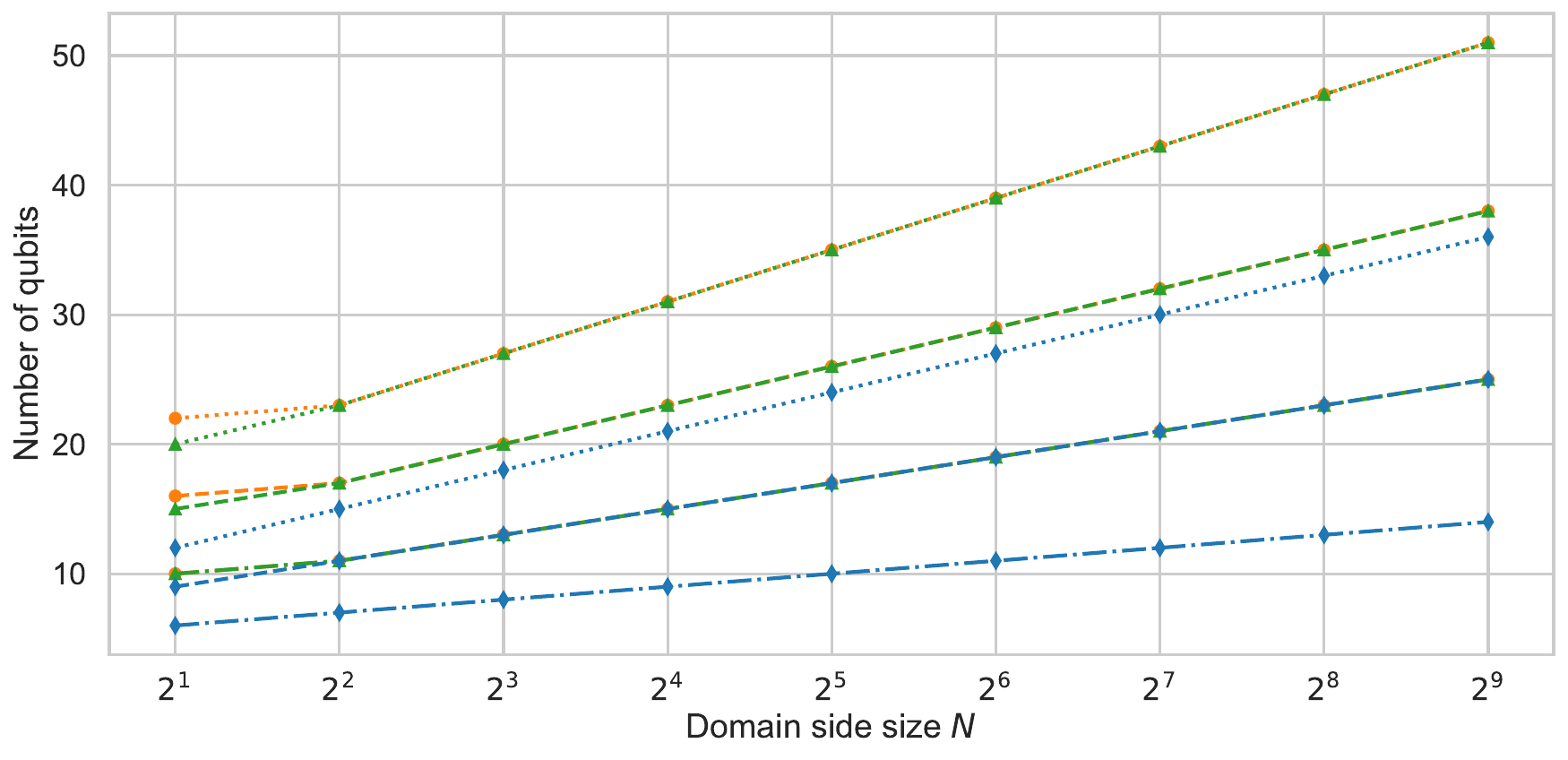}
        \caption{Qubits vs. domain size $N$.}
        \label{fig:scaling_grid_qubits}
    \end{subfigure}
    \hfill
    \begin{subfigure}[t]{\myrowwidth}
        \centering
        \includegraphics[width=\textwidth]{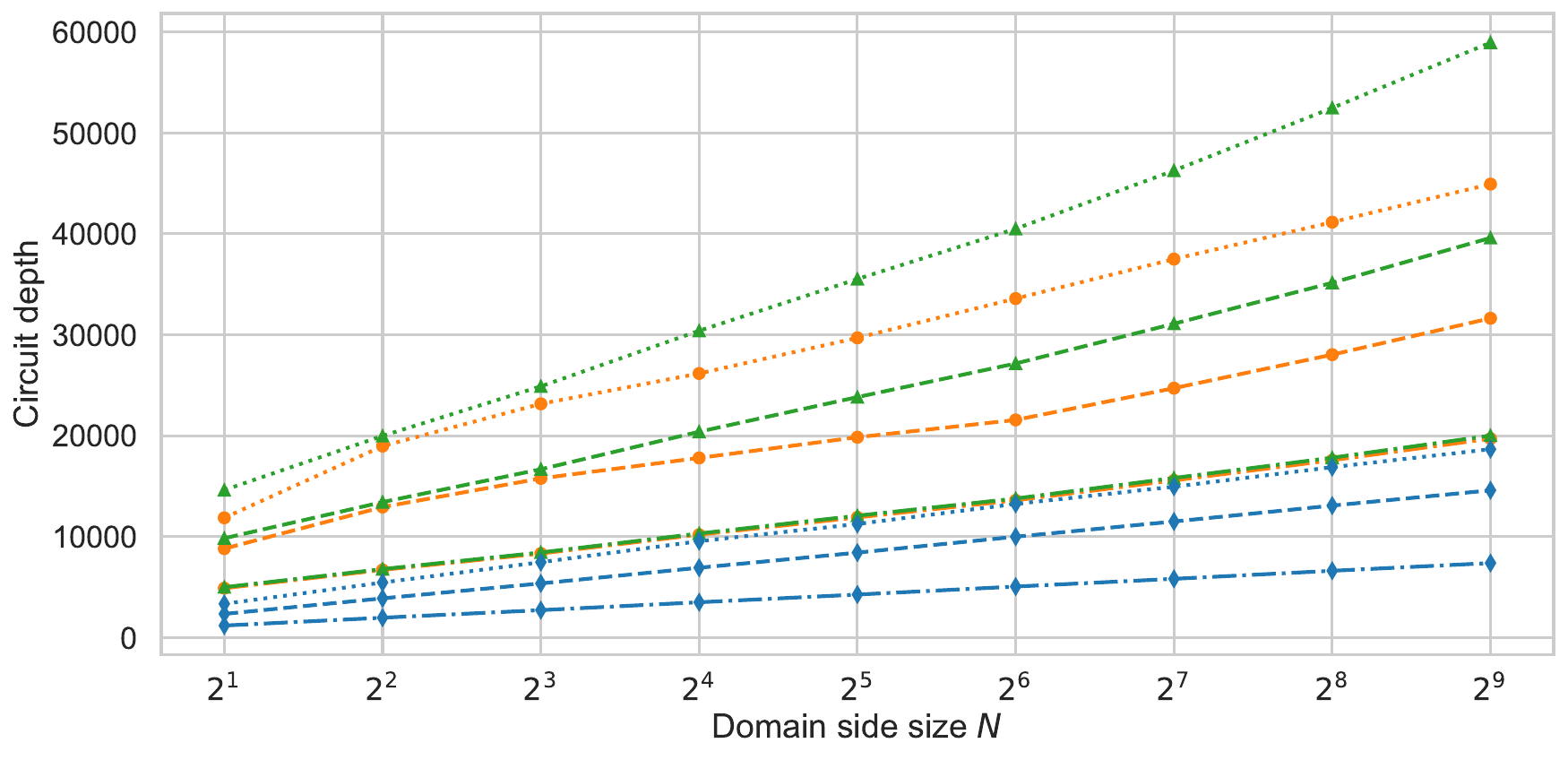}
        \caption{Circuit depth vs. domain size $N$.}
        \label{fig:scaling_grid_depth}
    \end{subfigure}
    \vspace{0.2cm}

    \begin{subfigure}[t]{\myrowwidth}
        \centering
        \includegraphics[width=\textwidth]{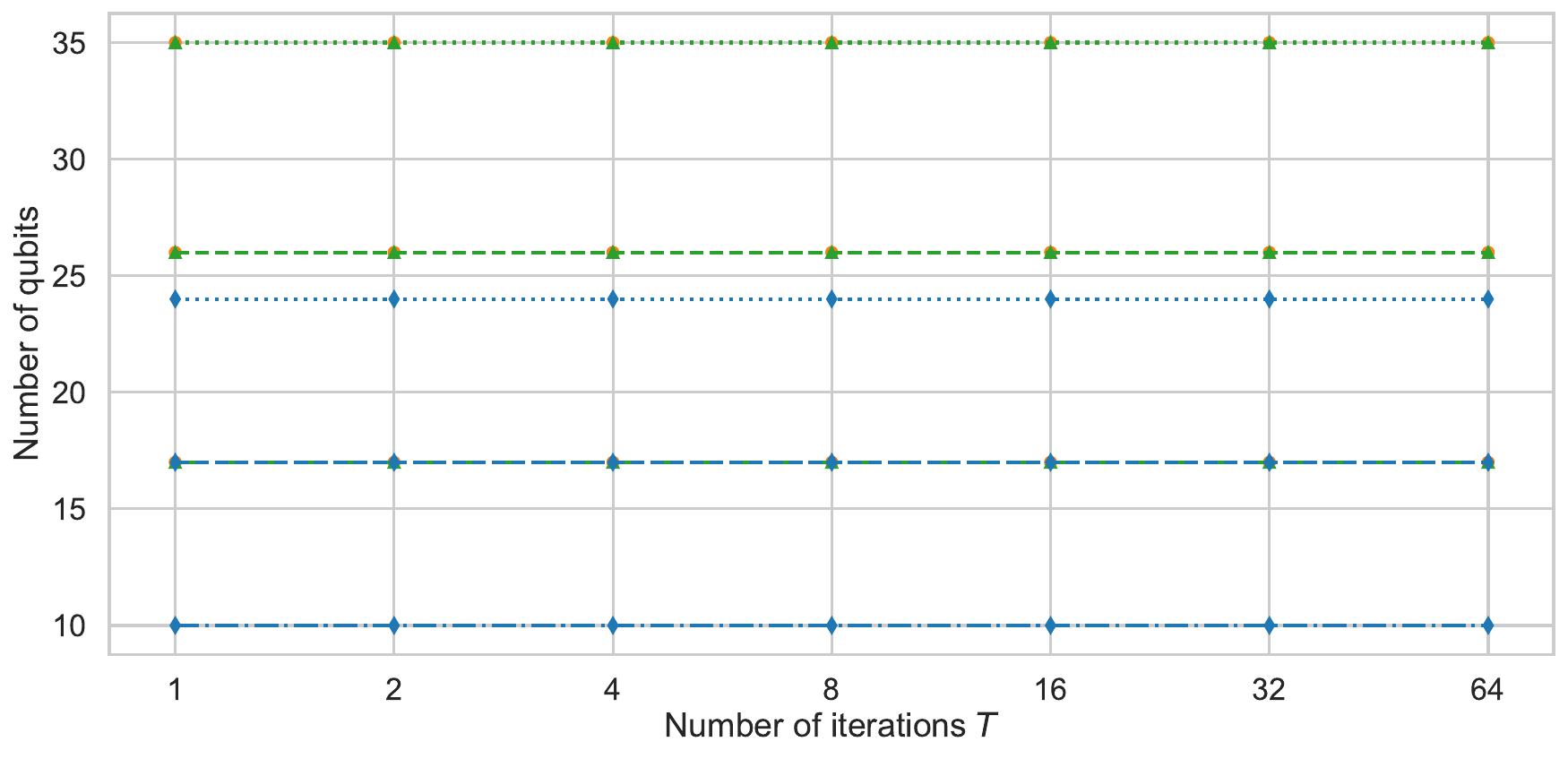}
        \caption{Qubits vs. number of iterations $T$.}
        \label{fig:scaling_time_qubits}
    \end{subfigure}
    \hfill
    \begin{subfigure}[t]{\myrowwidth}
        \centering
        \includegraphics[width=\textwidth]{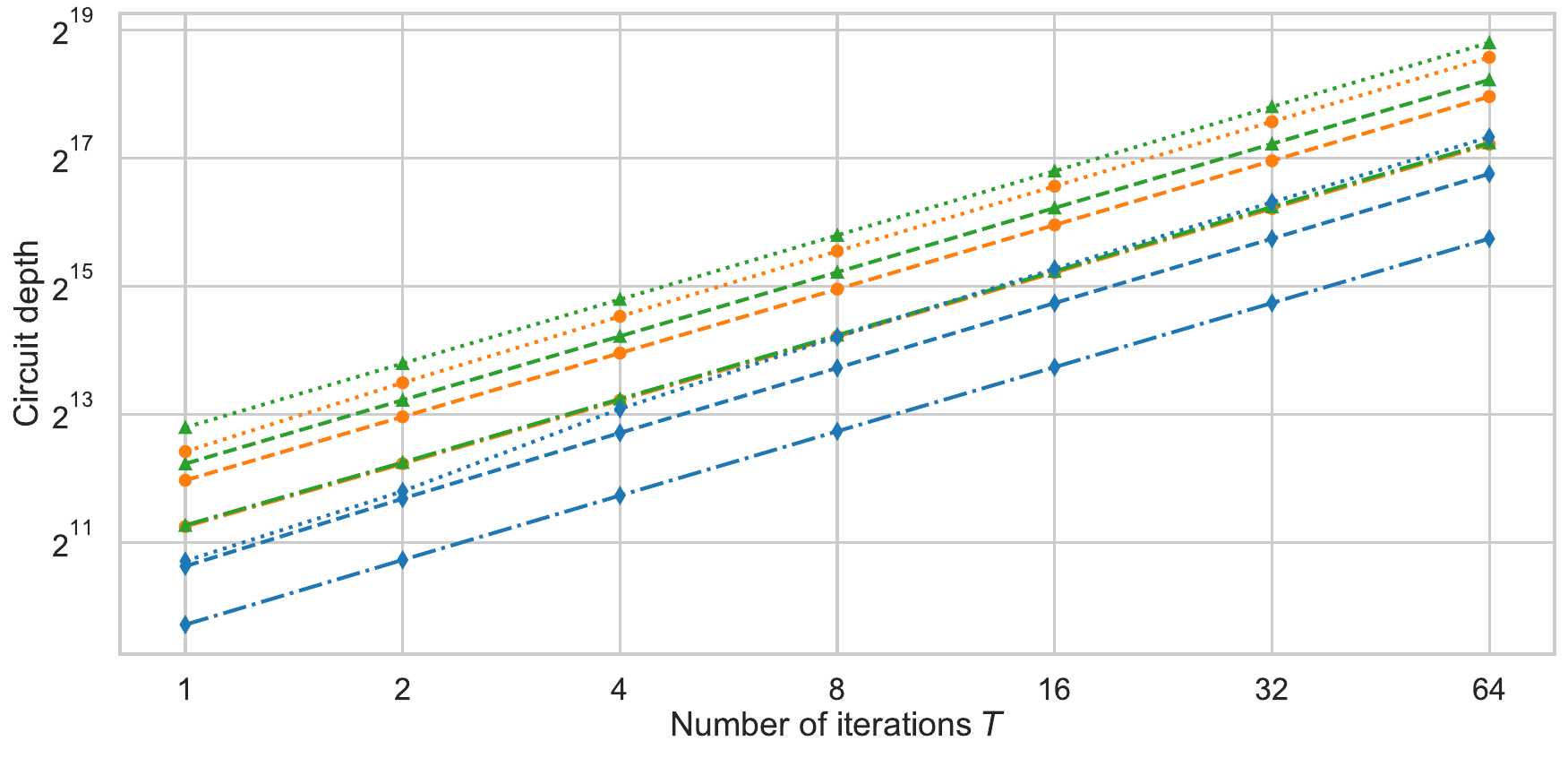}
        \caption{Circuit depth vs. number of iterations $T$.}
        \label{fig:scaling_time_depth}
    \end{subfigure}

    \begin{subfigure}[b]{0.7\textwidth}
        \centering
        \includegraphics[width=\textwidth]{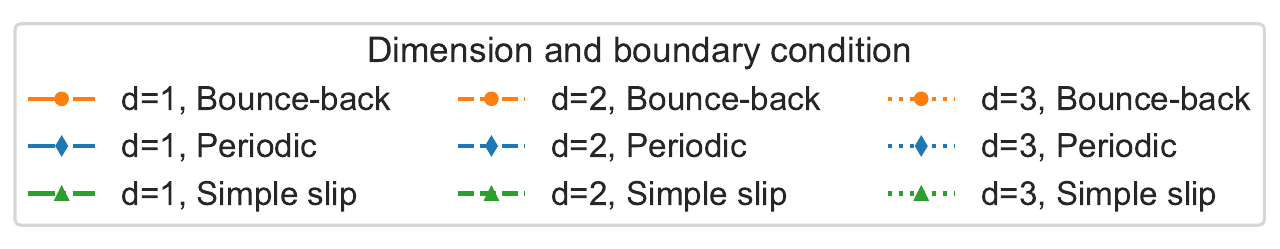}
        \caption{Legend.}
        \label{fig:scaling-legend}
    \end{subfigure}
   \caption{
Resource scaling of the quantum transport solver. (a) Qubit count and (b) circuit depth as functions of the domain side length $N=2^m$ for $T=5$ time steps. (c) Qubit count and (d) circuit depth as functions of the number of time steps $T$ for fixed $N=2^5$. Different curves correspond to the considered spatial dimensions and boundary conditions.
}
    \label{fig:scaling}
\end{figure}

\paragraph{Resource scaling.}
We analyze the circuit width and depth as functions of spatial resolution and the number of time steps. 
All considered domains are hypercubic with side length $N=2^m$. 
For the spatial-scaling experiments, the number of time steps is fixed to $T=5$.
The results are summarized in Figure~\ref{fig:scaling}.

For periodic boundaries, the qubit count of the compiled implementation
is
\begin{equation}
\label{eq:qlbm_qubit_count}
    Q_{\mathrm{periodic}}(d,m)
    =
    d(m+2)+3,
\end{equation}
where $dm$ qubits encode the spatial coordinates, $2d$ qubits represent the velocity signs and magnitudes, and three additional qubits provide auxiliary workspace. 
Consequently, the number of position qubits grows logarithmically with the domain side length, as confirmed by Figure~\ref{fig:scaling_grid_qubits}.
Non-periodic boundaries preserve this dependence but require additional auxiliary qubits for boundary treatment.

Figure~\ref{fig:scaling_grid_depth} shows that circuit depth increases with spatial resolution. 
For periodic boundaries, the dominant contribution arises from the modular arithmetic used for streaming, whereas simple-slip and bounce-back boundaries introduce additional comparison, correction, and uncomputation operations.

The qubit count remains independent of the number of time steps, as shown in Figure~\ref{fig:scaling_time_qubits}, because the same registers and auxiliary qubits are reused.
In contrast, circuit depth increases approximately linearly with the number of time steps, consistent with repeated application of the streaming and boundary-treatment operations (Figure~\ref{fig:scaling_time_depth}).

Overall, these results confirm the logarithmic dependence of the position-register size on spatial resolution and demonstrate the additional circuit-depth overhead introduced by non-periodic boundary conditions.